\documentclass[pre,superscriptaddress,onecolumn,floatfix,nofootinbib]{revtex4-2}

\usepackage{microtype}
\usepackage[utf8]{inputenx}
\usepackage{physics}                            
\usepackage{bm}									
\usepackage{enumerate}							
\usepackage{amsthm}								
\usepackage{amsmath}	
\usepackage{comment}							
\usepackage[caption=false]{subfig}
\usepackage{amssymb}							
\usepackage{t1enc}								
\usepackage{mathtools}							
\usepackage{tensor}								
\usepackage{wrapfig}							
\usepackage{listings}							
\usepackage[dvipsnames]{xcolor}					
\usepackage{graphicx,color}
\usepackage{amsfonts,amsmath}
\usepackage{hyperref}
\hypersetup{colorlinks=true}
\usepackage[capitalize]{cleveref}               
\usepackage{bbold}                              
\usepackage{xstring}                            

\newcommand{\n}{\nonumber}
\newcommand{\opunit}{\text{1}\kern-0.22em\text{l}}

\newcommand{\ie}{i.e.}
\newcommand{\ccite}[1]{\IfSubStr{#1}{,}{Refs.~}{Ref.~}\cite{#1}}

\def \z {^{(0)}}

\def \ab {_{\alpha \beta}}

\def \ij {_{ij}}
\def \ee {\, \mathrm e}
\def \Prob {\mathrm{Prob}}
\def \ddelta {\varepsilon}
\def \rate {I}
\def \gaussrate {\rate_{\rm GOE}}
\def \identity {\mathcal I_n}

\newcommand{\bee}{\begin{equation}}
\newcommand{\eee}{\end{equation}}
\newcommand{\bea}{\begin{eqnarray}}
\newcommand{\eea}{\end{eqnarray}}

\begin{document}

\title{Replica approach to top-eigenvalue large deviations:\\ localization transition in diluted Gaussian Wigner matrices
}

\author{Davide Venturelli}
\affiliation{Laboratoire de Physique Théorique de la Matière Condensée, CNRS/Sorbonne Université, 75005 Paris, France}
\author{Pierre Le Doussal}
\affiliation{Laboratoire de Physique de l'Ecole Normale Sup\'erieure, CNRS, ENS and PSL Universit\'e, Sorbonne Universit\'e, Universit\'e Paris Cit\'e,
24 rue Lhomond, 75005 Paris, France}
\author{Gr\'egory Schehr}
\affiliation{Sorbonne Universit\'e, Laboratoire de Physique Th\'eorique et Hautes Energies, CNRS UMR 7589, 4 Place Jussieu, 75252 Paris Cedex 05, France}
\author{Pierpaolo Vivo}
\affiliation{Department of Mathematics, King’s College London, Strand WC2R 2LS, London (UK)}

\date{\today}

\begin{abstract}
We study the right large deviations of the largest eigenvalue $\lambda_{\max}$ of $N \times N$ Wigner matrices with diluted Gaussian entries, with a fixed dilution parameter $0<p\leq 1$. 
The case $p=1$ corresponds to the classical Gaussian Orthogonal Ensemble (GOE). 
Using a functional version of the replica method, we obtain an explicit (parametric) expression for the rate function $I(x)$, defined by $\mathrm{Prob}(\lambda_{\max}\simeq x)\asymp \ee^{-NI(x)}$. 
For any $0<p<1$, we find that $I(x)$ coincides with the GOE rate function for $x<x_c(p)$, while a different branch emerges for $x>x_c(p)$. 
In the former regime, the eigenvector associated with $\lambda_{\max}$ is delocalized, while in the latter a single component carries a finite fraction of its norm. 
This fraction jumps discontinuously from zero to a finite value at $x=x_c(p)$, where the rate function exhibits a discontinuity in its slope and becomes non-convex. 
We compute the transition point as well as the jump of the localized weight as a function of $p$. 
We also study in detail the limits $p\to 0$ and $p\to 1$, where we obtain nontrivial scaling functions. 
Finally, we show that, for this model, our replica-symmetric saddle-point equations coincide with the stationarity conditions of the rigorous variational formula recently obtained by Cook, Ducatez and Guionnet for sub-Gaussian random matrices, which we thus solve explicitly.
\end{abstract}

\maketitle
\tableofcontents

\section{Introduction}
\label{sec:intro}

\subsection{Overview}

The statistics of extreme eigenvalues of large random matrices
constitute a central problem in random matrix theory, with
applications ranging from the stability of complex systems
to the statistical mechanics of disordered systems and the
optimization of random energy landscapes
\cite{Livan2018,BenArousDemboGuionnet2001,Fyodorov2013,
majumdar2014top,Majumdar2020}.
In particular, the largest eigenvalue $\lambda_{\max}$ of a
Wigner matrix provides one of the most prominent examples of
universality in random matrix theory. With the conventional
normalization in which the limiting spectral density is the
Wigner semicircle supported on $[-2,2]$, the largest eigenvalue
converges to the upper edge of the spectrum as the matrix
dimension $N$ tends to infinity~\cite{BaiYin1988}.
Under rather mild assumptions on the distribution of the
matrix entries, its typical fluctuations, of order
$N^{-2/3}$, are described by the Tracy--Widom distribution
associated with the appropriate symmetry class
\cite{TracyWidom1996,LeeYin2014}.
A natural question is to what extent this universality
extends beyond the regime of typical fluctuations, namely
to rare events in which the largest eigenvalue deviates
by an amount of order unity from its typical value.

For the classical Gaussian ensembles, the large deviations
of the largest eigenvalue are by now well understood.
An important feature is the asymmetry between the two
tails of its distribution, which admits a simple physical
interpretation within the Coulomb-gas picture.
A fluctuation of $\lambda_{\max}$ to the left of the
spectral edge requires a collective rearrangement of the
entire gas of eigenvalues and has a probability that is
exponentially small in $N^2$. By contrast, a fluctuation
to the right of the edge can be achieved by pulling a
single eigenvalue out of the equilibrium sea of the
remaining eigenvalues, at an energetic cost of order $N$
\cite{DeanMajumdar2006,Majumdar2009,majumdar2014top}.
In this work we focus on the latter regime and, more
specifically, on the rate function $\rate(x)$ defined by
\begin{equation}
    \Prob(\lambda_{\max}\simeq x)
    \asymp \mathrm e^{-N\rate(x)},
    \qquad x>2,
    \label{eq:LDPintro}
\end{equation}
where $\asymp$ denotes logarithmic equivalence in the
large-$N$ limit.
For the Gaussian Orthogonal Ensemble (GOE), the rate
function $\gaussrate(x)$ has been obtained explicitly
by rigorous probabilistic methods
\cite{BenArousDemboGuionnet2001},
by Coulomb-gas techniques~\cite{Majumdar2009},
and by means of the replica formalism
\cite{Fyodorov2013,VivoLesHouches2024,LeDoussal2025}.
Its behaviour close to the spectral edge matches the
right tail of the Tracy--Widom distribution, whereas
its far-right asymptotics reflect the Gaussian nature
of the matrix entries.

For Wigner matrices with non-Gaussian entries, however,
the situation is considerably richer. Unlike in the
Gaussian case, the joint probability density of the
eigenvalues is generally not known explicitly, which
precludes a direct application of the standard
Coulomb-gas approach.
Moreover, the universality of the typical fluctuations
of $\lambda_{\max}$ does not, in general, imply the
universality of its large deviations.
For instance, for entry distributions with stretched
exponential tails of the form $\exp(-c|y|^\alpha)$,
with $0<\alpha<2$, right large deviations can be
generated by a small number of exceptionally large
matrix entries. In this case, both the large-deviation
speed, which is $N^{\alpha/2}$, and the associated
rate function differ from their Gaussian counterparts
\cite{BordenaveCaputo2014,Augeri2016}.
The problem is more subtle for \emph{sub-Gaussian}
entry distributions 
(see \cref{sec:model} below for a precise definition), for which the natural
large-deviation speed remains $N$, but the Gaussian
rate function need not be universal over the entire
range of deviations.

Substantial progress on this problem has been achieved
in recent years using probabilistic methods based on
the asymptotics of spherical integrals
\cite{GuionnetMaida2005,BiroliGuionnet2020}.
In particular, Guionnet and Husson~\cite{GuionnetHusson2020} established the universality
of the Gaussian rate function for a class of entry
distributions satisfying the so-called
\emph{sharp sub-Gaussian} condition, which requires
the Laplace transform of the entries to be bounded
above by that of a Gaussian random variable with
the same variance.
This class includes, in particular, the Rademacher
distribution and the uniform distribution on a
symmetric interval.
For more general sub-Gaussian distributions, Augeri,
Guionnet and Husson~\cite{augeri2023largedeviations}
subsequently established, under suitable assumptions,
the universality of the GOE rate function sufficiently
close to the spectral edge, as well as its
non-universality for sufficiently large deviations.
More recently, Cook, Ducatez and Guionnet
\cite{cook2024largedeviation} obtained full
large-deviation principles for a broad class of
sub-Gaussian Wigner matrices and derived a variational
characterization of the corresponding rate functions
in terms of restricted spherical integrals.
A remarkable outcome of their analysis is that the
breakdown of the universality of the GOE rate function
is intimately related to the onset of localization
of the eigenvector associated with the largest
eigenvalue.

This phenomenon can be understood physically in terms
of two competing mechanisms by which a matrix can
develop an atypically large eigenvalue.
Indeed, recalling the variational characterization
of the largest eigenvalue of a real symmetric matrix
$H$,
\begin{equation}
    \lambda_{\max}
    =
    \max_{\substack{\bm u\in\mathbb R^N\\
                    \bm u^{\rm T}\bm u=1}}
    \bm u^{\rm T}H\bm u,
    \label{lambdamax}
\end{equation}
one can envisage two qualitatively different ways of
producing a large value of the corresponding
quadratic form.
In the first mechanism, the eigenvector remains
delocalized, with its weight spread over an extensive
number of components, and a large eigenvalue is
generated by a weak but coherent deformation of
$\mathcal O(N^2)$ matrix entries.
Since each entry is only weakly perturbed, the
leading-order cost of such a fluctuation depends
essentially on the variance of the entry distribution,
rather than on its detailed shape.
This mechanism is thus naturally associated with
the universal GOE rate function.
In the second mechanism, a finite fraction of the
squared norm of the eigenvector is concentrated on
a small subset of sites, possibly on a single site.
An anomalously large eigenvalue may then be generated
by a comparatively strong deformation of the matrix
entries involving these sites.
For localization on a single site, which we will
refer to as a \emph{hub}, these entries comprise
the corresponding row and column of the matrix,
including its diagonal element.
The cost of this fluctuation probes the entry
distribution beyond its Gaussian approximation
and is therefore, in general, non-universal.
For suitable entry distributions, both mechanisms
have a cost of order $N$ and can thus compete on
the same large-deviation scale.

The aim of the present work is to develop a physical
description of this competition within the replica
formalism and to obtain an explicit analytical
characterization of the resulting localization
transition for a family of sub-Gaussian entry
distributions.
Starting from the seminal work of Edwards and
Jones~\cite{Edwards_1976}, replica-based methods
have proved particularly fruitful in random matrix
theory, in part because they allow one to formulate
random matrix problems in the language of the
statistical mechanics of disordered systems
\cite{RodgersBray1988,Mezard_1987,Livan2018,Susca2021}.
In the present context, the largest eigenvalue
can be interpreted as the ground-state energy,
up to a sign and a normalization factor, of a
quadratic spherical spin-glass Hamiltonian.
Its large deviations can then be investigated
through the moments of the corresponding partition
function, by means of a suitable joint limit of
vanishing replica number and temperature
\cite{ParisiRizzo2009,Fyodorov2013,LeDoussal2025}.

An important difficulty arises, however, when
localization is allowed.
For delocalized configurations, a simple counting
in powers of $N$ shows that only the second cumulant
of the entry distribution contributes to the
leading-order replicated action.
Consequently, the latter can be expressed solely
in terms of the usual overlap matrix between
replicas, as in the Gaussian case.
In the presence of a macroscopically occupied
component of the eigenvector, by contrast, the
full cumulant generating function of the matrix
entries enters the action at leading order.
The conventional description in terms of the
overlap matrix is then no longer sufficient,
and a formal cumulant expansion would generate
an infinite hierarchy of higher-order overlaps.
To circumvent this difficulty, we resort to a
functional formulation of the replica method,
in which the order parameter is the empirical
distribution of the replicated vector components
across the sites
\cite{Livan2018,Susca2021,Venturelli2023}.
Related functional order-parameter formulations
have also proved useful in the study of sparse
random matrices, within both the supersymmetric
and the replica approaches
\cite{Fyodorov1991,MirlinFyodorov1991,Kuhn_2008}.
Here, by allowing the replica-space density to
contain a singular contribution accounting for
the localized weight, we are able to treat the
delocalized and localized mechanisms within
a unified framework.

As a concrete realization of this scenario,
we consider Wigner matrices with \emph{diluted}
Gaussian entries, obtained by multiplying
independent Gaussian variables by independent
Bernoulli variables of mean $p$, and rescaling
the entries so as to keep their variance fixed.
The parameter $0<p\leq 1$ thus interpolates
between the GOE at $p=1$ and the limit of
strong dilution as $p\to0$.
Importantly, in the present work $p$ is kept
fixed as $N\to\infty$, so that the matrix
remains in the dense Wigner regime, despite
a finite fraction of its entries being zero.
This model provides a particularly convenient
setting in which to investigate the breakdown
of large-deviation universality: while its
typical spectral properties are those of
a Wigner matrix, its entry distribution is
not sharply sub-Gaussian for any $p<1$.
Furthermore, its cumulant generating function
has a simple analytical form, with different
quadratic behaviors for small and large
values of its argument.
As we shall see, these properties allow for
a substantial simplification of the functional
saddle-point equations.

For this family of matrices, we find two
competing branches of the right large-deviation
rate function: a universal GOE branch, associated
with a delocalized eigenvector, and a non-universal
branch, associated with an eigenvector carrying
a finite fraction $\varepsilon$ of its squared norm
on a single site.
We obtain an explicit parametric representation
of the latter branch and determine the transition
point $x_c(p)$ at which it becomes favourable.
Remarkably, for every fixed $0<p<1$, our solution
exhibits a first-order localization transition:
the localized weight $\varepsilon$ jumps
discontinuously from zero to a finite value at
$x=x_c(p)$, while the rate function itself is
continuous but exhibits a downward discontinuity
in its first derivative.
The resulting non-convexity of the rate function
has an important consequence for the statistical
mechanics of the problem: 
the physical rate function cannot be
reconstructed by a standard Legendre--Fenchel
transform of the scaled cumulant generating
function of $\lambda_{\max}$, since such a
procedure would only yield its lower convex
envelope~\cite{Touchette2009}.
It is therefore essential, within the replica
calculation, to retain the information encoded
in the individual stationary branches, including
those that do not globally dominate the
exponentially tilted ensemble.

We also investigate the two singular limits
$p\to1$ and $p\to0$, in which the discontinuity
of the localized weight vanishes, while the
transition point moves, respectively, to infinity
and towards the upper edge of the semicircle.
In both limits, we identify distinct scaling
regimes and obtain the corresponding scaling
functions.
In particular, in the strong-dilution limit,
we recover the rate function recently obtained
by Augeri and Basak~\cite{AugeriBasak2023}
for the largest eigenvalue of supercritical
sparse Wigner matrices, despite the different
order in which the large-$N$ and small-$p$
limits are taken.

Finally, an important aspect of our work is
the connection between the replica approach
and the rigorous probabilistic results of
Cook, Ducatez and Guionnet
\cite{cook2024largedeviation}.
For diluted Gaussian entries, we show that
the replica-symmetric saddle-point equations
coincide with the stationarity conditions
of their variational formula, with an explicit
identification of the corresponding order
parameters.
The numerical results reported in
Ref.~\cite{cook2024largedeviation} for the
particular case $p=1/2$, including the
discontinuous onset of localization, are
recovered within our approach.
Our calculation thus provides an analytical
parametrization of the solutions of this
variational problem for arbitrary dilution
$0<p<1$, together with a quantitative description
of the transition and its limiting regimes.
More broadly, it illustrates how a functional
replica formulation can provide a physical
interpretation of rigorous large-deviation
results for non-Gaussian random matrices,
and suggests a possible route to the study
of more general ensembles in which rare
spectral fluctuations are accompanied by
localization phenomena.

The remainder of the paper is organized as follows.
In the next two subsections, we define the model and
the relevant observables, and summarize our main results.
In Sec.~II, we develop the functional replica formalism
for the calculation of the scaled cumulant generating
function of the largest eigenvalue, discuss the emergence
of localization from a simple power-counting argument,
and derive the corresponding saddle-point equations
within a replica-symmetric Ansatz.
In Sec.~III, we solve these equations for the diluted
Gaussian model, obtain a parametric representation of
the rate function, and characterize the localization
transition.
In Sec.~IV, we establish the connection between our
replica approach and the rigorous variational formula
of Cook, Ducatez and Guionnet
\cite{cook2024largedeviation}.
In Sec.~V, we propose a mechanical analogy that provides
further physical insight into the competition between
localized and delocalized fluctuations.
Finally, Sec.~VI contains our conclusions and perspectives
for future work.
Several technical aspects of the calculation are relegated
to the Appendices, where we also derive the far-right
asymptotics of the rate function, establish the first-order
character of the localization transition, and investigate
in detail the scaling regimes arising in the weak- and
strong-dilution limits.

\subsection{Model and observables}
\label{sec:model}
We consider a Wigner matrix, i.e.~a matrix $H$ constructed as follows. Let $(X\ij)_{1\leq i\leq j\leq N}$ be independent and identically distributed (i.i.d.)~random variables, distributed according to the density $\nu(y)$, which we take for simplicity to have zero mean and unit variance. Then $H$ is the real symmetric matrix with entries
\begin{equation}
    H_{ij} = \sqrt{ \frac{2^{\delta\ij }}{N} } X\ij .
    \label{eq:def_entries}
\end{equation}
With this normalization, and under the assumptions on $\nu$ considered below,
the empirical spectral distribution converges as $N\to\infty$ to the standard
Wigner semicircle law
\begin{equation}
    \sigma(x)
    =
    \frac{1}{2\pi}\sqrt{4-x^2}\,
    \mathbf{1}_{\{|x|\leq 2\}} ,
    \label{eq:semicircle}
\end{equation}
hence with limiting bulk spectral support $[-2,2]$. 

Let us introduce for $t\in \mathbb R$ the matrix-element cumulant generating function (CGF)
\begin{equation}
    \Lambda_\nu(t) \equiv \ln \int_{\mathbb R} \dd{y} \nu(y) \, \mathrm e^{t y}
    = \sum_{n=1}^\infty \frac{\kappa_n}{n!}t^n,
    \label{eq:def_lambda}
\end{equation}
where $\kappa_n$ are the cumulants of $\nu(y)$.
Following~\cite{cook2024largedeviation,augeri2023largedeviations}, we set from now on $\kappa_2=1$ and call
\begin{equation}
    A\equiv \sup_{t \in \mathbb{R}} \frac{2}{t^2} \Lambda_\nu(t) \;.
    \label{eq:criterium}
\end{equation}
Since $\Lambda_\nu(t) \sim t^2/2$ for small $t$, one must have $A \geq 1$.
The distribution $\nu(y)$ is said to be
sub-Gaussian if  $1 \leq A<\infty$, whereas if $A=1$ one calls it \textit{sharply} sub-Gaussian.

In this paper we will be interested in $\lambda_{\max} $, the largest eigenvalue of $H$. In the large-$N$ limit, for such Wigner matrices, $\lambda_{\max}$ converges to the upper edge, i.e.~$\lambda_{\max} \to 2 $. Its typical fluctuations are of 
$\mathcal O(N^{-2/3})$, and they are described by the celebrated Tracy--Widom distribution for
the orthogonal symmetry class~\cite{TracyWidom1996,LeeYin2014}.
The atypical fluctuations with $\lambda_{\max}>2$ (beyond the Tracy--Widom regime~\cite{majumdar2014top,Majumdar2020}) are described by a large deviation form with speed $N$ and an associated rate function $\rate(x)$ such that 
\begin{equation}
    \text{Prob}(\lambda_{\max} \simeq x) \asymp \ee^{-N \rate(x)},
    \label{eq:large_dev}
\end{equation}
for $x \geq 2$. 
For the Gaussian case, its form $\rate(x)=\gaussrate(x)$ is known analytically and is given by \cite{BenArousDemboGuionnet2001,Majumdar2009}
\begin{equation}
    \gaussrate(x) = \frac{x}{4}\sqrt{x^2-4}+\ln\left( \frac{x-\sqrt{x^2-4}}{2} \right) \, , \qquad {\rm for} \qquad x\geq  2.
    \label{eq:vergassola}
\end{equation}

For sub-Gaussian matrices, the rigorous result recently obtained in Refs.~\cite{cook2024largedeviation,augeri2023largedeviations} implies that
\begin{enumerate}[(i)]
    \item if $A=1$, then $\rate(x) = \gaussrate(x)$, whereas
    \item if $A>1$, then
\begin{equation} \label{I_transition}
    \rate(x) = \
    \begin{dcases}
        \gaussrate(x), & x<x_c,\\
        \rate_{\rm loc}(x) < \gaussrate(x), & x>x_c,
    \end{dcases}
\end{equation}
for a certain threshold value $x_c$. The function $\rate_{\rm loc}(x)$ (for $x>x_c$) is not expected to be universal with respect to the choice of the distribution $\nu$.

\end{enumerate}

This transition at $x=x_c$ was found to coincide with the localization of the
eigenvector associated to $\lambda_{\rm max}$~\cite{cook2024largedeviation} (and hence the subscript ``loc'' in the rate function $\rate_{\rm loc}(x)$): below the
threshold, the top eigenvector is delocalized, while beyond it, a finite fraction of its
squared norm is carried by a few components; under the assumptions satisfied by the
model studied in this paper (see below), it is actually carried by a single component, of squared magnitude $\alpha^*_x$. 

Note that neither the threshold $x_c$, nor the function $I_\textrm{loc}(x)$, were computed explicitly in Ref.~\cite{cook2024largedeviation} (or elsewhere).
The
numerical evaluation of the rigorous variational formula in
Ref.~\cite{cook2024largedeviation}, for entries distributed as
$\frac12\delta_0+\frac12\mathcal N(0,2)$, indicates that $\alpha^*_x$ jumps
discontinuously from $0$ to $\simeq0.28$ at the threshold $x_c\simeq 2.52$ (called $x_\mu$ therein). 
Whether
such a jump, and a single transition, occur in general was left open. 

Our aim below will be to obtain a physical derivation of this transition,
and to compute $\rate(x)$ analytically for a specific class of  $\nu(y)$: that of the \textit{diluted} Gaussian distribution. 
For the dilution parameter $0 < p \leq 1$, the entries of the matrix $X$
read
\begin{equation}
    \label{def_diluted}
X_{ij}=\frac{1}{\sqrt{p}}\, G_{ij} \, (B_p)_{ij}  , \qquad  i \leq j  \;,
\end{equation} 
where $G_{ij}$ are i.i.d.~Gaussian random variables for which $\Lambda_\nu(t)=t^2/2$,
while $(B_p)_{ij}$ are i.i.d.~Bernoulli random variables of mean $p$, independent of the $G_{ij}$'s.
The symmetric matrices $H$ are then constructed from~\eqref{eq:def_entries}. It is easy  to check that the variables $X_{ij}$'s are sub-Gaussian for $p\in(0,1)$ (and that the distribution $\nu(y)$ is symmetric), with a CGF given by
    \begin{equation}
        \Lambda_\nu(t) = \ln( 1-p+p \ee^{\frac{t^2}{2p}}), \qquad \text{with} \qquad \Lambda_\nu(t) \sim \begin{dcases}
        t^2/2, & |t|\ll 1,\\
        t^2/(2p)+\ln p, & |t| \gg 1, \quad 
        \end{dcases}
        \label{eq:diluted_Gaussian}
    \end{equation}
and $A=1/p$ (see \cref{eq:criterium}). Note that in this case $\Lambda_\nu(t)$ is essentially quadratic for both small and large arguments, which will allow explicit results in the following.

We stress that the dilution parameter $p$ is kept fixed as $N\to\infty$.
Thus, although a fraction $1-p$ of the matrix entries vanish, each row
still contains $\mathcal O(N)$ nonzero entries, and the ensemble remains
in the Wigner regime with the $N^{-1/2}$ scaling of
Eq.~\eqref{eq:def_entries}. This should be distinguished from the
conventional sparse-matrix regime, in which the probability of a nonzero
entry scales as $p_N\sim c/N$, so that each row contains only
$\mathcal O(1)$ nonzero entries. The latter regime has qualitatively
different spectral properties, including localized states and singular
features in the density of states
\cite{Kirkpatrick_1972,Evangelou_1992,BiroliMonasson1999,Bauer2001,SemerjianCugliandolo2002,golinelli2003statistics,Kuhn_2008,Rogers_2008,AltDucatezKnowles2023,Tapias2023,cugliandolo2024multifractal}.

\subsection{Main results}

We now summarize our main results. We study the diluted Gaussian model defined above with fixed parameter $0<p < 1$ in the limit $N \to +\infty$. Using the replica method, we compute the rate function $I(x)$ for the largest eigenvalue defined in 
\eqref{eq:large_dev}. We find that it exhibits two branches, with a transition at a critical value $x=x_c(p)>2$. As in Eq.~\eqref{I_transition}, the GOE branch $I_{\rm GOE}(x)$ describes the large deviations for $x<x_c(p)$. For $x>x_c(p)$ we find that $I(x)=I_{\rm loc}(x)$ is given by
\begin{equation}
    I_{\rm loc}(x)= \frac{s}{2}\,x-  \ln\left[
        \frac{1-p}{\sqrt{D_0}}
        +\frac{p}{\sqrt{D_1}}
    \right]
    +\frac12\ln U
    -\frac{s(1-\ddelta)}{2U}
    +\frac{s^2}{4}(1-\ddelta)^2
    -\frac{s^2}{4p}\ddelta^2 \;, \label{Iloc_intro}
\end{equation}
where $U=U(x)= \frac{1}{2}(x - \sqrt{x^2-4})$ (equivalently $x=U+1/U$), 
while $s$ and $\varepsilon$ are obtained by solving the following system of two equations:
\begin{align}
    &U+s(1-\ddelta)
    =
    \frac{
        (1-p)D_0^{-3/2}
        +
        pD_1^{-3/2}
    }{
        (1-p)D_0^{-1/2}
        +
        pD_1^{-1/2}
    } , \label{eq:guionnet-U-explicit-intro}\\
    &s\left(1-\frac1p\right)\ddelta^2
    +2\left(\frac1U-s\right)\ddelta
    +\left(U+s-\frac1U\right)=0 \;.
    \label{eq:ddelta-2-intro}
\end{align}
Here $D_0$ and $D_1$ denote the two combinations
\begin{align}
    D_0
    =
    \frac1U-s(1-\ddelta), \qquad {\rm and} \qquad 
    D_1
    = D_0-\frac{s\varepsilon}{p}.
    \label{eq:guionnet-D1-intro}
\end{align}
The equations (\ref{eq:guionnet-U-explicit-intro}) and (\ref{eq:ddelta-2-intro}) must be solved under the constraints
\begin{equation}
    U>0,
    \qquad s>0, \qquad
    0\leq\ddelta<1,
    \qquad
    D_1>0.
    \label{eq:guionnet-domain_main-intro}
\end{equation}
Another equivalent parametric representation of the rate function $I_{\rm loc}(x)$ is given in Section~\ref{sec:genp}.

Let us denote $\vb u_{\rm max}$ the eigenvector of $H$ associated to $\lambda_{\rm max}$, normalized to unity, i.e.~$\sum_i u_{\rm max,i}^2=1$.
In the GOE phase this eigenvector is delocalized, i.e.~all its components $u_{\rm max,i}$ are of $\mathcal O(1/\sqrt{N})$. 
Instead, the localized branch corresponds to a phase where $\vb u_{\rm max}$ is localized.
More precisely, one of its components, say 
$u_{\rm max,1}$, is of $\mathcal O(1)$, 
while the other components are of $\mathcal O(1/\sqrt{N})$. In fact, within the replica method the parameter $\ddelta$ can be identified with $u_{\rm max,1}^2$, see Section \ref{sec:hub} with $|u_{\rm max,1}|\equiv z_0$. Hence,
the localized phase corresponds to $\ddelta>0$. The value $\ddelta=0$ is always a solution of Eqs.~\eqref{eq:guionnet-U-explicit-intro} and~\eqref{eq:ddelta-2-intro}, implying $s=1/U(x)-U(x)$ and $D_1=D_0=U(x)$, which, once inserted in \eqref{Iloc_intro}, recovers exactly $I_{\rm GOE}(x)$ from \eqref{eq:vergassola}. Remarkably, we see that this localization-transition scenario is {consistent with} 
the findings of \cite{cook2024largedeviation} (see 
\cref{sec:comparison-CDG}
below for a more quantitative comparison). 

\begin{figure}
    \centering
    \includegraphics[width=0.45\linewidth]{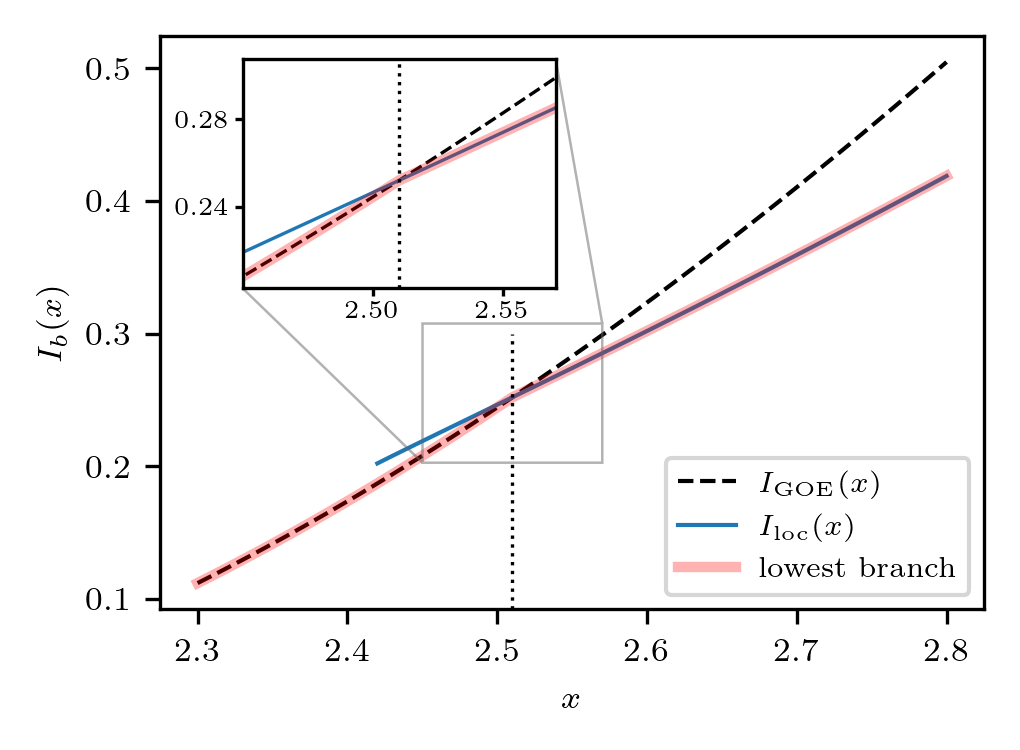}
    \put(-230,10){} 
    \caption{Branchwise rate $I_b(x)$ for $p=1/2$, see \cref{eq:Ib}. Dashed line: GOE branch $I_{\rm GOE}(x)$. Blue: lowest
    localized candidate $I_{\rm loc}(x)$, which exists only for 
    $x>x_\text{min}(p)\simeq 2.42$. Thick red:
    lowest of the two. Inset: zoom around the crossing. The dotted vertical line indicates $x_c(p)$.}
    \label{fig:vs_x-intro}
\end{figure}

\begin{figure}[t]
 \centering
 \includegraphics[width=0.93\linewidth]{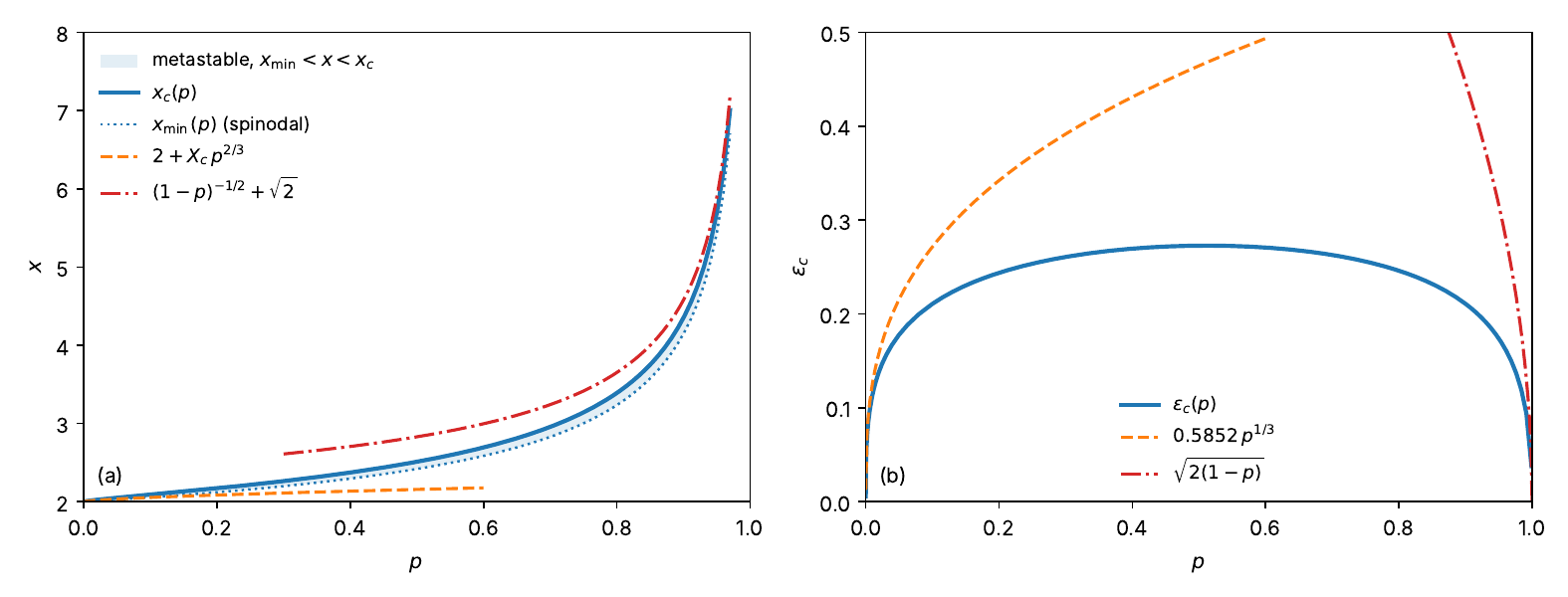}
 \caption{(a) Transition point $x_c(p)$ (solid line) and spinodal $x_{\rm min}(p)$
 (dotted line) as functions of the dilution parameter $p$; in the shaded region
 $x_{\rm min}<x<x_c$ the localized solution exists but is metastable. (b) Jump
 $\ddelta_c(p)$ of the weight of the localized component at the transition. Both are
 obtained from the parametric representation in \cref{sec:rate},
 Eqs.~\eqref{eq:x-q}--\eqref{eq:Delta-q}. Dashed and dash-dotted lines: the asymptotic
 behaviors $x_c\simeq2+X_c\,p^{2/3}$ and $\ddelta_c\simeq0.5852\,p^{1/3}$ for
 $p\to0^+$, Eq.~\eqref{eq:strong-threshold}, and $x_c\simeq(1-p)^{-1/2}+\sqrt2$ and
 $\ddelta_c\simeq\sqrt{2(1-p)}$ for $p\to1^-$, Eq.~\eqref{eq:weak-threshold-leading}.
 The approach to these asymptotes is shown in \cref{fig:xc-epsc-asymptotics}.}
 \label{fig:xc-epsc-vs-p}
\end{figure}

The two branches $I_{\rm GOE}(x)$ and $I_{\rm loc}(x)$ are plotted in Fig.~\ref{fig:vs_x-intro} for $p=1/2$. They intersect at $x=x_c(p)$
and one selects $I(x)= \min(I_{\rm GOE}(x), I_{\rm loc}(x))$, since these correspond to large deviation rate functions and $I(x)$ describes the most likely event. The transition point $x_c(p)$ is plotted in the left panel of Fig.~\ref{fig:xc-epsc-vs-p} as a function of $p$. It converges to the GOE edge $x_c=2$ as $p \to 0$ and diverges as $p \to 1$. Remarkably, the order parameter $\ddelta$ exhibits a jump at the transition, and its value $\varepsilon_c$ just above the transition is plotted in the right panel of Fig.~\ref{fig:xc-epsc-vs-p}. We see that it is non-monotonic as a function of $p$, and vanishes in the two limits $p \to 0$ and $p \to 1$.
Hence the transition is first-order, and this is also reflected in the rate function which exhibits a slope discontinuity at $x=x_c(p)$, which is studied in detail in Appendix~\ref{app:transition-order}.

These results are obtained below by using
a functional version of the replica method 
introduced in~\cite{Kuhn_2008} (see also \cite{Livan2018,Venturelli2023}). 
It allows to compute the $n$-th integer moments of the spherical integral~\eqref{eq:spherical-int} at inverse temperature $\beta$, in the large-$N$ limit, via a saddle-point method. Considering the replica-symmetric saddle point and performing, 
as in \cite{Fyodorov2013}, the continuation $n=s/\beta$ with $\beta \to +\infty$ (see Eq.~(\ref{eq:replica-trick}) below), we are able to compute the scaled cumulant generating function $\phi(s)$, defined in \eqref{eq:def-phi}. 
Upon a {branchwise Legendre transform, see \cref{sec:rate},} we finally obtain $I(x)$ as described above.

Clearly our replica approach is very different from the rigorous probabilistic method
used in~\cite{cook2024largedeviation}. {Nevertheless, for the diluted Gaussian model the
agreement is exact: in \cref{sec:comparison-CDG} we show that the two saddle-point
equations~\eqref{eq:guionnet-U-explicit-intro} and~\eqref{eq:ddelta-2-intro} coincide
with the stationarity conditions of the rigorous variational formula of
Ref.~\cite{cook2024largedeviation}, and that the corresponding rates coincide as well.}
Our calculation thus provides an explicit solution of that variational problem. In
particular, it yields $x_c(p)$ and $\ddelta_c(p)$ for any $p$ (see
\cref{sec:genp} and \cref{fig:xc-epsc-vs-p}), which for $p=1/2$ agree with the numerical
evaluation of Ref.~\cite{cook2024largedeviation}, with the identification
$\ddelta\equiv\alpha^*_x$.

Let us now inspect in more detail the properties of the rate function $I_{\rm loc}(x)$ in Eq.~(\ref{Iloc_intro}), 
which describes the large deviations for $x>x_c(p)$.
\begin{itemize}

\item
We find that in the limit $x \to +\infty$ it behaves as (see \cref{app:large-s})
\begin{equation}
    I_{\rm loc}(x)
    =
    \frac{p x^2}{4}
    -
    \frac12\ln x
    -
    \frac14
    +
    \frac14
    \ln\left(
        \frac{1-p}{p^5}
    \right)
    -
    \left(
        \frac{1-p}{p}
    \right)^{5/4}
    \frac1{\sqrt{x}}
    +
    \mathcal O(x^{-1}),
    \label{eq:large-x-rate}
\end{equation}
which can be compared to the result for the GOE (corresponding to $p=1)$
\begin{equation}
    \gaussrate(x)=\frac{x^2}{4}-\ln x-\frac12+\mathcal O(x^{-2}).
    \label{eq:large-x-rate-GOE}
\end{equation}
The far-right tail is associated with an increasingly
localized eigenvector, $\ddelta\to1$, and one finds for $x \to +\infty$
\begin{equation}
    \ddelta(x)=1-\frac{1}{\sqrt{p(1-p)}}\,\frac1x
    +\frac{(1-p)^{3/4}}{2p^{7/4}}\,\frac{1}{x^{3/2}}
    +\frac{p^2+2p-1}{2p^3}\,\frac{1}{x^2}
    +\mathcal O(x^{-5/2}).
    \label{eq:large-x-delta}
\end{equation}
We see in Eqs.~\eqref{eq:large-x-rate} and~\eqref{eq:large-x-delta} that the large-$x$ limit does not commute with the two limits $p \to 0$ and $p \to 1$, which we now analyze.

\item In the weak dilution limit $p\to1^-$, one finds that $x_c(p)$ diverges as $x_c(p) \simeq 1/\sqrt{1-p}$, and that the order parameter jump 
$\ddelta_c(p)$ vanishes as $\ddelta_c(p) \sim \sqrt{2 (1-p)}$. There are thus two relevant scaling regimes. The first one (macroscopic) is at fixed $\xi=x\sqrt{1-p}$. In that case we obtain (see Appendix~\ref{app:weak-dilution})
\begin{equation}
 \rate(x)-\gaussrate(x) \simeq \mathcal F(\xi),
 \qquad \text{with} \qquad
 \mathcal F(\xi)=
 \begin{cases}
 0,&0<\xi\leq1,\\[1mm]
 \displaystyle \frac{1-\xi^2}{4}+\frac12\ln\xi,&\xi>1 ,
 \end{cases}
 \label{eq:weak-F}
\end{equation}
where $\mathcal F(\xi)\simeq - \frac{1}{2} (\xi-1)^2$ for 
$\xi \to 1^+$. There is however a second, microscopic regime with fixed
$z= x - \frac{1}{\sqrt{1-p}}$, which re-establishes the first-order transition character, for which one finds
\begin{equation}
 \rate\!\left(x\right)-\gaussrate\!\left(x\right)
 \simeq (1-p) \mathcal G\left(x - \frac{1}{\sqrt{1-p}}\right),
 \label{eq:weak-G-def-intro}
\qquad {\rm with} \qquad  
 \mathcal G(z)=
 \begin{cases}
 0,&z\leq\sqrt2,\\[1mm]
 1-z^2/2,&z>\sqrt2.
 \end{cases}
\end{equation}
A plot of the scaling functions ${\cal F}(\xi)$ and ${\cal G}(z)$ is shown in Fig.~\ref{fig:weak-scaling}. 

\item In the strong-dilution limit $p \to 0^+$, one finds that $x_c(p) = 2 + \mathcal O(p^{2/3})$
and $\varepsilon_c(p) \sim \mathcal O(p^{1/3})$. There are again two relevant scaling regimes. In the macroscopic regime, i.e.~for fixed $x>2$, one finds that (see Appendix \ref{app:strong-dilution})
\begin{equation}
   I(x)= I_{\rm loc}(x) \simeq p {\cal J}(x) ,
\end{equation}
where ${\cal J}(x)=J(y(x))$ is displayed in \eqref{eq:strong-fixed-rate} and plotted in Fig.~\ref{fig:strong-fixed-rate}.
In the microscopic regime $x=2+p^{2/3}X$ with fixed $X$, one finds instead
\begin{equation}
 I(2+p^{2/3}X) \simeq p\,\mathcal H(X)\,,\qquad {\rm with} \qquad  
 \mathcal H(X)=\begin{cases}\displaystyle\frac23X^{3/2},&0<X\le X_c,\\[1mm]
 J_0,&X>X_c,\end{cases}
 \label{eq:strong-H}
\end{equation}
where $J_0= {\cal J}(2^+)\simeq  0.0823$
and $X_c\simeq 0.247877$. A plot of the scaling function ${\cal H}(X)$, together with a comparison with numerics, is shown in Fig.~\ref{fig:strong-scaling.2}.
\end{itemize}

Remarkably, our result~\eqref{eq:strong-fixed-rate} in the strong-dilution limit
coincides with the rate function obtained rigorously by Augeri and
Basak~\cite{AugeriBasak2023} in the sparse regime, where $N\to\infty$ and $p\to0$
simultaneously, with $\log N/N\ll p\ll1$, {and the large deviations have speed $Np$ (see
\cref{app:strong-dilution}). This agreement indicates that the limits $N\to\infty$ and
$p\to0$ commute for this observable.}

\section{Replica calculation of the scaled cumulant generating function}

The aim of this Section is to obtain the upper large-deviation tail of the distribution of the maximum eigenvalue of $H$. To this end, one introduces the largest-eigenvalue scaled cumulant generating function (SCGF), defined for real $s$ as
\begin{equation} \label{eq:def-phi}
\phi(s) = \lim_{N \to \infty} \, \frac{1}{N} \log \expval{\ee^{s \frac{N}{2} \lambda_{\max}}} \, ,
\end{equation}
where $\langle \ldots \rangle$ denotes an average over the random-matrix ensemble defined in Eq.~(\ref{eq:def_entries}). We use the shorthand notation SCGF here, which should not be confused with the shorthand notation CGF of the matrix elements, denoted $\Lambda_\nu(t)$ in \cref{eq:def_lambda}.
From $\phi(s)$ one can obtain the cumulants and the 
rate function $I(x)$ introduced earlier in \cref{eq:large_dev} by inverting
the Legendre--Fenchel transform~\cite{Touchette2009}
\begin{equation}
    \phi(s) = \sup_x \left[\frac{s}{2}x- \rate(x)  \right].
    \label{eq:legendre}
\end{equation}

To compute $\phi(s)$, we will build upon the statistical
mechanics approach to the largest eigenvalue problem
pioneered by Kabashima and Takahashi
\cite{KabashimaTakahashi2012}, and subsequently developed
by Susca, Vivo and K\"uhn in the context of the statistics
of the leading eigenpairs of sparse random matrices
\cite{SuscaVivoKuhn2019,SuscaVivoKuhn2021}.
The basic idea is to express the largest eigenvalue in
terms of the zero-temperature limit of the free energy
of an auxiliary spherical spin model, and to compute
the integer $n$-th moments of the corresponding
partition function using the replica method.
To access the large deviations of the largest eigenvalue,
rather than merely its typical value, we adopt and
significantly extend the approach of Fyodorov and
Le~Doussal~\cite{Fyodorov2013}, which relies on a
specific joint limit of vanishing replica number
$n$ and temperature, with $n\beta=s$ held fixed.

For a symmetric matrix $H$ and $\beta>0$, let
\begin{equation}
    \mathcal Z_N(\beta) = \int_{\mathbb R^N} \dd{\vb v} \ee^{\frac{\beta}{2}\vb v^T H\vb v} \delta(\abs{\vb v}^2-N),
    \label{eq:spherical-int}
\end{equation}
which formally represents the canonical partition function of $N$-dimensional vectors $\vb v$ on the sphere, at inverse temperature $\beta$.
From the Courant--Fischer theorem,
\begin{equation}
    \lambda_\mathrm{max} \geq \frac{ \vb v^T H\vb v}{ \vb v^T \vb v} = \frac{ \vb v^T H\vb v}{ N},
\end{equation}
where in the last equality we used that $|\vb v|^2=\vb v^T \vb v=N$ on the sphere, and the first inequality is saturated when $\vb v$ is the top eigenvector (normalized so that $|\vb v|^2=N$). Hence, one 
finds that $\lambda_{\max}$ is given by \cref{lambdamax},
where $\vb u$ is normalized to unity. 
For large $\beta$, one thus expects 
\begin{equation}
    \ln \mathcal Z_N(\beta)=\frac{\beta N}{2}\lambda_{\max}+\mathcal O(N\ln\beta) \, , \qquad {\rm as} \quad  \beta \to \infty \;.
\end{equation}
The replica calculation starts by considering an integer number $n$ of copies of the spherical partition function~\eqref{eq:spherical-int}, and subsequently analytically continuing the resulting expression to real $n$. In the zero-temperature limit, one takes $n=s/\beta$ \cite{Fyodorov2013}, so that 
$[\mathcal Z_N(\beta)]^n=\mathrm e^{\frac{Ns}2\lambda_{\max}+\mathcal O(Ns\ln\beta/\beta)}$, and one can thus formally obtain
\begin{equation}
    \expval{\ee^{s \frac{N}{2} \lambda_{\max}}} = \lim_{\beta \to \infty} \lim_{n\to s/\beta} \expval{[\mathcal Z_N(\beta)]^n},
    \label{eq:replica-trick}
\end{equation}
which allows to compute $\phi(s)$ defined in~\eqref{eq:def-phi} from the moments of the partition function ${\cal Z}_N(\beta)$.

The next step in the calculation consists in taking the average of the replicated partition function over the random entries of the matrix $H$. 
This leads to
\begin{align}
    \expval{[\mathcal Z_N(\beta)]^n} &= \int_{\mathbb{R}^{n N}} \left[ \prod_{\alpha=1}^n \dd{\vb v_\alpha} \delta\left( \abs{\vb v_\alpha}^2-N \right)  \right]
    \expval{\exp(\frac{\beta}{2} \sum_\alpha \sum\ij v_{i\alpha} H\ij v_{j\alpha}  )}_H \n\\
    &=\int_{\mathbb{R}^{n N}} \left[ \prod_{\alpha=1}^n \dd{\vb v_\alpha} \delta\left( \abs{\vb v_\alpha}^2-N \right)  \right]
    \exp[\sum_{i<j} \Lambda_\nu\left(\frac{\beta}{\sqrt{N}} \sum_\alpha  v_{i\alpha}  v_{j\alpha} \right) + \sum_i \Lambda_\nu\left(\frac{\beta}{\sqrt{2N}} \sum_\alpha  v_{i\alpha}^2 \right) ],
    \label{eq:avg_over_H}
\end{align}
where the sums over latin indices run from 1 to $N$, while those over greek indices run from 1 to $n$ in replica space (here and henceforth). The function $\Lambda_\nu(t)$ in the second line is the CGF introduced in \cref{eq:def_lambda}, and the variances are scaled with $N$ as prescribed by \cref{eq:def_entries}. In the following we will often denote the component index $i$ as a \textit{site} index.

 \subsection{Universality versus localization}
\label{sec:universality}

A few comments are already in order.
Naively, one would be tempted to expand the second line of \cref{eq:avg_over_H} using
\begin{equation}
    \Lambda_\nu\left(\frac{\beta}{\sqrt{N}} \sum_\alpha  v_{i\alpha}  v_{j\alpha} \right) = \frac{\beta^2\kappa_2 }{2N} \left(\sum_\alpha  v_{i\alpha}  v_{j\alpha}\right)^2 + \order{\frac{1}{N^2}},
    \label{eq:naive_estimate}
\end{equation}
where we assumed for simplicity $\nu(y)$ to be symmetric (we recall that we have fixed here the variance $\kappa_2=1$).
This way the resulting action at leading order for large $N$ would be exactly the same as in the Gaussian case, and the calculation would inevitably lead to $\rate(x) = \gaussrate(x)$ (see e.g.~\cite{VivoLesHouches2024} for a pedagogical derivation, and \cref{sec:continuum} below). Indeed, this explains the universality of the scaling function $\gaussrate(x)$ found across a wide range of distributions $\nu(y)$.
Yet, as we argue below,
the Gaussian
universality of the right large-deviation function can break down in the
presence of localization. 
This follows directly from a simple counting
argument in powers of $N$.

Let us first assume that the integral in~\eqref{eq:avg_over_H} is dominated by fully delocalized configurations, for which
$v_{i\alpha}=\mathcal O(1)$ for every site $i$ and replica $\alpha$ (we recall that $\sum_i v_{i\alpha}^2=N$). 
The arguments of the CGF 
$\Lambda_\nu$ in~\eqref{eq:avg_over_H} are 
then of order 
\bea
    \frac{\beta}{\sqrt N}
    \sum_\alpha v_{i\alpha}v_{j\alpha}
    =
    \mathcal O(N^{-1/2}) \, , \qquad \frac{\beta}{\sqrt N}
    \sum_\alpha v_{i\alpha}^2
    =
    \mathcal O(N^{-1/2})\, .
\eea
Expanding $\Lambda_\nu$ in cumulants, the contribution of the $k$th
cumulant to the sum over the $\mathcal O(N^2)$ matrix
elements therefore scales as
\begin{equation}
    N^2
    \left(
        N^{-1/2}
    \right)^k
    =
    N^{2-k/2}.
    \label{eq:cumulant-counting-deloc}
\end{equation}
The variance term, $k=2$, produces a contribution of order $N$ 
in the argument of the exponential in~\eqref{eq:avg_over_H},
which is the expected scaling for a partition sum, and is
consistent with a non-trivial $\phi(s)$ as in Eq.~(\ref{eq:def-phi}). 
Furthermore, we see that all higher
cumulants give subextensive contributions. In particular, for a
symmetric distribution, the first correction comes from $\kappa_4$ and
is only of $\mathcal O(1)$,
as compared to $N$. It follows that, for a delocalized saddle, the leading 
 $\mathcal O(N)$
action
depends only on the variance $\kappa_2=1$, and is therefore identical to
the Gaussian one. This is the replica counterpart of the universal GOE
branch of the rate function.

Suppose now that the integral in~\eqref{eq:avg_over_H} is dominated instead by \textit{localized} configurations, for which a finite fraction of the
norm becomes 
concentrated on one site. Suppose, for example, that
\begin{equation}
    v_{1\alpha}
    =
    \sqrt N\,z_\alpha,
    \qquad
    z_\alpha=\mathcal O(1),
    \label{eq:localized-counting}
\end{equation}
while the remaining components $v_{j\alpha}$, for $j\geq2$, remain of
$\mathcal{O}(1)$.
For every matrix element coupling the localized site $i=1$ to the
bulk $j >1$, one now has
\begin{equation}
    \frac{\beta}{\sqrt N}
    \sum_\alpha
    v_{1\alpha}v_{j\alpha}
    =
    \beta
    \sum_\alpha
    z_\alpha v_{j\alpha}
    =
    \mathcal O(1).
    \label{eq:hub-bulk-counting}
\end{equation}
There are $\mathcal O(N)$ such matrix elements, hence their
total contribution to the exponent in
Eq.~\eqref{eq:avg_over_H} is of $\mathcal O (N)$ --- but it now involves the
\emph{full} cumulant generating function,
\begin{equation}
    \sum_{j=2}^N
    \Lambda_\nu
    \left(
        \beta
        \sum_\alpha
        z_\alpha v_{j\alpha}
    \right)
    =
    \mathcal O(N).
    \label{eq:hub-bulk-full-CGF}
\end{equation}
Equivalently, if one formally expands this expression in cumulants,
every cumulant contributes at order $N$. Thus the non-Gaussian
structure of the entry distribution survives in the leading action
once a localized component is present. Note that there is in addition a contribution from the diagonal element of the
localized site, whose argument scales as
\[
    \frac{\beta}{\sqrt{2N}}
    \sum_\alpha v_{1\alpha}^2
    =
    \beta\sqrt{\frac N2}
    \sum_\alpha z_\alpha^2.
\]
For the diluted Gaussian distribution considered below,
$\Lambda_\nu(t)\sim t^2/(2p)$ at large $|t|$ (see \cref{eq:diluted_Gaussian}), so that this single
diagonal term is itself of 
$\mathcal O(N)$, and also contributes to the
localized large-deviation cost.

This counting gives a simple physical interpretation of the two
mechanisms anticipated in the Introduction. In the delocalized regime
all matrix elements probe only the quadratic neighborhood of
$\Lambda_\nu(t)$ around the origin, and the leading action is
universal. In a localized regime, the matrix elements connected to the
localized component probe finite, or even large, arguments of the CGF,
and the leading action retains detailed information about the entry
distribution.

This observation also explains why the standard overlap matrix
\begin{equation}
    Q_{\alpha\beta}
    \equiv
    \frac1N
    \sum_{i=1}^N
    v_{i\alpha}v_{i\beta}
    \label{eq:def_overlap}
\end{equation}
is no longer sufficient to describe the problem. In the delocalized
regime, the quadratic term in $\Lambda_\nu$ produces an interaction
which can be expressed entirely in terms of $Q_{\alpha\beta}$.
Once localization is allowed, however, the full function
$\Lambda_\nu$ enters at leading order; a formal cumulant expansion
would generate an infinite hierarchy of higher-order overlaps
such as $Q_{\alpha \beta \gamma \delta}$ etc. 
One possible way to circumvent this issue is to invoke the functional generalization of the Hubbard--Stratonovich transformation introduced by Mirlin and Fyodorov in the context of supersymmetry~\cite{Fyodorov1991,AkarapipattanaEvnin2023,SafonovaFeigelmanKravtsov2025,SafonovaLunkinFeigelman2026,evnin2026}. Instead, in this work
we will use replicas and retain the full distribution of the
replica-space vectors~\cite{Livan2018}, which motivates the continuous order parameter
introduced in the next Section.

\subsection{Replica-density formulation}
\label{sec:continuum}
Let us introduce the
empirical density in replica space
\begin{equation}
    \mu(\vec{y}) \equiv \frac{1}{N} \sum_{i=1}^N \prod_{\alpha=1}^n \delta (y_\alpha-v_{i\alpha}) .
    \label{eq:def_mu}
\end{equation}
By following standard steps~\cite{Livan2018,Susca2021,Venturelli2023}
whose details are given in \cref{app:derivation_action},
one can thus rewrite the replicated partition function~\eqref{eq:avg_over_H} as
\begin{equation}
    \expval{[\mathcal Z_N(\beta)]^n} \propto \int \mathcal{D}\mu \, \mathcal{D}\hat \mu \, \left[  \prod_{\alpha=1}^n \delta \left(  \int \dd{\vec{y}} y_\alpha^2\, \mu(\vec y)-1 \right) \right] \ee^{N \mathcal{S}\z_n[\mu , \hat \mu]  },
    \label{eq:func_rep}
\end{equation}
with the action
\begin{align}
    \mathcal{S}_n\z[\mu , \hat \mu] \equiv & - i \int \dd{\vec{y}} \mu(\vec{y}) \hat \mu(\vec{y}) 
    + \frac{N}{2}  \int \dd{\vec{y}} \dd{\vec{w}} \mu(\vec{y}) \mu(\vec{w}) 
    \Lambda_\nu\left( \frac{\beta}{\sqrt{N}} \vec{y} \cdot \vec{w}\right) \n\\
    &
    + \int \dd{\vec{y}} \mu(\vec{y}) \left[ \Lambda_\nu\left( \frac{\beta}{\sqrt{2N}} \vec{y} \cdot \vec{y}\right) - \frac12 \Lambda_\nu\left( \frac{\beta}{\sqrt{N}} \vec{y} \cdot \vec{y}\right) \right]
    + \ln \int \dd{\vec{y}} \ee^{i  \hat \mu(\vec{y}) }  .
    \label{eq:action}
\end{align}
Above we introduced the conjugate field $\hat \mu(\vec x)$ to enforce the Jacobian of the change of variables~\eqref{eq:def_mu},
while we note that the spherical constraint has now been turned into a constraint on the ``variance'' of the field $\mu(\vec y)$. 
Moreover, we remark that
the standard overlap matrix in \cref{eq:def_overlap} can be recovered as
\begin{equation}
    Q\ab = \int \dd{\vec y} \mu(\vec y) \, y_\alpha y_\beta  \, , \qquad Q_{\alpha \alpha} = 1,
\end{equation}
where the last equation comes from the spherical constraint~\eqref{eq:func_rep}.
This relation will also allow us to show explicitly, at the end of
this subsection, that for Gaussian entries (i.e.~for the GOE) the functional formulation
reduces to the usual overlap-matrix replica theory, without requiring
replica symmetry at this stage.

In the following, since we are interested in the large-$N$ limit, we will assume that the functional integral in \cref{eq:func_rep} is dominated by the saddle points of the action~\eqref{eq:action}. This allows us to immediately get rid of the conjugate field $\hat \mu(\vec x)$ by optimizing the action with respect to it first:
\begin{equation}
    0 \equiv \fdv{\mathcal{S}\z_n}{\hat \mu(\vec{x})}
    = - i \mu(\vec{x})
    +i  \frac{ \ee^{i  \hat \mu(\vec{x}) }}
    {\int \dd{\vec{y}} \ee^{i  \hat \mu(\vec{y}) }}  .
    \label{eq:saddle_muhat}
\end{equation}
Solving for $\hat \mu(\vec y)$ and replacing it into~\eqref{eq:action} leads to the reduced action
\begin{align}
    \mathcal{S}\z_n[\mu] = &-  \int \dd{\vec{y}} \mu(\vec{y}) \ln \mu(\vec{y}) 
    + \frac{N}{2}  \int \dd{\vec{y}} \dd{\vec{w}} \mu(\vec{y}) \mu(\vec{w}) 
    \Lambda_\nu\left( \frac{\beta}{\sqrt{N}} \vec{y} \cdot \vec{w}\right) \n\\
    &    + \int \dd{\vec{y}} \mu(\vec{y}) \left[ \Lambda_\nu\left( \frac{\beta}{\sqrt{2N}} \vec{y} \cdot \vec{y}\right) - \frac12 \Lambda_\nu\left( \frac{\beta}{\sqrt{N}} \vec{y} \cdot \vec{y}\right) \right],
    \label{eq:action-simplified}
\end{align}
which can be read as the free energy of a gas of $N$ particles located at positions $\vec v_i\in\mathbb R^n$ in replica space, with entropy $-\int\mu\ln\mu$, and a pairwise interaction set by $\Lambda_\nu$ (up to a self-interaction correction)~\cite{kurchan2016}.
We finally augment this action by adding a Lagrange multiplier $\theta$ which enforces the normalization
of $\mu (\vec x)$, and $n$ more Lagrange multipliers $\vec \lambda $ to enforce the spherical constraint (we let all of them be weighted by $\beta$ in the action, so that they do not trivialize in the $\beta\to\infty$ limit required by \cref{eq:replica-trick}). This leads to
\begin{align}
    \mathcal{S}_n[\mu ; \theta, \vec \lambda] =& -  \int \dd{\vec{y}} \mu(\vec{y}) \ln \mu(\vec{y}) 
    + \frac{N}{2}  \int \dd{\vec{y}} \dd{\vec{w}} \mu(\vec{y}) \mu(\vec{w}) 
    \Lambda_\nu\left( \frac{\beta}{\sqrt{N}} \vec{y} \cdot \vec{w}\right) 
    \n\\ &
    + \int \dd{\vec{y}} \mu(\vec{y}) \left[ \Lambda_\nu\left( \frac{\beta}{\sqrt{2N}} \vec{y} \cdot \vec{y}\right) - \frac12 \Lambda_\nu\left( \frac{\beta}{\sqrt{N}} \vec{y} \cdot \vec{y}\right) \right] \n\\
    &+  \beta\theta \left[\int \dd{\vec y}\mu(\vec y)-1\right] 
    + \beta\sum_{\alpha=1}^n \lambda_\alpha \left[ \int \dd{\vec{y}} y_\alpha^2 \mu(\vec y) -1\right],
    \label{eq:action-interacting}
\end{align}
and thus from \cref{eq:func_rep} we obtain
\begin{equation}
    \expval{[\mathcal Z_N(\beta)]^n} \asymp \int \mathcal{D}[\mu; \mathrm i\theta, \mathrm i\vec \lambda] \,  \ee^{N \mathcal{S}_n[\mu;\theta,\vec \lambda]  },
    \label{eq:Zn-int}
\end{equation}
which we will study below. Note that until now the formulae are quite general and valid for an arbitrary CGF $\Lambda_\nu(t)$. 

Evaluating the functional integral~\eqref{eq:Zn-int} exactly for finite $N$ is quite difficult. In the following, we will evaluate the leading asymptotics of this integral in the large-$N$ limit, which allows to compute the SCGF defined in \eqref{eq:def-phi}. This is done via the saddle-point method in replica space, which leads to
\begin{equation}
    \expval{[\mathcal Z_N(\beta)]^n} \asymp \ee^{N \mathcal{S}_n[\mu^*;\theta^*,\vec \lambda^*]},
\end{equation}
with $\mu^*,\theta^*,\vec \lambda^*$ chosen in order to maximize the action $\mathcal{S}_n$ in Eq.~(\ref{eq:action-interacting}). Using \cref{eq:def-phi,eq:replica-trick} and assuming that the limits commute with the $\log$, we will then obtain
\begin{equation}
    \phi(s) = \lim_{\beta \to \infty} \mathcal{S}_{s/\beta}[\mu^*;\theta^*,\vec \lambda^*].
    \label{eq:link-S-phi}
\end{equation}

\noindent{\bf Recovering the GOE result.} Let us first show explicitly that
the replica-density formulation reduces, for Gaussian entries, to the
usual overlap-matrix replica formulation, which is then treated 
with the approach of Ref.~\cite{Fyodorov2013}.
For Gaussian entries,
$\Lambda_\nu(t)=\frac{t^2}{2}$.
The two diagonal contributions in the second line of
Eq.~\eqref{eq:action-interacting} then cancel exactly, while the
interaction term becomes
\begin{equation}
    \frac{\beta^2}{4}
    \int \dd{\vec y}\dd{\vec w}\,
    \mu(\vec y)\mu(\vec w)
    (\vec y\cdot\vec w)^2
    =
    \frac{\beta^2}{4}
    \sum_{\alpha,\beta}Q_{\alpha\beta}^2
    =
    \frac{\beta^2}{4}\Tr Q^2.
    \label{eq:GOE-interaction-Q}
\end{equation}
Importantly, in this case the Gaussian form of the replica-space
density follows directly from the saddle-point equations, rather than
being an additional Ansatz. Indeed, varying
Eq.~\eqref{eq:action-interacting} with respect to $\mu(\vec x)$ gives
\begin{equation}
    0
    =
    -\ln\mu(\vec x)-1
    +\frac{\beta^2}{2}
    \int\dd{\vec w}\,
    \mu(\vec w)(\vec x\cdot\vec w)^2
    +\beta\theta
    +\beta\sum_{\alpha}
    \lambda_\alpha x_\alpha^2 .
    \label{eq:GOE-mu-saddle}
\end{equation}
Using the definition of the overlap matrix,
\begin{equation}
    \int\dd{\vec w}\,
    \mu(\vec w)(\vec x\cdot\vec w)^2
    =
    \sum_{\alpha,\beta}
    x_\alpha Q_{\alpha\beta}x_\beta ,
\end{equation}
we see that $\ln\mu(\vec x)$ is necessarily a quadratic form in
$\vec x$. Hence the saddle-point density is Gaussian and can be written
as
\begin{equation}
    \mu(\vec y)
    =
    \frac{1}{\sqrt{(2\pi)^n\det Q}}
    \exp\left(
        -\frac12\vec y^{\,T}Q^{-1}\vec y
    \right),
    \qquad
    \int\dd{\vec y}\,
    \mu(\vec y)y_\alpha y_\beta
    =
    Q_{\alpha\beta}.
    \label{eq:GOE-Gaussian-mu}
\end{equation}
At this stage, $Q$ is an arbitrary positive-definite matrix in replica
space; in particular, replica symmetry has not been assumed. Comparing the quadratic form in
Eqs.~\eqref{eq:GOE-mu-saddle} and
\eqref{eq:GOE-Gaussian-mu} gives
\begin{equation}
    (Q^{-1})_{\alpha\beta}
    +
    \beta^2 Q_{\alpha\beta}
    +
    2\beta\lambda_\alpha\delta_{\alpha\beta}
    =
    0.
    \label{eq:GOE-Q-saddle}
\end{equation}
The constraint $Q_{\alpha\alpha}=1$ then allows to determine $\lambda_\alpha$. 
For the Gaussian density~\eqref{eq:GOE-Gaussian-mu}, the entropy 
term in the action~\eqref{eq:action-interacting}
reads
\begin{equation}
    -\int\dd{\vec y}\,
    \mu(\vec y)\ln\mu(\vec y)
    =
    \frac12\Tr\ln Q
    +
    \frac n2\left[1+\ln(2\pi)\right].
    \label{eq:GOE-Gaussian-entropy}
\end{equation}
Together with Eq.~\eqref{eq:GOE-interaction-Q}, this reduces the
functional action, up to the $Q$-independent entropy term, to
\begin{equation}
    \mathcal S_n^{\rm GOE}[Q,\vec\lambda]
    =
    \frac12\Tr\ln Q
    +
    \frac{\beta^2}{4}\Tr Q^2
    +
    \beta\sum_{\alpha=1}^n
    \lambda_\alpha
    \left(Q_{\alpha\alpha}-1\right).
    \label{eq:GOE-Q-action}
\end{equation}
Varying Eq.~\eqref{eq:GOE-Q-action} with respect to $Q$ reproduces
Eq.~\eqref{eq:GOE-Q-saddle}, while variation with respect to
$\lambda_\alpha$ enforces $Q_{\alpha\alpha}=1$.

To recover the GOE result explicitly, we now look for a
replica-symmetric solution
\begin{equation}
    Q_{\alpha\beta}
    =
    q+(1-q)\delta_{\alpha\beta}
    , \qquad \text{i.e.} \qquad Q
    = (1-q) \identity 
    +q\,\mathbf 1_n\mathbf 1_n^T ,
    \label{eq:overlap_rs}
\end{equation}
where $\identity$ is the identity in replica space of dimension $n$ and $\mathbf 1_n=(1,\ldots,1)$, and
where the spherical constraint fixes $Q_{\alpha\alpha}=1$.
The two eigenvalues of $Q$ are $1-q$, with multiplicity $n-1$, and
$1+(n-1)q$, with multiplicity one. Substituting
Eq.~\eqref{eq:overlap_rs} into~\eqref{eq:GOE-Q-action} therefore gives,
up to $q$-independent terms,
\begin{align}
    \mathcal S_n^{\rm GOE}(q)
    =&\,
    \frac12
    \left[
        (n-1)\ln(1-q)
        +
        \ln\left(1+(n-1)q\right)
    \right]
    +
    \frac{\beta^2n}{4}
    \left[
        1+(n-1)q^2
    \right].
    \label{eq:GOE-RS-action}
\end{align}
Besides the solution $q=0$, the nontrivial saddle obeys
\begin{equation}
    \beta^2(1-q)
    \left[1+(n-1)q\right]
    =
    1.
    \label{eq:GOE-RS-saddle}
\end{equation}

We can now perform the analytic continuation and the coupled
zero-temperature limit introduced in
Eq.~\eqref{eq:replica-trick},
namely $n=s/\beta$ with $\beta\to\infty$. The relevant saddle has
$q\to1$, and it is convenient to introduce
\begin{equation}
    U\equiv\beta(1-q).
    \label{eq:GOE-U-density}
\end{equation}
Indeed, as $\beta\to\infty$, the replicas concentrate around the top-eigenvector direction, so that their mutual overlap tends to its maximal value, $q\to1$. The leading correction is of order $1/\beta$, consistently with the scaling $U=\beta(1-q)=\mathcal O(1)$.
Since
$1+(n-1)q=(s+U)/\beta+\mathcal O(\beta^{-2})$,
Eq.~\eqref{eq:GOE-RS-saddle} reduces to
\begin{equation}
    U(U+s)=1,
    \qquad
    U(s)
    =
    \frac{\sqrt{s^2+4}-s}{2}.
    \label{eq:GOE-U-density-saddle}
\end{equation}
Evaluating Eq.~\eqref{eq:GOE-RS-action} on this saddle
and using \cref{eq:link-S-phi}
gives
\begin{equation}
    \phi(s)= \phi_{\rm GOE}(s)
    =
    \frac{s^2}{4}
    +
    \frac{sU}{2}
    -
    \ln U
    =
    \frac{s}{4}\sqrt{s^2+4}
    +
    \ln\left(
        \frac{s+\sqrt{s^2+4}}{2}
    \right).
    \label{eq:GOE-phi-density}
\end{equation}
It follows that
$2\phi_{\rm GOE}'(s)=\sqrt{s^2+4}$, so that the stationary
Legendre--Fenchel transform is attained at
$s=\sqrt{x^2-4}$ and gives precisely
$\rate(x)=\gaussrate(x)$ in Eq.~\eqref{eq:vergassola}.

This calculation shows that the continuous order parameter
$\mu(\vec y)$ contains the standard overlap-matrix formulation as its
Gaussian sector. Its advantage is that it also allows for
non-Gaussian replica-space densities, which will become essential once
localized configurations probe the full function $\Lambda_\nu$.

\subsection{The localized Ansatz}
\label{sec:hub}

 In the GOE,  the eigenvectors are 
 known to be 
 delocalized, with every site carrying a weight of $ \mathcal O(1/N)$. 
A large top eigenvalue then has to be produced through a collective push of all entries. However, as discussed in Section~\ref{sec:universality}, the large-$N$ counting changes qualitatively once a finite fraction of the norm is allowed to concentrate on a single site. In view of the variational characterization~\eqref{lambdamax}, this suggests a competing mechanism for producing a large $\lambda_{\max}$: if the matrix elements coupled to a given site $i$ undergo an atypical fluctuation, then a trial vector carrying a finite fraction of its norm on that site can attain an anomalously large contribution. 
We call such a site the \emph{hub}. 
Without loss of generality, in the following we choose it to be site $i=1$ --- the choice of the hub among the $N$ sites contributes only a multiplicative factor $N$, i.e.~an $\mathcal O(\ln N)$ correction to the exponent, which is negligible on the $\mathcal O(N)$ large-deviation scale. The remaining $N-1$ sites form the \emph{bulk}.

We thus make the hypothesis that the integral in~\eqref{eq:avg_over_H} is dominated by configurations such that, in every replica, $v_{1\alpha}=\sqrt N\,z_0$ with the same $z_0$, and $\ddelta=z_0^2\in[0,1)$ is the weight of the hub. The bulk components $v_{j\alpha}$ with $j\ge 2$ are instead assumed to be of $\mathcal O(1)$. This is the scenario discussed in Section \ref{sec:universality}. It is then convenient to split the overlap matrix $Q$ in \cref{eq:def_overlap} into its bulk and hub components,
\begin{equation}
    Q=\tilde Q+\Delta,\qquad \text{with} \qquad  \tilde Q\ab=\frac1N\sum_{j\ge 2}v_{j\alpha}v_{j\beta}, \qquad \text{and} \qquad \Delta=\ddelta\,\mathbf 1_n\mathbf 1_n^T,
\label{eq:split-overlaps-base}
\end{equation}
where again $\mathbf 1_n=(1,\ldots,1)$.
Within the continuous formulation introduced in \cref{sec:continuum}, the empirical density~\eqref{eq:def_mu} in replica space is consequently split into a singular and a regular component,
\begin{equation}
\quad \mu(\vec x)=\frac1N\delta^{(n)}(\vec x-\vec x_0)+\mu_2(\vec x) \, , \qquad 
 \int\dd \vec x\,\mu_2(\vec x) = 1 - \frac{1}{N} , 
\label{eq:fieldAnsatz}   
\end{equation}
where $\vec x_0 = \sqrt N z_0\mathbf 1_n$ as above, and
$\mu_2$ denotes the regular field of the other $N-1$ sites, i.e.~the bulk, with 
\begin{equation}
 \int\dd \vec y\,\mu_2(\vec y)y_\alpha^2=1-\ddelta 
\label{eq:bulkconstraint}
\end{equation}
fixed by the spherical constraint.

Note that the ‘‘mass'' of the singular part in \cref{eq:fieldAnsatz} 
(i.e.~the prefactor in front of the Dirac delta) is equal to $1/N$,
because we have chosen to isolate only one site out of $N$. 
In \cref{app:multi-hub} we show that, for the diluted Gaussian law~\eqref{eq:diluted_Gaussian}, this choice is indeed legitimate: the action is maximized by concentrating the localized weight on a single site.
However, we remark that other random matrix ensembles may require to assume localization on a higher number of sites.
For instance, to allow for $K\ge1$ hubs (say sites $1,\ldots,K$), the
construction above has to be repeated site by site: in every replica one sets
$v_{k\alpha}=\sqrt N\,z_k$ for $k=1,\ldots,K$, with weights
$\ddelta_k=z_k^2$ that are \emph{independent} variational parameters, and $\ddelta=\sum_{k=1}^K\ddelta_k$ is the total hub weight. The
empirical density becomes
\begin{equation}
 \mu(\vec x)=\frac1N\sum_{k=1}^K\delta^{(n)}\!\big(\vec x-\sqrt N z_k\mathbf 1_n\big)+\mu_2(\vec x),
 \label{eq:more-general-Ansatz}
\end{equation}
with the same bulk constraint~\eqref{eq:bulkconstraint},
and the resulting action should then be optimized independently with respect to the weights $\ddelta_k$.
The case $K=1$ is recovered when the optimum lies at
$\ddelta_k=0$ for $k\ge2$.

\subsection{Saddle-point equations with the localized Ansatz}

\subsubsection{Variational equations}\label{sec:variational}

When using the split Ansatz~\eqref{eq:fieldAnsatz}
into the action~\eqref{eq:action-interacting},
we will make the assumption that the isolated site at $\vec x_0$ gives a subleading contribution to the entropic term
 which can thus be neglected. The action~\eqref{eq:action-interacting} then becomes
\begin{align}
    \mathcal{S}_n[\mu_2 ;\vec x_0, \theta, \vec \lambda] =& -  \int \dd{\vec{y}} \mu_2(\vec{y}) \ln \mu_2(\vec{y}) 
    + \frac{N}{2}  \int \dd{\vec{y}} \dd{\vec{w}} \mu_2(\vec{y}) \mu_2(\vec{w}) 
    \Lambda_\nu\left( \frac{\beta}{\sqrt{N}} \vec{y} \cdot \vec{w}\right)\n\\
    &+ \int \dd{\vec{y}} \mu_2(\vec{y})  
    \Lambda_\nu\left( \frac{\beta}{\sqrt{N}} \vec{y} \cdot \vec{x}_0\right)
    +\frac{1}{N} \Lambda_\nu\left( \frac{\beta}{\sqrt{2N}} \vec{x}_0 \cdot \vec{x}_0\right)
    \n\\
    &+ \beta\theta \left[\int \dd{\vec y}\mu_2(\vec y) + \frac{1}{N}-1\right] 
    +  \beta\sum_\alpha \lambda_\alpha \left[ \int \dd{\vec{y}} y_\alpha^2 \mu_2(\vec y) + \frac{1}{N}x_{0\alpha}^2  -1\right].
    \label{eq:action-interacting2}
\end{align}
The interpretation of the various terms is quite transparent: on the first line we have an entropic contribution and the bulk--bulk interaction term; on the second line we find the hub--bulk and hub--hub interaction terms; on the third line we find the normalization and spherical constraints.

As we anticipated in the previous Section, we now let 
$\vec x_0 = \sqrt N z_0\mathbf 1_n$
with $z_0^2=\ddelta \sim \order{N^0}$.
%
Within the single-hub Ansatz adopted above,
Eq.~\eqref{eq:action-interacting2} does not yet rely on
any specific choice of the cumulant generating function
$\Lambda_\nu(t)$. Whether this Ansatz captures the
dominant saddle point, however, depends crucially on
the properties of the entry distribution $\nu$.
From now on, we specialize to the diluted Gaussian
case\footnote{It seems that such specialization is indeed already necessary at this stage. Consider for instance another example of a sub-Gaussian law, namely the diluted Rademacher distribution, defined as follows~\cite{cook2024largedeviation}.
Let $Y$ be a Rademacher (bimodal) variable, for which $ \nu(y) =\frac12 [\delta(y+1)+\delta(y-1) ]$.
Then its diluted counterpart $X=Y B_p /\sqrt{p}$ 
is sub-Gaussian for all $p\in(0,1]$, but not sharply so for $p<\frac{1}{3}$,
and
    \begin{equation}
        \Lambda_\nu(t) = \ln( 1-p+p \cosh\frac{t}{\sqrt{p}}), \qquad \text{with} \qquad \Lambda_\nu(t) \sim \begin{dcases}
        t^2/2, & t\ll 1,\\
        t/\sqrt{p}+\ln (p/2), & t \gg 1.
    \end{dcases}
        \label{eq:diluted_Rademacher}
    \end{equation}
Since for large arguments $\Lambda_\nu(t)\sim t/\sqrt{p}$, the term incorporating the hub--hub interaction in \cref{eq:action-interacting2} would be subleading for large $N$ with respect to the other ones. This suggests that a different Ansatz, such as~\eqref{eq:more-general-Ansatz}, may be necessary already for the diluted Rademacher case (see also the discussion at the end of \cref{app:multi-hub}).}, for which concentrating the localized weight
on a single site is indeed optimal
(see \cref{app:multi-hub} and the discussion in
\cref{sec:CDG-theorem}).
Using that for large arguments $\Lambda_\nu(t)\sim t^2/(2p)+\ln p$ (see \cref{eq:diluted_Gaussian}), and upon  keeping only the leading-order terms for large $N$, one finds
\begin{align}
    \mathcal{S}_n[\mu_2 ; z_0, \theta, \vec \lambda] \simeq & -  \int \dd{\vec{y}} \mu_2(\vec{y}) \ln \mu_2(\vec{y}) 
    + \frac{\beta^2}{4}  \int \dd{\vec{y}} \dd{\vec{w}} \mu_2(\vec{y}) \mu_2(\vec{w}) 
   \left(  \vec{y} \cdot \vec{w}\right)^2 \n\\
    &+ \int \dd{\vec{y}} \mu_2(\vec{y})  
    \Lambda_\nu\left( \beta \vec{y} \cdot z_0\mathbf 1_n \right)
    +\frac{ \beta^2 z_0^4 n^2 }{4p} 
    \n\\
    &+  \beta\theta \left[\int \dd{\vec y}\mu_2(\vec y) -1\right] 
    +  \beta\sum_\alpha \lambda_\alpha \left[ \int \dd{\vec{y}} y_\alpha^2 \mu_2(\vec y) +  z_{0}^2  -1\right].
    \label{eq:action-interacting3}
\end{align}

Let us now derive the saddle-point equations. Optimizing w.r.t.~$\mu_2(\vec x)$ leads to
\begin{align}
    \fdv{\mathcal S_n}{\mu_2 (\vec x)} = 0 \quad \Rightarrow \quad 
    & \mu_2(\vec x) = \frac{1}{\mathcal Z} \exp[ \frac{\beta^2}{2}  \int \dd{\vec{y}}  \mu_2(\vec{y}) 
   \left(  \vec{y} \cdot \vec{x}\right)^2 
   + \Lambda_\nu\left( \beta \vec{x} \cdot z_0\mathbf 1_n\right)
   + \beta\sum_\alpha \lambda_\alpha x_\alpha^2  ] ,
   \label{eq:sp-mu2}
\end{align}
where we have used $\theta$ to enforce the normalization of $\mu_2(\vec x)$, ensured by $\mathcal{Z}=\mathrm e^{1-\beta\theta}$ (note that from~\eqref{eq:fieldAnsatz} the regular bulk component $\mu_2$ is normalized
to unity, i.e.~one has $\int\dd \vec x\,\mu_2(\vec x) \simeq 1$ 
for $N \to +\infty$).
The Lagrange multiplier $\theta$ plays no further role in the following calculation.
Next, the optimization with respect to the Lagrange multiplier $\vec \lambda$ simply enforces the constraint
\begin{align}
    \pdv{\mathcal S_n}{\lambda_\alpha} = 0 \quad \Rightarrow \quad
    \int \dd{\vec{y}} y_\alpha^2 \mu_2(\vec y) + z_0^2  =1.
    \label{eq:spherical_constraint}
\end{align}
There remains to optimize w.r.t.~$z_0$, which gives
\begin{align}
    \pdv{\mathcal S_n}{z_{0}} = 0 \quad \Rightarrow \quad 
    & \beta  \int \dd{\vec{y}} \mu_2(\vec{y})  
    \Lambda_\nu'\left( \beta \vec{y} \cdot  z_0\mathbf 1_n\right)  \sum_\alpha y_\alpha
    + \frac{\beta^2 }{p} z_0^3 n^2 
    +     2 z_{0}\beta \sum_\alpha \lambda_\alpha =0 .
    \label{eq:sp-z0}
\end{align}

\subsubsection{Replica symmetric ansatz} 

To make progress, we now introduce a replica-symmetric Ansatz
and write $\tilde Q$ defined in (\ref{eq:split-overlaps-base}) as
\begin{equation}
    \tilde Q=(1-q) \identity+(q-\ddelta)\mathbf 1_n\mathbf 1_n^T. 
\label{eq:split-overlaps}
\end{equation}
Note that $q$ denotes the total overlap between two
distinct replicas, while $q-\ddelta$ is their bulk
overlap. By the spherical constraint $\abs{\vb v_\alpha}^2=N$ and the
Cauchy--Schwarz inequality, one has $|q|\leq 1$;
more precisely, the positive definiteness of
$\tilde Q$ requires $1-q>0$ and
$1-q+n(q-\ddelta)>0$.
Besides,
we note that the bulk overlap matrix $\tilde Q$ has diagonal $(1-\ddelta)$ because of the spherical constraint,
which implies $ Q_{\alpha \alpha}=1$. In components this gives
\begin{equation}
    \tilde Q\ab = \int \dd{\vec y} \mu_2(\vec y)y_\alpha y_\beta = (1-q) \delta\ab +(q-\ddelta) = (1-\ddelta) \delta\ab + (q-\ddelta)(1-\delta\ab).
    \label{eq:overlaps-now}
\end{equation} 
Within this scenario, it follows naturally that $\lambda_\alpha \equiv \lambda\; \forall \alpha$, and we can thus rewrite \cref{eq:sp-mu2} as
\begin{equation}
    \mu_2(\vec x) = \frac{1}{\mathcal Z} \exp[   
    \sum\ab x_\alpha \,x_\beta \left( 
    \frac{\beta^2}{2}\tilde Q\ab + \beta\lambda \delta\ab \right)
    + \Lambda_\nu\left( \beta \vec{x} \cdot z_0\mathbf 1_n\right)  ].
    \label{eq:gaussian-Ansatz}
\end{equation}
With these choices, the action~\eqref{eq:action-interacting3} takes the optimized form
\begin{align}
    \mathcal{S}^*_n =
    \ln \mathcal Z -\frac{\beta^2}{4} \Tr\tilde Q^2 +(\ddelta-1) n \beta\lambda +\frac{ \beta^2 \ddelta^2 n^2 }{4p}.
   \label{eq:optimized-action}
\end{align}
This expression now depends on three parameters to be optimized, namely $\ddelta$, $q$ and $\lambda$. The first is fixed by \cref{eq:sp-z0}, while the other two can be found self-consistently by inserting \cref{eq:gaussian-Ansatz} into \cref{eq:overlaps-now}, which gives
\begin{equation}
    (1-\ddelta) \delta\ab + (q-\ddelta)(1-\delta\ab) = \frac{1}{\mathcal Z}  \int \dd{\vec y} y_\alpha y_\beta  \exp[   
    \sum_{\alpha' \beta'} y_{\alpha'} \,y_{\beta'} \left( 
    \frac{\beta^2}{2}\tilde Q_{\alpha' \beta'} + \beta\lambda \delta_{\alpha' \beta'} \right)
    + \Lambda_\nu\left( \beta \vec{y} \cdot z_0\mathbf 1_n\right)  ].
    \label{eq:overlaps-SCE}
\end{equation} 
Within the replica-symmetric scenario, these represent two independent relations (for $\alpha=\beta$ and $\alpha \neq \beta$, respectively). Finally, one can write explicitly
\begin{equation}
    \mathcal Z= \int \dd{\vec y} \exp[   
    \sum\ab y_\alpha \,y_\beta \left( 
    \frac{\beta^2}{2}\tilde Q\ab + \beta\lambda \delta\ab \right)
    + \Lambda_\nu\left( \beta \vec{y} \cdot z_0\mathbf 1_n\right)  ].
    \label{eq:spe-Z}
\end{equation}

\subsubsection{A useful rotation in replica space}
So far, we have assumed quite naturally that $\vec z_0 = z_0 (1,1,1,\dots)=z_0 \mathbf 1_n$. However, to simplify the integrals in the self-consistent equation~\eqref{eq:overlaps-SCE}, it is convenient to change basis, so that $\vec z_0 \propto z_0(1,0,0,\dots)$. 
This is obtained for instance by applying the 
Householder matrix, which is an orthogonal (norm-preserving) transformation designed to send the normalized vector $\vec n = \frac{1}{\sqrt{n}}(1,1,1,\dots)$ into the unit vector $\vu e_1 = (1,0,0,\dots)$, i.e.~$\hat P \vec n=\vu e_1$. It reads
\begin{equation}
    \hat P = \identity - 2\frac{\vec v \vec v^T}{\norm{\vec v}^2},\qquad \vec v=\vec n -\vu e_1,
    \label{eq:householder}
\end{equation}
where again $\identity$ is the identity in $n$ dimensions.
It is easy to check that $\norm{\vec v}^2=2\left(1-\frac{1}{\sqrt{n}}\right)$, $\det \hat P=-1$, and that $\hat P^T=\hat P$ but also $\hat P ^T= \hat P ^{-1}$ (i.e.~$\hat P= \hat P ^{-1}$ and $\hat P^2=\identity$).

Let us then go back to the self-consistent equation~\eqref{eq:overlaps-SCE}, and change variables by choosing $\vec y= 
\hat P \vec u$ (which has unit Jacobian). This has two useful effects:
\begin{enumerate}[(i)]
    \item The term $ \Lambda_\nu\left( \beta \vec{y} \cdot \vec z_0\right)$ now depends only on $u_1$, because 
    \begin{equation}
        \vec{y} \cdot \vec{z}_0 =   \sqrt{n}(z_0 \vec u^T \hat P \vec n ) = \sqrt{n} z_0  u_1.
    \end{equation}
    \item 
    A generic $n\times n$,
    RS matrix $C\ab = c_1 \delta\ab + c_2 (1- \delta\ab)$
    turns out to be diagonalized by $\hat P$ as\footnote{It is simple to check that $\hat C$ admits a uniform eigenvector with eigenvalue $c_1+(n-1)c_2$. The other $(n-1)$ degenerate eigenvectors, corresponding to the eigenvalue $(c_1-c_2)$, have the form $(1,0,0,\dots,-1,0,0,\dots)$, i.e.~the first component is $1$ and the other components are all zero except for a $-1$.}
    \begin{equation}
        \hat P \hat C \hat P = 
        \begin{bmatrix}
            c_1+(n-1)c_2 & 0 & 0 & \dots & 0 \\
            0 & c_1-c_2 & 0 & \dots & 0 \\
            0 & 0 & c_1-c_2 & \dots & 0 \\
            \vdots & \vdots & \vdots & \ddots & \vdots \\
            0 & 0 & 0 & \dots & c_1-c_2
        \end{bmatrix},
    \end{equation}
    so that in particular
    \begin{equation}
        \hat P \tilde Q \hat P = 
        \begin{bmatrix}
            1-q+n(q-\ddelta) & 0 & 0 & \dots & 0 \\
            0 & 1-q & 0 & \dots & 0 \\
            0 & 0 & 1-q & \dots & 0 \\
            \vdots & \vdots & \vdots & \ddots & \vdots \\
            0 & 0 & 0 & \dots & 1-q
        \end{bmatrix},
    \end{equation}
    and 
    \begin{align}
        \sum\ab y_\alpha y_\beta \left(\frac{ \beta^2}{2} \tilde Q\ab +   \beta\lambda \delta\ab \right) 
        = \left\lbrace \frac{ \beta^2}{2}[1-q+n(q-\ddelta)]+\beta\lambda \right\rbrace u_1^2 + \left[\frac{ \beta^2}{2}(1-q)+\beta\lambda \right]\sum_{\alpha=2}^n u_\alpha^2. 
    \end{align}
\end{enumerate}

We can now rephrase in this new basis the partition function~\eqref{eq:spe-Z}, which reduces to
\begin{align}
    \mathcal Z &= \left[\frac{-2\pi}{\beta^2(1-q)+2\beta\lambda}\right]^{(n-1)/2}\mathcal Z_1,     \label{eq:partition} \\
    \mathcal Z_1 &\equiv 
    \int \dd{u_1} \mathrm e^{  \left\lbrace \frac{ \beta^2}{2}[1-q+n(q-\ddelta)]+\beta\lambda \right\rbrace u_1^2
    + \Lambda_\nu\left( \beta \sqrt{n\ddelta}  u_1\right)  }, \label{eq:Z1}
\end{align}
where we are assuming that the remaining integral converges (this will later provide a constraint on the parameter space over which optimization should be performed). 
Similarly, upon applying the matrix $\hat P$ both to the right and to the left of self-consistent equation~\eqref{eq:overlaps-SCE}, one gets two independent equations: 
one for the components $\alpha=\beta$ different from 1 (i.e.~$n-1$ identical equations), that is 
\begin{equation}
    1-q= \left\langle u_{\alpha\neq 1}^2\right\rangle= - \frac{1}{\beta^2(1-q)+2\beta\lambda} 
    \qquad \implies \qquad \lambda = -\frac{1}{2} \left[\beta(1-q)+\frac{1}{\beta(1-q)}\right] \,,
    \label{eq:var-offdiagonal}
\end{equation}
and one for the component $\alpha=\beta=1$, namely
\begin{equation}
    1-q+n(q-\ddelta) = \left\langle u_1^2\right\rangle_1,
    \label{eq:var-diagonal}
\end{equation}
where we called
\begin{equation}
    \left\langle{\bullet}\right\rangle_1 \equiv \frac{1}{\mathcal Z_1} 
    \int \dd{u_1}(\bullet) \,\mathrm e^{  \left\lbrace \frac{ \beta^2}{2}[1-q+n(q-\ddelta)]+\beta\lambda \right\rbrace u_1^2
    + \Lambda_\nu\left( \beta \sqrt{n\ddelta}  u_1\right)  }.
    \label{eq:expval1}
\end{equation}

Finally, let us apply the same idea to the remaining nonlinear saddle-point equation~\eqref{eq:sp-z0}:
\begin{align}
    &\int \dd{\vec{y}} \mu_2(\vec{y})  
    \Lambda_\nu'\left( \beta \vec{y} \cdot \vec z_0\right)  \sum_\alpha y_\alpha  
    = \int \dd{\vec{u}} \mu_2(\hat P\vec{u})  
    \Lambda_\nu'\left( \beta\sqrt{n} z_0  u_1 \right)  \sum\ab P\ab u_\beta \n\\
    &= \Big(\sum_\alpha P_{\alpha1}\Big) \left\langle u_1 \Lambda_\nu'\left( \beta\sqrt{n} z_0  u_1 \right)\right\rangle_1 =  \sqrt{n} \left\langle u_1 \Lambda_\nu'\left( \beta\sqrt{n} z_0  u_1 \right) \right\rangle_1, 
\end{align}
where in the second line we used that $\mu_2(\hat P \vec u) $ is an even function of $u_\alpha$ for $\alpha=2,\dots,n$, and we inserted the explicit expression (see the definition~\eqref{eq:householder})
\begin{equation}
    P\ab = \delta\ab +\frac{v_\alpha v_\beta}{v_1} \qquad \implies \qquad P_{\alpha1} = n_{\alpha} = \frac{1}{\sqrt{n}}.
\end{equation}
This reduces the saddle-point equation~\eqref{eq:sp-z0} to
\begin{align}
    \sqrt{n}  \left\langle u_1 \Lambda_\nu'\left( \beta\sqrt{n\ddelta}  u_1 \right) \right\rangle_1
    + \frac{\beta }{p} \ddelta^{3/2} n^2 
    +     2\ddelta^{1/2} n \lambda =0 .
\end{align}
This equation can be greatly simplified through an integration by parts. To see this, we call for brevity
$X\equiv \frac{\beta^2}{2}\left[1-q+n(q-\ddelta)\right]+\beta\lambda$ and 
$Y\equiv \beta\sqrt{n\ddelta}$
the one-dimensional weights in \cref{eq:expval1}, and we note that
\begin{align}
    0=\frac{1}{\mathcal Z_1}\int\dd{u_1}\,
    \dv{}{u_1}\left[
    u_1\exp\!\left(Xu_1^2+\Lambda_\nu(Yu_1)\right)
    \right] =1+2X\left\langle u_1^2\right\rangle_1
    +Y\left\langle
    u_1\Lambda_\nu'(Yu_1)
    \right\rangle_1 ,
\end{align}
under the assumption that the integral~\eqref{eq:Z1} defining $\mathcal Z_1$ converges.
Therefore,
\begin{equation}
    \left\langle
    u_1\Lambda_\nu'\left(
    \beta\sqrt{n\ddelta}\,u_1
    \right)
    \right\rangle_1
    =
    -\frac{
    1+
    \left\{
    \beta^2\left[1-q+n(q-\ddelta)\right]
    +2\beta\lambda
    \right\}
    \left\langle u_1^2\right\rangle_1
    }{
    \beta\sqrt{n\ddelta}
    }.
\end{equation}
Inserting this relation into the saddle-point equation~\eqref{eq:sp-z0}
and using the self-consistent equation~\eqref{eq:var-diagonal},
one obtains the purely algebraic equation
\begin{align}
    1+\beta^2\left[1-q+n(q-\ddelta)\right]^2
    +2\beta\lambda\left[1-q+n(q-\ddelta)\right]=\frac{\beta^2}{p}\ddelta^2n^2
    +2\beta\lambda\,n\ddelta .
    \label{eq:spe-z0-simple}
\end{align}
Being quadratic in $\ddelta$, 
\cref{eq:spe-z0-simple} can be solved explicitly to give $\ddelta=\ddelta(q,\lambda)$, with the branch chosen so that $0\leq \ddelta <1$ and $\mathcal Z_1$ converges. Since \cref{eq:var-offdiagonal} gives $\lambda=\lambda(q)$, 
the self-consistent equation~\eqref{eq:var-diagonal}
finally fixes the optimal value of $q$.

\subsection{The limit $n\to s/\beta$}

As instructed by \cref{eq:replica-trick}, we now consider the limit $n\to s/\beta$, followed by $\beta \to \infty$.
First, we note from \cref{eq:var-offdiagonal} that 
in order for $\lambda$ to stay of $\order{1}$ in the limit 
$\beta \to \infty$, one must have
\begin{equation}
    U \equiv \beta(1-q) = \mathcal O(1)
\end{equation}
(where we made contact with the notation of \cref{eq:GOE-U-density}).
This is consistent with the fact that $q=1+\order{1/\beta}$, as physically expected: the replicas concentrate around the top-eigenvector direction, and their mutual overlap (see \cref{eq:split-overlaps}) tends to its maximum $q= 1$ and
differs from unity by $\mathcal O(1/\beta)$. Henceforth, we will thus trade $q$ for $U$ in the following equations.
We then find from \cref{eq:var-offdiagonal}
\begin{equation}
    \lambda = -\frac12 \left(U+1/U\right),
    \label{eq:lambda-rep-limit}
\end{equation}
whereas \cref{eq:spe-z0-simple} reduces to
\begin{align}
    1+\left[U+s  (1-\ddelta)\right]^2
    +2\lambda\left[U+s(1-\ddelta)\right]=\frac{s^2}{p}\ddelta^2
    +2\lambda\, s\ddelta .
    \label{eq:ddelta-rep-limit}
\end{align}
Upon using \cref{eq:lambda-rep-limit} to eliminate $\lambda$ and dividing by $s$, we may also rewrite \cref{eq:ddelta-rep-limit} in the simpler form
\begin{equation}
    s\left(1-\frac1p\right)\ddelta^2
    +2\left(\frac1U-s\right)\ddelta
    +\left(U+s-\frac1U\right)=0 .
    \label{eq:ddelta-2}
\end{equation}
Next, upon changing variables as $v=\sqrt{\beta}\,u_1$
in the self-consistent equation~\eqref{eq:var-diagonal} and replacing $\lambda$ from \cref{eq:lambda-rep-limit}, we find
\begin{equation}
    U+s(1-\ddelta) = \left\langle v^2\right\rangle_s,
    \label{eq:U}
\end{equation}
with
\begin{align}
    &\left\langle{\bullet}\right\rangle_s \equiv \frac{1}{\mathcal Z_s} \int\dd{v}(\bullet)\,
    \exp\left\{
    \frac12\left[s(1-\ddelta)-\frac1U\right]v^2
    +\Lambda_\nu\left(\sqrt{s\ddelta}\,v\right)
    \right\},\\
    &\mathcal Z_s(U,\ddelta)
    \equiv
    \int\dd{v}\,
    \exp\left\{
    \frac12\left[s(1-\ddelta)-\frac1U\right]v^2
    +\Lambda_\nu\left(\sqrt{s\ddelta}\,v\right)
    \right\}.
    \label{eq:Zs}
\end{align}
Since $\Lambda_\nu(t)\sim t^2/(2p)$ for large arguments (see \cref{eq:diluted_Gaussian}), this integral is convergent whenever
\begin{equation}
    s\left[ 1-\ddelta\left(1-\frac{1}{p}\right)  \right]< \frac{1}{U}.
    \label{eq:convergence-condition}
\end{equation}
Finally,
the optimized action~\eqref{eq:optimized-action} becomes
\begin{align}
    \mathcal S(s;U,\ddelta)
    &\equiv
    \lim_{\substack{\beta\to\infty\\ n=s/\beta}}
    \mathcal S_n^*
    =
    \ln\mathcal Z_s(U,\ddelta)
    -\frac12\ln(2\pi U)
    +\frac{s(1-\ddelta)}{2U}
    -\frac{s^2}{4}(1-\ddelta)^2
    +\frac{s^2}{4p}\ddelta^2 .
    \label{eq:action-limit}
\end{align}
It is a function of the two variables $U$ and $\varepsilon$, which are determined by the two equations~\eqref{eq:ddelta-2} and~\eqref{eq:U}. Our task is now to solve simultaneously 
these equations, 
subject to the convergence condition~\eqref{eq:convergence-condition}.
Note that \cref{eq:ddelta-2} is algebraic, while~\eqref{eq:U} is a one-dimensional transcendental equation which can be easily solved numerically.
Before studying the general solution to this system, let us inspect how the GOE limit is recovered within this formalism.

\subsection{The special case $p=1$: the GOE limit}
\label{sec:GOE}

For $p= 1$, the distribution~\eqref{eq:diluted_Gaussian} is no longer diluted, and the ensemble reduces to the GOE. We now check that in this limit the above saddle-point equations correctly reproduce  the result for the GOE, which was obtained more directly at the end of Section \ref{sec:continuum}. In this limit, the quadratic term in \cref{eq:ddelta-2} drops out, and the equation becomes linear in $\ddelta$ and can be solved immediately:
\begin{equation}
    \ddelta=\frac{1-sU-U^2}{2(1-sU)},
    \label{eq:sol1}
\end{equation}
for $sU\neq 1$.
Moreover, for $p=1$ one has $\Lambda_\nu\big(\sqrt{s\ddelta}\,v\big)=\tfrac{s\ddelta}{2}v^2$, which cancels the $-\ddelta$ in the argument of the exponential in the formula for 
$\mathcal Z_s$ in \cref{eq:Zs}. The average in the self-consistent equation~\eqref{eq:U} is therefore Gaussian, which leads to
\begin{equation}
    \mathcal Z_s(U,\ddelta)
    =
    \int_{\mathbb R}\dd v\,
    \exp\left[
        -\frac12\left(\frac1U-s\right)v^2
    \right]
    =
    \sqrt{\frac{2\pi U}{1-sU}}
    \;,
    \label{eq:Zs-GOE}
\end{equation}
and 
\begin{equation} \label{v2s} 
    \left\langle v^2\right\rangle_s=\frac{U}{1-sU},
\end{equation}
where the convergence condition~\eqref{eq:convergence-condition}  requires $sU<1$. Inserting~\eqref{v2s} into \cref{eq:U} then gives
\begin{equation}
    \ddelta=\frac{1-sU-U^2}{1-sU}.
    \label{eq:sol2}
\end{equation}
For consistency, the two expressions~\eqref{eq:sol1} and~\eqref{eq:sol2} for $\ddelta$ must coincide. But this is impossible unless
\begin{equation}
    \ddelta=0,\qquad U(U+s)=1 \qquad \implies \qquad U=\tfrac{\sqrt{s^2+4}-s}{2},
    \label{eq:U-GOE}
\end{equation}
for which $sU=1-U^2<1$, so that convergence holds automatically. 
We note that this equation coincides with
\eqref{eq:GOE-U-density-saddle}. Injecting the solution 
\eqref{eq:U-GOE} into the optimized action~\eqref{eq:action-limit},  
with $\mathcal Z_s(U,\ddelta)$ given by~\eqref{eq:Zs-GOE},
we finally find that $\phi(s)$ given by \cref{eq:link-S-phi}
reproduces the GOE result 
\eqref{eq:GOE-phi-density} for the SCGF $\phi_{\rm GOE}(s)$.

We remark that, in the localized Ansatz~\eqref{eq:fieldAnsatz}, the singular part is still
present when $p= 1$, but its weight has been found to be $\ddelta=0$. Site~1 then
carries $\mathcal O(1/N)$ of the norm, like any other site, and the
replica-space density is just $\mu_2$ plus one ordinary site at the origin --- whose couplings $\Lambda_\nu(\tfrac{\beta}{\sqrt{N}}\vec y\cdot\vec x_0)$
vanish, so that it produces no new contribution at leading order. This means that the top
eigenvector is delocalized, which is consistent with
the collective mechanism that produces the universal GOE rate function.

\subsection{Explicit form of the saddle-point equations for the diluted Gaussian case}
\label{sec:spe-explicit}
For the diluted Gaussian distribution~\eqref{eq:diluted_Gaussian}, the saddle-point equation~\eqref{eq:U} can actually be further simplified. To this end, let us introduce the two inverse variances
\begin{align}
    D_0(U,\ddelta)
    &\equiv
    \frac1U-s(1-\ddelta),
    \label{eq:guionnet-D0}
    \\
    D_1(U,\ddelta)
    &\equiv
    \frac1U
    -
    s\left[
        1-\ddelta
        \left(
            1-\frac1p
        \right)
    \right] = D_0(U,\varepsilon)-\frac{s\varepsilon}{p}.
    \label{eq:guionnet-D1}
\end{align}
The partition function~\eqref{eq:Zs} can then be evaluated explicitly by using that 
\begin{align}
    \exp\left[
        \Lambda_\nu\left(
            \sqrt{s\ddelta}\,v
        \right)
    \right]
    &=
    1-p
    +
    p\exp\left(
        \frac{s\ddelta}{2p}v^2
    \right),
    \label{eq:guionnet-expLambda}
\end{align}
yielding
\begin{align}
    \mathcal Z_s(U,\ddelta)=
    \sqrt{2\pi}
    \left[
        \frac{1-p}{\sqrt{D_0(U,\ddelta)}}
        +
        \frac{p}{\sqrt{D_1(U,\ddelta)}}
    \right].
    \label{eq:guionnet-Zs-explicit}
\end{align}
Similarly, the term $\left\langle v^2\right\rangle_s$ which enters the saddle-point equation~\eqref{eq:U} can now be computed explicitly, so that the latter simplifies to
\begin{equation}
    U+s(1-\ddelta)
    =
    \frac{
        (1-p)D_0^{-3/2}(U,\ddelta)
        +
        pD_1^{-3/2}(U,\ddelta)
    }{
        (1-p)D_0^{-1/2}(U,\ddelta)
        +
        pD_1^{-1/2}(U,\ddelta)
    }.
    \label{eq:guionnet-U-explicit}
\end{equation}
Note that the convergence condition~\eqref{eq:convergence-condition} now translates to $D_1(U,\ddelta)>0$. Moreover, for $0<p<1$, 
this automatically implies $D_0(U,\ddelta)>0$
since $D_1<D_0$. Equation~\eqref{eq:guionnet-U-explicit} should be solved together with the other saddle-point equation~\eqref{eq:ddelta-2} to determine the optimal values of $U$ and $\ddelta$. The candidate solutions must satisfy
\begin{equation}
    U>0,
    \qquad
    0\leq\ddelta<1,
    \qquad
    D_1(U,\ddelta)>0.
    \label{eq:guionnet-domain}
\end{equation}
Once inserted into the optimized action~\eqref{eq:action-limit}, this finally renders (using \cref{eq:link-S-phi}) 
\begin{equation}
    \phi(s) = \mathcal S(s;U,\ddelta) = \ln\left[
        \frac{1-p}{\sqrt{D_0(U,\ddelta)}}
        +\frac{p}{\sqrt{D_1(U,\ddelta)}}
    \right]
    -\frac12\ln U
    +\frac{s(1-\ddelta)}{2U}
    -\frac{s^2}{4}(1-\ddelta)^2
    +\frac{s^2}{4p}\ddelta^2.
    \label{eq:action-guionnet}
\end{equation}
We remark that $\ddelta =0$ is always a solution, with $D_0(U,0)=D_1(U,0)=1/U-s$. In that case 
\eqref{eq:guionnet-U-explicit} simplifies and becomes independent of $p$, and one recovers the GOE branch~\eqref{eq:U-GOE}.

The numerical solution of the two saddle-point equations~\eqref{eq:ddelta-2} and~\eqref{eq:guionnet-U-explicit}, and the determination of the scaled CGF and rate function, are the subject of the next Section.
\\


\noindent{\bf Remark}. There is a probabilistic interpretation of the combination $r=s\ddelta/p$ evaluated at the saddle point.
Conditioned on the large-deviation event $\lambda_{\max}= x$, the diagonal entry of the localization hub actually concentrates around $H_{11}\simeq r$, within our saddle-point description.
Indeed, before averaging over $H$, the exponent in the first line of \cref{eq:avg_over_H} is linear in the matrix entries.
At fixed replica coordinates $v_{i\alpha}$, the entries are thus tilted independently, each of them by an exponential factor.
In particular, $H_{11}=\sqrt{2/N}\,X_{11}$ (see \cref{eq:def_entries}) enters only through the diagonal term of the hub, which contributes the factor\footnote{Equivalently, $\partial\lambda_{\max}/\partial H_{11}=u_{\rm max,1}^2=\ddelta$ by the Hellmann--Feynman theorem, where $\vb u_{\rm max}$ is the normalized eigenvector associated with $\lambda_{\max}$, so that to linear order the weight $\ee^{sN\lambda_{\max}/2}$ in \cref{eq:def-phi} acts on $X_{11}$ as a linear field of strength $\frac{sN}{2}\,\ddelta\,\sqrt{\frac{2}{N}}=\tau$. This does not imply $\lambda_{\max}\simeq\ddelta H_{11}$, since the hub--bulk and bulk terms also contribute.} $\ee^{\tau X_{11}}$ with $\tau\equiv\beta\sum_\alpha v_{1\alpha}^2/\sqrt{2N}=s\ddelta\sqrt{N/2}$.
Since $\tau$ is fixed at the saddle point, $X_{11}$ follows the tilted distribution $\propto\nu(X)\,\ee^{\tau X}$, which has mean $\Lambda'_\nu(\tau)\simeq\tau/p$ and variance $\Lambda''_\nu(\tau)\simeq1/p$ for $\tau\to\infty$, i.e.\ $H_{11}\simeq s\ddelta/p$ with fluctuations of order $N^{-1/2}$.
Averaging $\ee^{\tau X_{11}}$ over $\nu$ gives $\ee^{\Lambda_\nu(\tau)}$ (see \cref{eq:def_lambda}), and the corresponding contribution to the action, $\Lambda_\nu(\tau)/N\simeq s^2\ddelta^2/(4p)$, is the last term in Eq.~\eqref{eq:action-guionnet}.

\section{Numerical solution of the saddle-point equations}

In this Section we solve 
numerically the two coupled saddle-point equations~\eqref{eq:ddelta-2} and~\eqref{eq:guionnet-U-explicit} obtained in the previous Section.
First, in \cref{sec:numerical-spe} we keep $s$ as a fixed external parameter, and we search for the optimal action~\eqref{eq:action-guionnet} upon varying $s$. 
We will find that the localized Ansatz introduced in \cref{sec:hub} corresponds to a larger action $\mathcal S_{\rm loc}$, as compared to the action $\mathcal S_{\rm GOE}$ of the GOE, above a threshold value $s={s^*(p)}$.
In \cref{sec:rate}, we instead fix the value $x$ of the largest eigenvalue and determine the corresponding stationary branches by treating $s$ as an additional variational parameter. This reveals a localization transition directly at the level of the rate function $\rate(x)$. When $\rate(x)$ is non-convex, as in the present case, the transition found at fixed $s$ does not map one-to-one onto the transition found at fixed $x$: the Legendre--Fenchel transform of the global SCGF probes only the convex envelope of the rate function. The two procedures are nevertheless fully consistent and provide complementary descriptions of the same competing saddle-point branches.

\subsection{The scaled CGF}
\label{sec:numerical-spe}

\begin{figure}
    \centering
    \includegraphics[width=0.45\linewidth]{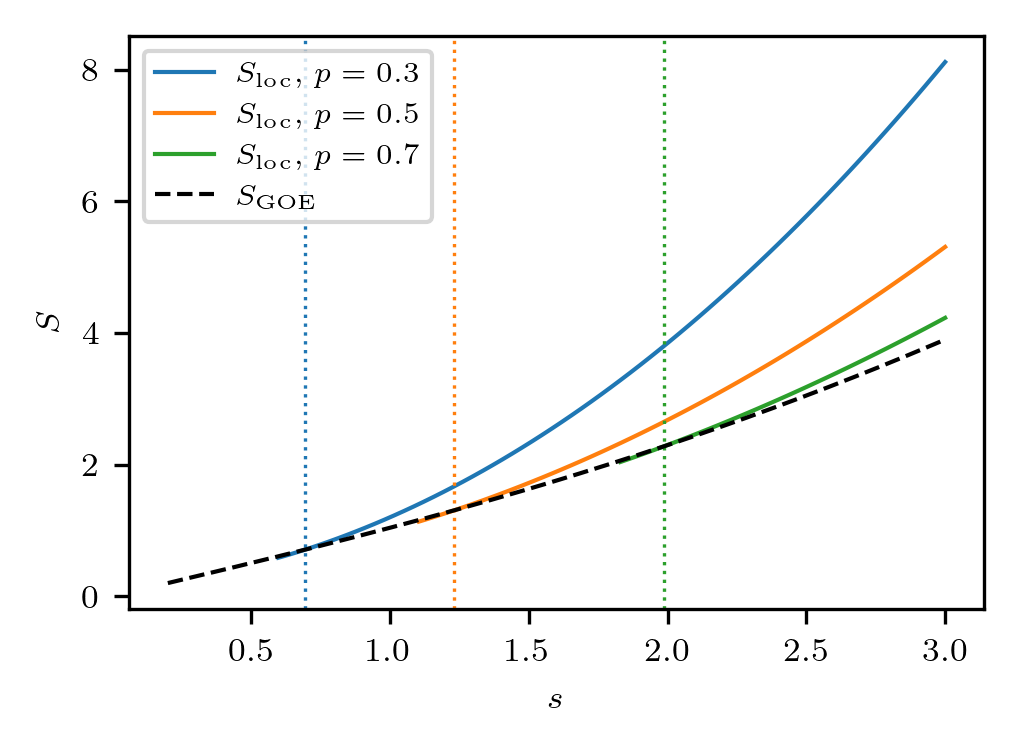}
    \put(-230,10){(a)} 
    \hspace{10pt}
    \includegraphics[width=0.45\linewidth]{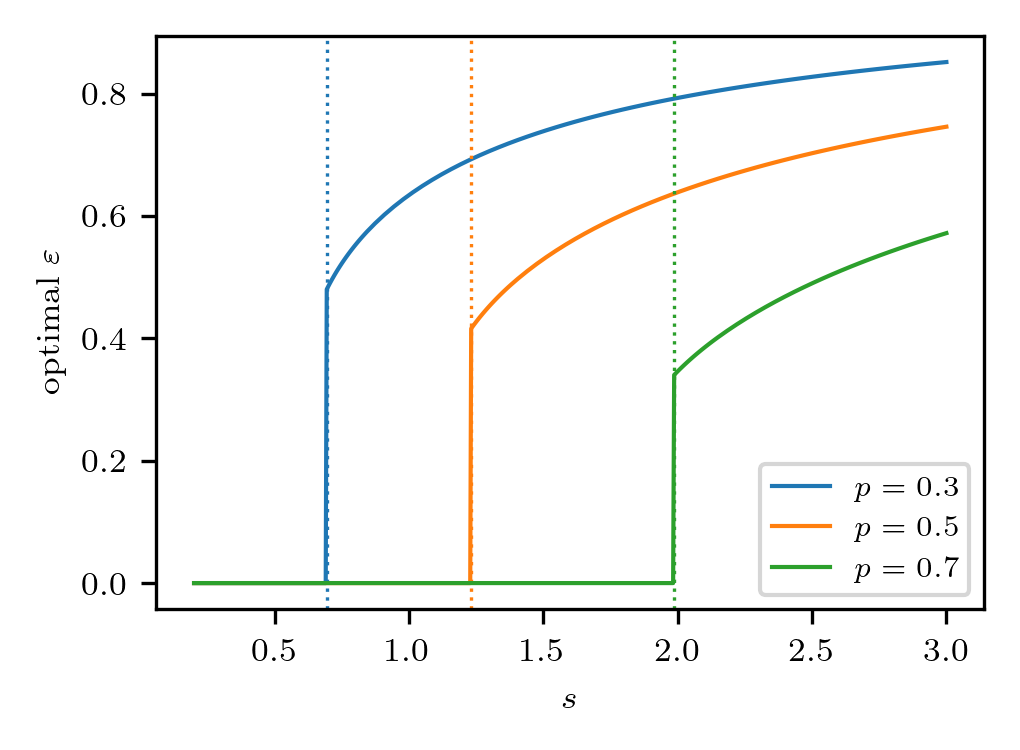}
    \put(-230,10){(b)} 
    \caption{The two branches of solutions (localized and delocalized/GOE)
     to the replica saddle-point equations 
     \cref{eq:ddelta-2,eq:guionnet-U-explicit}
     as a function of $s$ (see \cref{sec:numerical-spe} for the details). The plots show (a)~the optimal action ${\cal S}(s;U,\ddelta)=\phi(s)$ in~\eqref{eq:action-guionnet} for each branch, 
     and (b)~the optimal hub weight $\ddelta$, 
     to which we assigned the value zero when the delocalized/GOE solution is the optimal one. In both panels, the dotted vertical lines indicate the threshold value $s^*(p)$, which shifts towards larger and larger values upon increasing $p$ towards 1.
     }
    \label{fig:optimal}
\end{figure}

For a few selected values of the dilution parameter $0<p<1$, we first solve the saddle-point equations~\eqref{eq:ddelta-2} and~\eqref{eq:guionnet-U-explicit} numerically on a grid of
values for $s$, subject to the
conditions~\eqref{eq:guionnet-domain}. We thereby obtain the
stationary values of $U$ and $\ddelta$. Recall that the delocalized solution
$\ddelta=0$ is always present. To select the relevant branch,
we compare the corresponding values of the action~\eqref{eq:action-guionnet}, as in \cref{fig:optimal}(a), and choose the branch that maximizes it. In the plot, the difference $\mathcal S_{\rm loc}-\mathcal S_{\rm GOE}$ becomes exactly zero at the transition point that we denote $s={s^*(p)}$ (but note that the difference might as well become negative for $s<{s^*(p)}$).

The so-obtained optimal value of $\ddelta$, which represents the weight of the localized component, is shown in \cref{fig:optimal}(b).
For $s<{s^*(p)}$, the action is optimized by the delocalized solution $\ddelta=0$, while for $s>{s^*(p)}$ the localized solution should instead be retained. At $s={s^*(p)}$, the optimal $\ddelta$
turns out to jump discontinuously to a finite value (i.e.~the connection between the two solution branches is not smooth). The numerical value of ${s^*(p)} $ itself is an increasing function of $p$, and grows without bound as $p \to 1$.
At the same time, the amplitude of $\ddelta$ decreases as $p\to 1$, suggesting a smooth transition towards the GOE in that limit, which is studied in Appendix~\ref{app:weak-dilution}.

We remark that a (localized) solution to the saddle-point
equations~\eqref{eq:ddelta-2} and~\eqref{eq:guionnet-U-explicit} may in principle exist also for $s<{s^*(p)}$ (provided that the conditions~\eqref{eq:guionnet-domain} can be satisfied). Hence, the discontinuous character of the transition is not a property of the saddle-point equations themselves, but rather comes from a comparison of the actions on the two branches. This scenario corresponds to a first-order transition, as we further detail in Appendix~\ref{app:transition-order}.

\subsection{The rate function}
\label{sec:rate}
We now wish to study the rate function $\rate(x)$, where $x$ is the prescribed largest eigenvalue of $H$ in \cref{eq:def_entries}.
It is well known that, whenever the rate function is convex, then it is given by the Legendre--Fenchel transform~\cite{Touchette2009}
\begin{equation}
    \rate(x) = \sup_s \left[ \frac{sx}{2} -\phi(s) \right]
    \label{eq:legendre-2}
\end{equation}
of the scaled CGF $\phi(s)$ computed earlier (the factor $1/2$ comes from
our tilt normalization $e^{Ns\lambda_{\max}/2}$ in \cref{eq:def-phi}). However, $\rate(x)$ might as well be non-convex: in this case, the Legendre--Fenchel transform of $\phi(s)$ can still be formally computed (indeed, $\phi(s)$ is always convex by construction), but the result would rather be the convex envelope of  $\rate(x)$, and not  $\rate(x)$  itself. 
For a function of a single variable, the non-convexity of $\rate(x)$ necessarily shows up as a discontinuity of
the derivative $2 \phi'(s)$ at some $s_c$, which jumps from $x_1$ to $x_2$ (thus producing a ``kink''): the convex envelope is
affine, with slope $s_c/2$, on the interval $[x_1,x_2]$, and $\rate(x)$ is strictly above its envelope within that region\footnote{Conversely, a kink in $\phi(s)$ does not necessarily imply that $\rate(x)$ is non-convex, since $\rate(x)$ may simply have an affine piece~\cite{Touchette2009}.}.

To circumvent this issue, in the following we use that the two branches $\phi_b(s)$ of the solution described above (localized and delocalized), 
if considered separately,
in fact have no reason to show a kink (see \cref{fig:optimal}(a)). The discontinuity only arises 
due to our choice of retaining one branch (i.e.~the optimal one), rather than the other, when they cross: the curve that results from \textit{gluing} the two branches has discontinuous derivative at the connection point.
To compare the two solutions at fixed $x$, one may then rather introduce the
branchwise stationary transform
\begin{equation}
I_b(x)=\frac{s x}{2}-\phi_b(s),
\qquad
0=\frac{\partial}{\partial s}
\left[\frac{s x}{2}-\phi_b(s)\right],
\label{eq:legendre-branch}
\end{equation}
where $b$ labels each of the two stationary branches.
We now use the relation
\begin{equation}
    2\phi_b'(s)=U+1/U,
    \label{eq:to-prove}
\end{equation}
which holds for both branches, as we prove in Appendix~\ref{app:proof}. The stationarity condition in \cref{eq:legendre-branch} then imposes
\begin{equation}
x=U+\frac1U
\qquad \implies \qquad
U(x)=\frac{x-\sqrt{x^2-4}}{2},
\label{eq:Ux}
\end{equation}
where we chose the branch $0<U(x)<1$.
Thus, one can fix $x$, compute $U(x)$ using \cref{eq:Ux}, and then solve the original two saddle-point equations~\eqref{eq:ddelta-2} and~\eqref{eq:guionnet-U-explicit}
for $s$ and $\ddelta$ --- instead of fixing $s$ and solving
for $U$ and $\ddelta$, as we did in \cref{sec:numerical-spe}. Each solution gives the candidate rate
\begin{equation}
I_b(x)=\frac{s_b(x)x}{2}
-\mathcal S\bigl(s_b(x);U(x),\ddelta_b(x)\bigr),
\label{eq:Ib}
\end{equation}
and we retain the solution that yields the lowest branch. Equation~(\ref{eq:Ib}) gives the expression for $I_{\rm loc}(x)$ given in Eq.~(\ref{Iloc_intro}) in the main results.  

In \cref{sec:fixed-x-numerics} below,
we implement this procedure numerically for $p=1/2$. Next, 
in \cref{sec:genp},
we present an alternative analytical approach valid for arbitrary $p \in (0,1)$.

\subsubsection{Numerical analysis at $p=\frac{1}{2}$}
\label{sec:fixed-x-numerics}

We first focus on $p=1/2$, which is the value studied in Fig.~1 of Ref.~\cite{cook2024largedeviation}. We scan the prescribed largest eigenvalue $x$ on a grid of $10^2$ points in
$[2.30,\,2.80]$; 
at each $x$, we fix $U=U(x)$ using \cref{eq:Ux}, 
and solve the two
saddle-point equations~\eqref{eq:ddelta-2} and~\eqref{eq:guionnet-U-explicit} for the pair $(s,\ddelta)$.
Since these are two nonlinear equations with possibly several solutions, we use a
multistart strategy, i.e.~the root finder is launched from a grid of $7\times 8$ initial
values of $(s,\ddelta)$; 
we only keep the solutions whose weight is in the physical range,
$0<\ddelta<1$, and $s>0$ (with acceptance threshold $10^{-9}$).
For each surviving solution, we evaluate the rate $I_b(x)$ in \cref{eq:Ib} using 
the full action~\eqref{eq:action-guionnet} for the localized branch, while
the Gaussian (GOE) branch has $\ddelta=0$ and
the closed form 
$\gaussrate$
in \cref{eq:vergassola}. 
The crossing point $x_c$ was located by root finding on $(I_{\rm loc}-I_{\rm GOE}$), where
$I_{\rm loc}$ is the lowest-rate localized candidate. We found $x_c=2.51016$, with
$\ddelta=0.27278$ and $s=1.1009$ on the localized branch.

\begin{figure}
    \centering
    \includegraphics[width=0.45\linewidth]{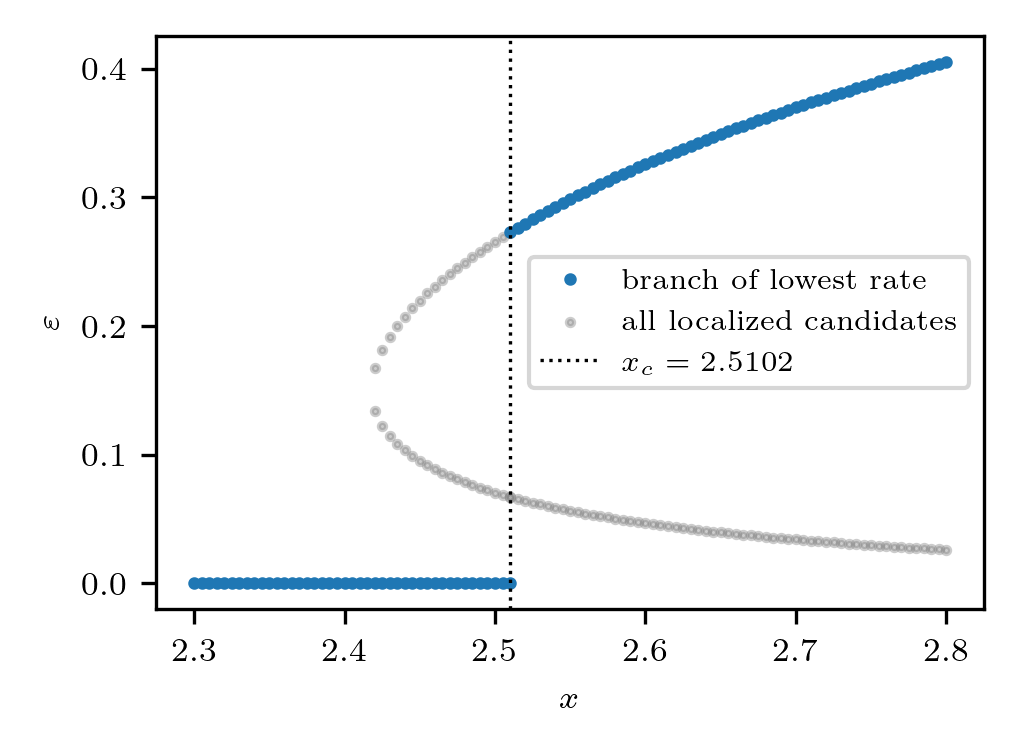}
    \put(-230,10){} 
    \hspace{10pt}
    \caption{Weight $\ddelta$ of the localized component as a function of the prescribed
    largest eigenvalue $x$ ($p=1/2$). Blue: branch of lowest rate; it is $\ddelta=0$ (GOE)
    up to $x_c\simeq 2.5102$ (dotted line), where it jumps to $\ddelta\simeq 0.273$.
    Grey: all localized stationary points found numerically at each $x$.}
    \label{fig:vs_x}
\end{figure}

In \cref{fig:vs_x} we report the weight $\ddelta$ of the localized component, and in \cref{fig:vs_x-intro} the corresponding rate function.
First, in \cref{fig:vs_x} the grey points show that, at a given $x$, the two saddle-point
equations admit \emph{two} distinct localized solutions, in addition to the GOE one
($\ddelta=0$). These are stationary points of the action in the variables $(s,\ddelta)$
and merge in a saddle-node at $x\simeq 2.42$: below it, no localized solution exists.
The upper branch, with
larger $\ddelta$ increasing with $x$, is the one with the lowest rate and is the one
selected in \cref{fig:vs_x-intro} (it is the branch that crosses $I_{\rm GOE}$ at $x_c$). 
The blue curve in \cref{fig:vs_x}, indicating the optimal solution, is thus $\ddelta=0$ for $x<x_c$, and jumps discontinuously to $\ddelta\simeq 0.273$
at $x_c$, after which it grows smoothly with $x$.

This may be interpreted as a first-order localization transition in the optimal configuration, which changes abruptly from a delocalized to a partially localized one.
Note also that the localized solution appears
at $x\simeq 2.42<x_c$ with a finite weight, i.e.~it is metastable between $2.42$ and
$x_c$, where $I_{\rm loc}>I_{\rm GOE}$.

Moreover, \cref{fig:vs_x-intro} shows that for $x<x_c$ the lowest branch of the rate function coincides with $I_{\rm GOE}$, and for $x>x_c$ with
$I_{\rm loc}$, which lies below it. By stationarity, $\dd I_b/\dd x=s_b/2$. At $x_c$ the two
branches have different slopes: $s_{\rm GOE}=\sqrt{x_c^2-4}\simeq 1.517$ and
$s_{\rm loc}\simeq 1.101$. The lowest (optimal) branch therefore has a kink at $x_c$, where the
slope $\dd I_b/\dd x$ drops from $\simeq 0.76$ to $\simeq 0.55$. Since the slope \emph{decreases}, the
kink is concave and the rate function is not convex, in agreement with the expectation
stated at the beginning of \cref{sec:rate}. As discussed there, the Legendre transform of the scaled CGF would
replace this region by its convex envelope, while the branchwise comparison keeps the kink.

As mentioned above, in Ref.~\cite{cook2024largedeviation} the authors studied numerically the solution to their rigorous variational equation. In particular, in their
Fig.~1 they show the case $p=1/2$, 
which can be directly compared with the results of this Section.
Our crossing point $x_c$ turns out to be consistent
with their reported onset near $2.52$, obtained
on a grid of spacing $\Delta x = 0.02$.
Furthermore, the weight $\alpha_x^*$ (in their Fig.~1) of the localized eigenvector jumps at the transition to approximately
$0.280$, which is consistent with our value for $\ddelta$. 
As we will show in \cref{sec:comparison-CDG}, this is no coincidence.

\subsubsection{Analysis for generic $p$}
\label{sec:genp}

\begin{figure}[t]
 \centering
 \includegraphics[width=0.97\linewidth]{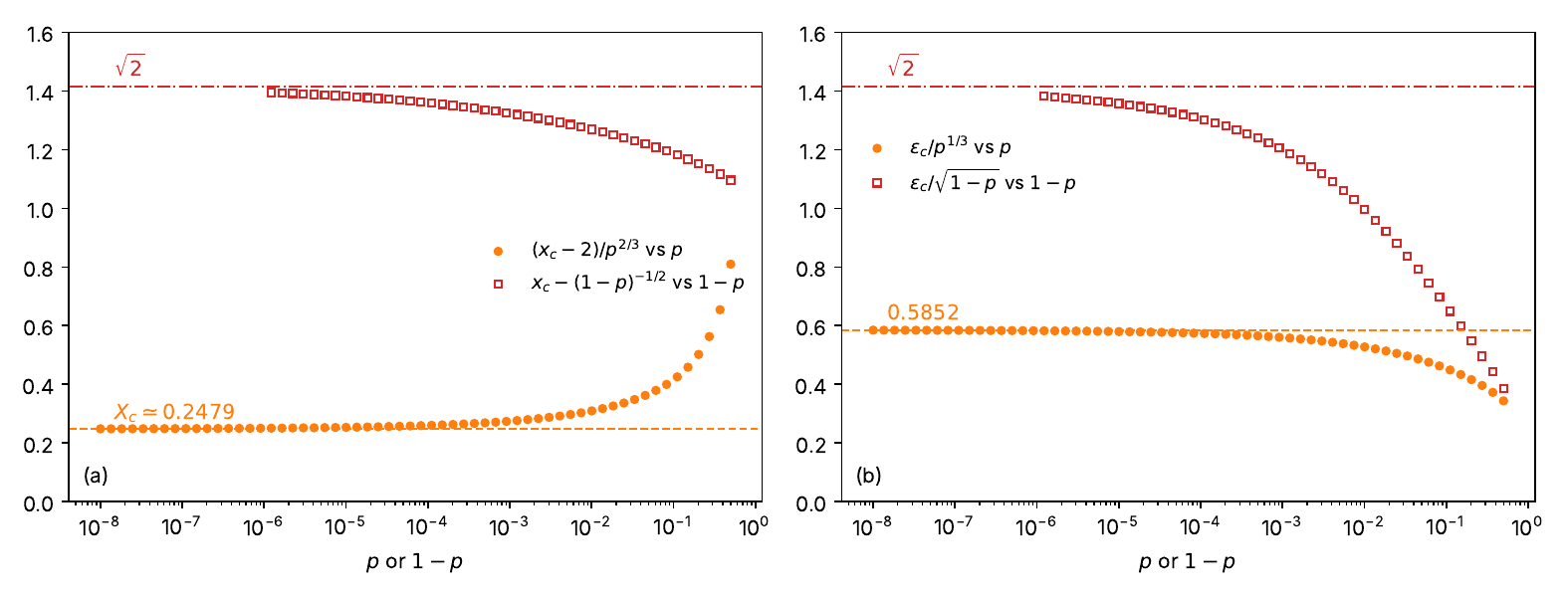}
 \caption{Approach of the transition point and of the jump of the localized weight to
 their asymptotic behaviors, shown in \cref{fig:xc-epsc-vs-p}. (a) $(x_c-2)/p^{2/3}$ as
 a function of $p$ (circles), which tends to $X_c\simeq0.2479$ for $p\to0^+$,
 Eq.~\eqref{eq:strong-threshold}, and $x_c-(1-p)^{-1/2}$ as a function of $1-p$
 (squares), which tends to $\sqrt2$ for $p\to1^-$,
 Eq.~\eqref{eq:weak-threshold-leading}. (b) Same for the jump of the localized weight:
 $\ddelta_c/p^{1/3}$ (circles), which tends to $0.5852$, and $\ddelta_c/\sqrt{1-p}$
 (squares), which tends to $\sqrt2$. 
 }
 \label{fig:xc-epsc-asymptotics}
\end{figure}

To treat the case of general $p$, we note that the localized branch admits an explicit parametric representation
which allows to (i)~obtain $\ddelta$ as a function of $x$, and (ii)~determine $x_c(p)$ from the root of a single-variable equation. 
In terms of
${\mathfrak q}=\sqrt{D_1/D_0}\in(0,1)$ (see \cref{eq:guionnet-D0,eq:guionnet-D1}), let us define the function
\begin{equation}
    B({\mathfrak q})=(1-p)(1-{\mathfrak q}^3+{\mathfrak q}^5)+p\,{\mathfrak q}^2.
    \label{eq:B-q}
\end{equation}
One then obtains $\ddelta$ as a function of $x$ in the following parametric form,
by varying ${\mathfrak q}$:
\begin{align}
    x({\mathfrak q})&=\frac{B({\mathfrak q})}{{\mathfrak q}^2\sqrt{\big[p+(1-p){\mathfrak q}\big](1-p)(1-{\mathfrak q}^3)}},
    \label{eq:x-q}\\
    \ddelta({\mathfrak q})&=\frac{p\,(1-{\mathfrak q}^2)\,B({\mathfrak q})}
    {{\mathfrak q}^4\big[p+(1-p){\mathfrak {\mathfrak q}}\big]\big[1+V({\mathfrak q})^2\big]-\big(1-p+p\,{\mathfrak q}^2\big)B({\mathfrak q})} ,
    \label{eq:eps-q}
\end{align}
where
\begin{equation}
    V({\mathfrak q})=\frac{x({\mathfrak q})+\sqrt{x({\mathfrak q})^2-4}}{2}=\frac{1}{U\big(x({\mathfrak q})\big)} .
    \label{eq:V-q}
\end{equation}
Similarly, the difference between the localized and the GOE rate functions at $x=x({\mathfrak q})$ reads
\begin{align}
    I_{\rm loc}-\gaussrate
    ={}&\frac{\big[p+(1-p){\mathfrak q}^3\big]^2}{4(1-p)(1-{\mathfrak q}^3)\big[p+(1-p){\mathfrak q}\big]}
    +\frac{p\,(1-{\mathfrak q}^2)\,\big[B({\mathfrak q})+{\mathfrak q}^2\big]}{4{\mathfrak q}^4\big[p+(1-p){\mathfrak q}\big]}
    \nonumber\\
    &-\frac{V({\mathfrak q})^2}{4}+\frac12\ln V({\mathfrak q})+\frac14\ln\!\big[(1-p)(1-{\mathfrak q}^3)\big]
    -\frac54\ln\!\big[p+(1-p){\mathfrak q}\big],
    \label{eq:Delta-q}  
\end{align}
which, together with Eq.~\eqref{eq:x-q}, gives $I_{\rm loc}(x)$ in parametric form. The root of this equation determines ${\mathfrak q}_c$, and hence the transition point $x_c(p)=x({\mathfrak q}_c)$. To determine in which interval one must vary ${\mathfrak q}$, note that, as ${\mathfrak q}$ increases from $0$
to some value ${\mathfrak q}_{\rm min}(p)$, one finds that $x({\mathfrak q})$ decreases monotonically from
$+\infty$ to its minimum $x_{\rm min}(p)$, below which no localized solution exists
(e.g.\ ${\mathfrak q}_{\rm min}\simeq0.77964$ and $x_{\rm min}\simeq2.41773$ for $p=1/2$). This
interval describes the localized branch with the larger weight $\ddelta$, while the
interval ${\mathfrak q}_{\rm min}<{\mathfrak q}<1$ corresponds to the second localized solution, which is never
selected.
Along the selected branch, $0<{\mathfrak q}<{\mathfrak q}_{\rm min}$, the right-hand side of
Eq.~\eqref{eq:Delta-q} is a strictly decreasing function of $x$: since
$\mathrm dI_b/\mathrm dx=s_b/2$ on each branch, its derivative is
$(s_{\rm loc}-s_{\rm GOE})/2<0$, see \cref{app:transition-order}. It is positive at
$x=x_{\rm min}$, where the localized solution is metastable, and negative for
$x\to\infty$, so that it has a unique root ${\mathfrak q}_c\in(0,{\mathfrak q}_{\rm min})$. The transition point
is $x_c=x({\mathfrak q}_c)$, and $\rate(x)=I_{\rm loc}(x)$ for $x\geq x_c$, while
$\rate(x)=\gaussrate(x)$ for $x\leq x_c$.
For $p=1/2$, Eq.~\eqref{eq:Delta-q} gives ${\mathfrak q}_c\simeq0.71051$, hence
$x_c=x({\mathfrak q}_c)\simeq2.51016$ and $\ddelta_c=\ddelta({\mathfrak q}_c)\simeq0.27278$, in agreement with
the direct numerical solution of the saddle-point equations in \cref{sec:rate}
(see \cref{fig:vs_x}). In Fig.~\ref{fig:xc-epsc-vs-p} we show a plot of $x_c(p)$ and of $\ddelta_c(p)$ for arbitrary values of $p \in (0,1)$.
The precise asymptotic predictions of Appendix~\ref{app:strong-dilution} for $p \to 0^+$ and Appendix~\ref{app:weak-dilution}
for $p \to 1^-$ are checked in Fig.~\ref{fig:xc-epsc-asymptotics}.
Finally, the far-right tail of $I_{\rm loc}(x)$, see \cref{eq:large-x-rate}, is derived in \cref{app:large-s}.

\section{Comparison with the variational formula of Cook, Ducatez and Guionnet \cite{cook2024largedeviation}}
\label{sec:comparison-CDG}

In this Section we show that, for the diluted Gaussian model, the explicit saddle-point
equations of the replica calculation presented in \cref{sec:spe-explicit} coincide with
the stationarity conditions of the rigorous variational formula of Cook, Ducatez and
Guionnet (CDG)~\cite{cook2024largedeviation}. For this model the localized part of the
top eigenvector is carried by a single site~\cite[Thm.~2.15]{cook2024largedeviation},
so that the relevant formula is their one-site one, which, as we show,  matches the single-hub Ansatz
of \cref{sec:hub}.

\subsection{CDG's formula for a single localized site}
\label{sec:CDG-theorem}
The matrix model studied by CDG is exactly the one of Eq.~\eqref{eq:def_entries}, and we first report here some of their main results, which are relevant for the case of the diluted Gaussian distribution~\eqref{eq:diluted_Gaussian} studied in this work\footnote{Note that CDG denote the entry distribution by $\mu$. Since here this symbol is already used for the replica density, we will keep writing $\nu$.}. First, let $\psi_\nu(t)\equiv\Lambda_\nu(t)/t^2$, and $\psi_\nu^{\lim}\equiv\limsup_{|t|\to\infty}\psi_\nu(t)$ (i.e.~$\psi_\nu^{\lim}=A/2$ in our language). Theorem~2.15 in~\cite{cook2024largedeviation} provides the conditions under which the localized part of the top eigenvector is carried by one single coordinate: these are 
(i) $\sup_t\Lambda_\nu''(t)<\infty$;
(ii) $\nu$ is symmetric; and 
(iii) $\psi_\nu$ is 
strictly increasing 
on $\mathbb R_+$. 
In particular, the diluted Gaussian distribution~\eqref{eq:diluted_Gaussian} satisfies all these hypotheses, with $\psi_\nu(0)=1/2$, and $\psi_\nu^{\lim}=1/(2p)$.

Next, for $x\geq2$ let $\theta_x^\pm=\frac14\left(x\pm\sqrt{x^2-4}\right)$, i.e.~the two roots of $x=2\theta+\frac{1}{2\theta}$, and let 
$\sigma(x)$ denote again
the semicircle law~\eqref{eq:semicircle}. 
CDG also define the quantities
\begin{align}
    J(x,\theta)&=\begin{cases}
        \theta^2, & \theta\leq\theta_x^-,\\[1mm]
        \theta x-\frac12\int\ln(x-\lambda)\,\dd\sigma(\lambda)-\frac12\ln(2\theta)-\frac12, & \theta\geq\theta_x^-,
    \end{cases}
    &
    q_x(\theta)^2&=\Big(1-\frac{\theta_x^-}{\theta}\Big)_+ ,
    \label{eq:cdg-J-q}
\end{align}
and, for $a\in[0,1]$, the \textit{one-site restricted annealed free energy}\footnote{Note that CDG use the letter $\alpha$ both for the physical weight and for the second argument of $\widehat\varphi$. Here the latter is instead called $a$.} 
\begin{align}
    \widehat\varphi(\theta,a)&=\theta^2\left[(1-a)^2+2\psi_\nu^{\lim}a^2\right]+\Phi_\infty(\theta,1-a)-\frac a2,
    \label{eq:cdg-phihat}\\
    \Phi_\infty(\theta,1-a)
    &=\sup_{\substack{\varrho\in\mathcal P(\mathbb R)\\ \int y^2\dd\varrho(y)=1-a}}
    \left\{\int\Lambda_\nu\big(2\theta\sqrt a\,y\big)\,\dd\varrho(y)-H(\varrho|\gamma)\right\},
    \label{eq:cdg-Phi}
\end{align}
where $\gamma$ is the standard Gaussian measure (i.e.~$\dd \gamma(x) =\frac{1}{\sqrt{2\pi}}\ee^{-x^2/2}\dd{x}$) and
\begin{equation}
    H(\nu_1|\nu_2) = \int \dd{x} \nu_1(x) \ln \frac{\nu_1(x)}{\nu_2(x)}
    \label{eq:KL}
\end{equation}
is the relative entropy (or Kullback--Leibler divergence). 
The notation $\mathcal P(\mathbb R)$ in~\eqref{eq:cdg-Phi} stands for the set of probability densities supported on $\mathbb R$. As it is rigorously proven in~\cite{cook2024largedeviation}, the rate function of $\lambda_{\max}$ can then be expressed as the solution of the variational problem (see Eqs.~(2.33)--(2.34) therein)
\begin{equation}
    I^\nu(x)=\inf_{0\leq\alpha\leq1-c_\nu/x^4}\widehat{\mathcal J}(x,\alpha),
    \qquad
    \widehat{\mathcal J}(x,\alpha)=\sup_{\theta\geq0}\Big\{J(x,\theta)-\widehat\varphi\big(\theta,q_x(\theta)^2\alpha\big)\Big\},
    \label{eq:cdg-rate-one-site}
\end{equation}
for some constant $c_\nu\in(0,1)$, whose precise value is actually irrelevant (its purpose is to rule out almost fully localized eigenvectors, and the limit does not depend on it~\cite{cook2024largedeviation}). 
For $\alpha=0$ one recovers the GOE rate function as $\widehat{\mathcal J}(x,0)=\sup_\theta\{J(x,\theta)-\theta^2\}=\gaussrate(x)$ (see \cref{eq:vergassola}). 
Otherwise, Theorem~2.15 in~\cite{cook2024largedeviation}
shows that the top eigenvector (conditionally on $\lambda_{\max}\simeq x$) possesses one exceptional component whose
squared amplitude converges (in the sense of (2.35)
in~\cite{cook2024largedeviation}) to the minimizing value
$\alpha=\alpha^*_x$ (so that $\alpha$ is the counterpart of our localization weight $\ddelta$).

\subsection{Explicit solution of the variational problem for the diluted Gaussian model}
\label{sec:explicit-CDG}
The variational form~\eqref{eq:cdg-rate-one-site} of the rate function~$\rate(x)$ is a rigorous result, and it can be implemented numerically (see for instance Fig.~1 in~\cite{cook2024largedeviation}, which is obtained by evaluating $\Phi_\infty$ numerically through Eq.~(2.16) therein). However, as we now show, such variational problem can actually be solved explicitly for the case of the diluted Gaussian model.

The only ingredient of $\widehat\varphi$ in Eq.~\eqref{eq:cdg-phihat} that is not
explicit is the function $\Phi_\infty(\theta,1-a)$, defined in Eq.~\eqref{eq:cdg-Phi}
as a constrained maximization over probability measures. As a first step, we evaluate
it explicitly. We impose the normalization and the second-moment constraint in
Eq.~\eqref{eq:cdg-Phi} by means of two Lagrange multipliers $\eta'$ and $\eta$, and
introduce the functional
\begin{equation}
  \mathcal L[\varrho;\eta,\eta'] \equiv
  \int \dd{y}\, \varrho(y)\,\Lambda_\nu\big(2\theta\sqrt a\,y\big)
  -\int \dd{y}\, \varrho(y) \ln \frac{\varrho(y)}{\gamma(y)}
  +\eta \left[1-a - \int \dd{y}\, \varrho(y)\, y^2 \right]
  + \eta' \left[1 - \int \dd{y}\, \varrho(y) \right],
  \label{eq:cdg-Lagrangian}
\end{equation}
where, with a slight abuse of notation, $\gamma(y)=e^{-y^2/2}/\sqrt{2\pi}$ denotes the
density of $\gamma$. The first two terms are the functional maximized in
Eq.~\eqref{eq:cdg-Phi}. Since it is strictly concave in $\varrho$ and the constraints
are linear, standard convex duality gives
\begin{equation}
  \Phi_\infty(\theta,1-a)=\inf_{\eta}\,\sup_{\varrho}\,\mathcal L[\varrho;\eta,\eta'],
  \label{eq:cdg-Phi-minmax}
\end{equation}
where $\eta'$ is fixed by the normalization of $\varrho$. At fixed $\eta$, the
condition $\delta\mathcal L/\delta\varrho(y)=0$ yields
\begin{equation}
  \varrho_\eta(y)=\frac{\gamma(y)}{Z_\gamma(\eta)}\,
  e^{\Lambda_\nu(2\theta\sqrt a\,y)-\eta y^2},
  \label{eq:cdg-rho-opt} \qquad
    Z_\gamma(\eta)=\int\dd\gamma(y)\,e^{\Lambda_\nu(2\theta\sqrt a\,y)-\eta y^2},
\end{equation}
with $1+\eta'=\ln Z_\gamma(\eta)$, and $Z_\gamma(\eta)$ is the normalization. 
Inserting $\varrho_\eta$ back into
Eq.~\eqref{eq:cdg-Lagrangian}, the entropy term cancels the terms involving
$\Lambda_\nu$ and $\eta y^2$ up to $\ln Z_\gamma(\eta)$, so that
$\sup_\varrho\mathcal L=\eta(1-a)+\ln Z_\gamma(\eta)$. Hence\footnote{This agrees with
Eq.~(2.16) of~\cite{cook2024largedeviation} for the case of a single localized site,
with the identification $\zeta=\eta+\frac12$.}
\begin{equation}
    \Phi_\infty(\theta,1-a)=\inf_\eta\Big\{\eta(1-a)+\ln Z_\gamma(\eta)\Big\},
    \qquad
    Z_\gamma(\eta)=\int\dd\gamma(y)\,e^{\Lambda_\nu(2\theta\sqrt a\,y)-\eta y^2},
    \label{eq:cdg-Phi-dual}
\end{equation}
where the infimum runs over the values of $\eta$ for which $Z_\gamma(\eta)<\infty$.
Since $\ln Z_\gamma$ is strictly convex in $\eta$, the infimum is attained at the unique
solution of $\partial_\eta\big[\eta(1-a)+\ln Z_\gamma(\eta)\big]=0$, i.e.\
$\int\dd{y}\,y^2\varrho_\eta(y)=1-a$. This is precisely the second-moment constraint, so
that the maximizer in Eq.~\eqref{eq:cdg-Phi} is $\varrho_\eta$ evaluated at this value
of $\eta$.

For the diluted Gaussian~\eqref{eq:diluted_Gaussian}, $e^{\Lambda_\nu(2\theta\sqrt a\,y)}=1-p+p\,e^{2\theta^2a\,y^2/p}$, and the Gaussian integrals can be computed explicitly:
\begin{equation}
    Z_\gamma(\eta)=\frac{1-p}{\sqrt{A_0}}+\frac{p}{\sqrt{A_1}},
    \qquad
    A_0=1+2\eta,\quad A_1=A_0-\frac{4\theta^2a}{p}>0 .
    \label{eq:cdg-Zgamma}
\end{equation}
The optimal $\varrho$, i.e. $\varrho_\eta$ evaluated at the optimal $\eta$, is thus a mixture of two centered Gaussians, with variances $1/A_0$ and $1/A_1$. Since, from Eq.~(\ref{eq:cdg-Phi-dual}), $-\Phi_\infty=\sup_\eta\{\cdots\}$, the whole variational problem~\eqref{eq:cdg-rate-one-site} 
can be rewritten as\footnote{Note that for $\theta\leq\theta_x^-$ one has $q_x(\theta)^2=0$, hence $a=0$ for any $\alpha$, and then
$\Phi_\infty(\theta,1)=0$, $\widehat\varphi(\theta,0)=\theta^2=J(x,\theta)$, so that the quantity
being maximized vanishes identically. Since this value is also attained at $\theta=\theta_x^-$,
the supremum over $\theta\geq0$ coincides with the supremum over $\theta\geq\theta_x^-$.}
\begin{equation}
    I^\nu(x)=\inf_\alpha\ \sup_{\theta\geq\theta_x^-}\ \sup_\eta\ F(\theta,\eta,\alpha),
    \qquad
    F(\theta,\eta,\alpha)=J(x,\theta)-\theta^2\Big[(1-a)^2+\frac{a^2}{p}\Big]+\frac a2-\eta(1-a)-\ln Z_\gamma(\eta),
    \label{eq:cdg-F}
\end{equation}
with $a=q_x(\theta)^2\alpha$.

The only remaining task is that of optimizing the function $F$ with respect to its three scalar arguments. As we now show, the ensuing stationary conditions actually coincide with the saddle-point equations that we found within the replica formalism. To see this, let us
trade $(\theta,\eta,\alpha)$ for the variables of our replica calculation by mapping 
\begin{equation}
    U\equiv2\theta_x^-=\frac{x-\sqrt{x^2-4}}{2},\qquad
    s\equiv2\theta-U,\qquad
    \ddelta\equiv\alpha,
    \label{eq:cdg-dictionary}
\end{equation}
where $U$ is a fixed number once $x$ is given (indeed, it satisfies $x=U+1/U$ thanks to \cref{eq:Ux}). 
From \cref{eq:cdg-J-q} we thus have $q_x(\theta)^2=s/(s+U)$, 
and from \cref{eq:cdg-F} it is
$a=s\ddelta/(s+U)$.
Upon calling
\begin{equation}
        D\equiv\frac{1+2\eta}{2\theta}, \qquad     D_1\equiv D-\frac{s\ddelta}{p},
\end{equation}
we can rewrite $Z_\gamma(\eta)$ in \cref{eq:cdg-Zgamma} using
$A_0=(s+U)D$ and $A_1=(s+U)D_1$.
Note that $D$ is for the moment a free variable, 
but we anticipate that it will be identified with 
$D_0$ in \cref{eq:guionnet-D0}
by the stationarity conditions. The map $(\theta,\eta,\alpha)\mapsto(s,D,\ddelta)$ is a smooth invertible change of variables (for $s>0$), so that stationary points are the same in both sets of variables.
Using now that $\int\ln(x-\lambda)\dd\sigma(\lambda)=\frac{U^2}{2}-\ln U$, 
one can simplify the function $F$ in Eq.~\eqref{eq:cdg-F} as
\begin{equation}
    F=\frac{(s+U)\,x}{2}-\frac{U^2}{4}+\frac12\ln U-\frac{[U+s(1-\ddelta)]^2}{4}-\frac{s^2\ddelta^2}{4p}-\frac12D\,[U+s(1-\ddelta)]-\ln(\frac{1-p}{\sqrt D}+\frac{p}{\sqrt{D_1}}).
    \label{eq:cdg-F-replica-main}
\end{equation}
In Appendix~\ref{app:stationarity} we find the stationary points of this function with respect to $(D,s,\ddelta)$ at fixed $x$.
We thus prove that the stationarity conditions of CDG's functional~\eqref{eq:cdg-rate-one-site}, at fixed $x$, are exactly the two saddle-point equations~\eqref{eq:ddelta-2} and~\eqref{eq:guionnet-U-explicit} that we solved numerically in \cref{sec:rate} with $U=U(x)$, plus $D\equiv D_0$, with $D_0$ given in \cref{eq:guionnet-D0}. Moreover, one can show that
\begin{equation}
    F\big|_{D=D_0}=\frac{sx}{2}-\mathcal S(s;U,\ddelta),
    \label{eq:S-identification}
\end{equation}
with $\mathcal S$ given in \cref{eq:action-guionnet}. Therefore, at every stationary point,
\begin{equation}
    I^\nu(x)\Big|_{\rm stationary}=\frac{sx}{2}-\mathcal S(s;U,\ddelta)=I_b(x),
    \qquad
    \alpha^*_x=\ddelta_b(x),
\end{equation}
that is, the branchwise rate function of the replica calculation, with the localization weight $\ddelta$ identified with $\alpha$. 

\section{A mechanical analogy}
\label{sec:mechanical}

The counting argument of \cref{sec:universality} tells us \emph{when} the details of the entry distribution $\nu$ become relevant to the leading-order action, but it does not immediately tell us \emph{which} of the two competing mechanisms is favored, nor why dilution should promote localization. A simple mechanical analogy sheds some light on these questions and provides a physical interpretation of several of the results obtained above.

\subsection{Springs, stiffness, and the two mechanisms}
\label{sec:springs}

Let us think of each independent matrix element $X_{ij}$ as a spring, and of the argument of the corresponding $\Lambda_\nu$ in \cref{eq:avg_over_H}, namely $t_{ij}=\frac{\beta}{\sqrt N}\sum_\alpha v_{i\alpha}v_{j\alpha}$ (and similarly for the diagonal entries), as the force applied to it. This force is thus determined by the replicated vectors $\vb v_\alpha$: in the zero-temperature limit $\beta\to\infty$ required by \cref{eq:replica-trick}, these all align with the top eigenvector of $H$, i.e.~$\vb v_\alpha\simeq\sqrt N\,\mathbf u$ with $|\mathbf u|=1$ (see \cref{sec:continuum}), and since $n=s/\beta$ the forces read\footnote{Equivalently, by the Hellmann--Feynman theorem, $\partial\lambda_{\max}/\partial H_{ij}=(2-\delta_{ij})\,u_iu_j$, so that, to linear order, the weight $\ee^{sN\lambda_{\max}/2}$ in \cref{eq:def-phi} acts on each entry $X_{ij}$ as a linear field $t_{ij}$, given by \cref{eq:springs-force}.}
\begin{equation}
    t_{ij}=s\sqrt N\,u_iu_j\quad(i<j),\qquad
    t_{ii}=s\sqrt{N/2}\;u_i^2 .
    \label{eq:springs-force}
\end{equation}
A spring is thus strongly pulled when the eigenvector has large components on the sites it connects.
Under the action of this force, the distribution of the entry is tilted from $\nu(y)$ to
\begin{equation}
    \nu_t(y)=\nu(y)\,\ee^{ty-\Lambda_\nu(t)}.
\end{equation}
The mean value of the entry under the tilted distribution,
\begin{equation}
    \langle y\rangle_t=\Lambda_\nu'(t),
\end{equation}
can thus be interpreted as the mean extension of the spring, and the CGF itself as its integrated response as the applied force is gradually increased from zero to $t$,
\begin{equation}
    \Lambda_\nu(t)
    =\int_0^t \dd{t'}\,\langle y\rangle_{t'}.
\end{equation}
Since the $\Lambda_\nu(t_{ij})$ enter the exponent of \cref{eq:avg_over_H} with a positive sign, a larger response of the springs favors the corresponding configuration\footnote{Equivalently, one can check that $\Lambda_\nu(t)=t\langle y\rangle_t-H(\nu_t|\nu)$, \ie~$\Lambda_\nu$ is the work done by the force minus the cost $H(\nu_t|\nu)$ of deforming the entry, given by the relative entropy~\eqref{eq:KL} of the tilted distribution.}. 

\begin{figure}
    \centering
    \includegraphics[width=0.45\linewidth]{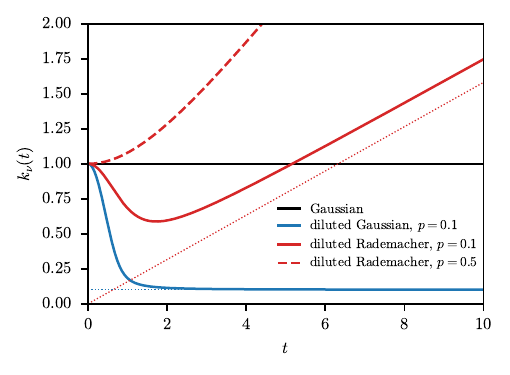}
\caption{Effective stiffness $k_\nu(t)=t^2/[2\Lambda_\nu(t)]$, see \cref{eq:springs-stiffness-new}, as a function of the applied ``force'' $t$, for entry distributions of unit variance, so that $k_\nu(0)=1$. Gaussian entries (black) correspond, in the analogy, to harmonic springs of constant stiffness $k_\nu\equiv1$. Diluted Gaussian entries, see \cref{eq:diluted_Gaussian} (blue), soften monotonically from $k_\nu(0)=1$ to $k_\nu(\infty)=p$ (dotted blue line). Diluted Rademacher entries with $p<1/3$, see \cref{eq:diluted_Rademacher} (solid red), initially soften but eventually harden under sufficiently strong forces, with $k_\nu(t)\simeq\sqrt p\,t/2$ (dotted red line); for $p>1/3$ (dashed red) they are instead sharply sub-Gaussian, with $k_\nu(t)\geq1$.}
    \label{fig:stiffness-new}
\end{figure}

A centered Gaussian entry of variance $1/k$ behaves, in this analogy, as a harmonic spring of stiffness $k$: its extension is proportional to the applied force, $\langle y\rangle_t=t/k$, and $\Lambda_\nu(t)=t^2/(2k)$.
For a generic entry distribution, the response is no longer linear, and it is convenient to introduce an effective, force-dependent stiffness
\begin{equation}
    k_\nu(t)\equiv\frac{t^2}{2\Lambda_\nu(t)}
    =\frac{1}{2\psi_\nu(t)},
    \label{eq:springs-stiffness-new}
\end{equation}
with $\psi_\nu(t)=\Lambda_\nu(t)/t^2$ (as in \cref{sec:CDG-theorem} and~\cite{cook2024largedeviation}). In other words, $k_\nu(t)$ is the stiffness of an equivalent harmonic spring having the same integrated response as the actual spring at the prescribed force $t$. 
Since we have normalized the variance of the entries to $\kappa_2=1$, all springs have the same stiffness in the limit of vanishing force, $k_\nu(0)=1$, irrespective of the details of $\nu$. On the other hand, the definition~\eqref{eq:criterium} of the parameter $A$ can now be recast as
\begin{equation}
    A^{-1}=\inf_t k_\nu(t).
\end{equation}
Thus $A$ provides a measure of how soft the springs can become relative to their common small-force stiffness. The effective stiffness is plotted in \cref{fig:stiffness-new} for a few selected entry distributions.

In this mechanical picture, producing an atypically large top eigenvalue amounts to finding a favorable way of distributing the deformation among the springs. In the delocalized mechanism, the deformation is spread over all the $\mathcal O(N^2)$ springs, each of which is subject to a weak force of order $N^{-1/2}$ (since $u_i=\mathcal O(N^{-1/2})$ in \cref{eq:springs-force}). Although the deformation of each individual spring is small, their combined effect is sufficient to produce a finite displacement of the top eigenvalue away from the edge of the spectrum. In this regime, all springs respond essentially linearly, and only their common stiffness $k_\nu(0)=1$, \ie~the variance of the matrix entries, matters. This explains why the corresponding large-deviation rate function is universal and coincides with $\gaussrate(x)$.

In the localized mechanism, by contrast, a substantial part of the deformation is concentrated on the springs connected to a single site, namely the hub. The $\mathcal O(N)$ springs associated with its row (or, equivalently, its column) are now subject to forces of order unity, see \cref{eq:hub-bulk-counting}, while the spring associated with its diagonal element is subject to a force of order $\sqrt N$ (as can be seen by taking $u_1^2=\ddelta=\mathcal O(1)$ and $u_j=\mathcal O(N^{-1/2})$ for $j\geq2$ in \cref{eq:springs-force}). The springs involving the hub are therefore driven outside their linear-response regime, whereas the remaining springs, which connect the bulk sites to one another, still respond linearly. The cost of the fluctuation now probes $k_\nu(t)$ over a broad range of forces, including its asymptotic behavior at large $t$.\footnote{For instance, for the diluted Gaussian law the mean extension of the diagonal spring of the hub is $\Lambda_\nu'(t_{11})\simeq t_{11}/p$, \ie~$H_{11}\simeq s\ddelta/p$; in the far tail, where $\ddelta\to1$ and $x\simeq s/p$ (see \cref{app:large-s}), this gives $H_{11}\simeq x$. Note, however, that the forces~\eqref{eq:springs-force} only capture the first-order response of $\lambda_{\max}$ to the deformation of the entries, and not the collective response of the bulk, which shifts $\lambda_{\max}$ beyond first order 
(as for a rank-one perturbation $\theta\,\mathbf u\mathbf u^T$ of a Wigner matrix, whose top eigenvalue converges to $\theta+1/\theta>\theta$ for $\theta>1$~\cite{BaikBenArousPeche2005,FeralPeche2007}).
The full calculation accounts for it through $U(x)$, see \cref{eq:Ux}, so that the present mechanical analogy should be taken only as a qualitative guide to the competition between the two mechanisms.\label{foot:bbp}}

The competition between the two mechanisms is thus intimately related to whether the springs \emph{harden} or \emph{soften} under increasing forces. If $k_\nu(t)\geq1$ for all $t$, \ie~for sharply sub-Gaussian laws ($A=1$), there is no energetic advantage in concentrating the deformation on a few springs: the springs are never softer than in their linear-response regime. The delocalized mechanism then prevails, and $\rate(x)=\gaussrate(x)$ for all $x\geq2$ \cite{GuionnetHusson2020,cook2024largedeviation,augeri2023largedeviations}. Gaussian entries, for which $k_\nu\equiv1$, correspond to the marginal case of perfectly harmonic springs. The quadratic energetic cost of a rank-one deformation is then independent of the orientation of the associated vector, a manifestation of the rotational invariance of the GOE. The entropic contribution, however, favors delocalized configurations.

If instead $k_\nu(t)<1$ for some $t$ (i.e.~if $A>1$), then the springs can soften, and there is a potential advantage in concentrating the deformation.
This advantage, however, comes at a finite minimal cost.
To see why, note first that in the delocalized mechanism the deformation acts along the existing top eigenvector, so that even a small deformation shifts $\lambda_{\max}$, and the corresponding cost vanishes at the edge as $\gaussrate(x)\simeq\frac23(x-2)^{3/2}$.
In the localized mechanism, instead, the deformation has to create a new eigenvector concentrated on the hub, whose eigenvalue must exceed the edge $\lambda=2$ of the bulk spectrum.
This eigenvalue is given by the diagonal entry $H_{11}$ of the hub, plus a contribution from its ties to the other sites, which, as long as these springs are not deformed, is at most equal to their total strength, $\sum_j H_{1j}^2\simeq1$.
With undeformed springs ($H_{11}\simeq0$), this eigenvalue is thus at most $1$, i.e.~it remains below the edge $\lambda=2$ by a finite amount, so that a localized eigenvector can only appear after a finite deformation of the springs of the hub.
This deformation has to be paid for before any gain is produced, so that the cost of the localized mechanism remains finite even close to the edge.\footnote{Consistently, on the localized solution the diagonal entry of the hub takes the value $H_{11}\simeq s\ddelta/p$ (see the Remark at the end of \cref{sec:spe-explicit}), which remains of order one as $x$ approaches the edge (see \cref{app:strong-dilution}), whereas the diagonal entries of a Wigner matrix are typically of order $N^{-1/2}$. Accordingly, for any $0<p<1$ the localized solution only exists above a spinodal point $x_{\rm min}(p)>2$, where it appears with a finite weight $\ddelta$ (see \cref{fig:xc-epsc-vs-p}).}
For small deviations of $\lambda_{\max}$, the delocalized configuration therefore remains favorable, and the localized one takes over only for sufficiently large deviations.
In the diluted Gaussian model studied here, the crossing of these two costs gives rise to the first-order transition at $x=x_c(p)$ described above, where $\ddelta$ jumps from zero to a finite value: this finite ``activation cost'' is the origin of its first-order character.

The shape of $k_\nu(t)$ also provides some intuition as to how many sites may share the localized weight. If $k_\nu(t)$ decreases monotonically with $t$ on $\mathbb R_+$ (corresponding to hypothesis~(iii) of CDG~\cite{cook2024largedeviation}, see \cref{sec:CDG-theorem}), the more strongly a spring is forced, the softer it becomes. There is then an incentive to concentrate the deformation further rather than to distribute it among several hubs. More explicitly, if a squared force $t^2$ is distributed among several springs, with $t^2=\sum_k t_k^2$, the monotonicity of $\psi_\nu(t)$ implies
\begin{equation}
    \sum_k\Lambda_\nu(t_k)
    =\sum_k t_k^2\psi_\nu(t_k)
    \leq t^2\psi_\nu(t)
    =\Lambda_\nu(t),
\end{equation}
where we have used the symmetry of the entry distribution. The integrated response is therefore enhanced by concentrating the squared force on a single spring. Applied to the hub--bulk interaction, this observation lies at the heart of the argument given in \cref{app:multi-hub}, showing that it is optimal to concentrate the entire localized weight on a single hub (there, the budget $\sum_kt_k^2$ is fixed by the total weight $\ddelta=\sum_k\ddelta_k$).

The situation may be quite different when the stiffness is a non-monotonic function of the applied force. Consider, for instance, the diluted Rademacher law~\eqref{eq:diluted_Rademacher}, 
whose nonzero entries take the values $\pm1/\sqrt p$, and
which is sub-Gaussian for all $p>0$ but not sharply sub-Gaussian for $p<1/3$. In the latter case, the springs soften at small and intermediate forces, but eventually harden again, with $k_\nu(t)\simeq\sqrt p\,t/2$ as $t\to+\infty$ (see the solid red curve in \cref{fig:stiffness-new}). 
This hardening has a simple origin: since the entries are either $0$ or $\pm1/\sqrt p$, the mean extension $\langle y\rangle_t$ of the spring cannot exceed $1/\sqrt p$, no matter how large the applied force, much as for a spring with a mechanical stop. The integrated response $\Lambda_\nu(t)$ then grows only linearly at large $t$, and the effective stiffness increases accordingly.
It may then become advantageous to distribute the deformation among several springs, so as to exploit the softening regime of each of them without driving any one of them too far into the hardening regime. This suggests that localization on several hubs, or more generally on a larger subset of sites, may be favored for such entry distributions.

\subsection{Dilution as a source of softening}

We now examine more closely why dilution provides a natural source of softening. For the diluted Gaussian law in \cref{eq:diluted_Gaussian},
the CGF can be written as
\begin{equation}
    \Lambda_\nu(t)
    =\ln\left\langle
    \ee^{t^2 B_p/(2p)}
    \right\rangle_{B_p},
\end{equation}
where $B_p$ is a Bernoulli variable of mean $p$.
By Jensen's inequality, one has
\begin{equation}
    \Lambda_\nu(t)
    >
    \left\langle\frac{t^2B_p}{2p}\right\rangle_{B_p}
    =\frac{t^2}{2},
    \qquad t\neq0,\quad 0<p<1.
\end{equation}
Consequently, $k_\nu(t)<1$ for any nonzero applied force. Furthermore, the convexity of the function $f(z)=\ln(1-p+p\ee^z)$, together with $f(0)=0$, implies that $f(z)/z$ is an increasing function of $z>0$, thus the same holds 
for 
$\Lambda_\nu(t)/t^2$, where $\Lambda_\nu(t) = f(t^2/(2p))$.
It follows that $k_\nu(t)$ decreases monotonically from $k_\nu(0)=1$ to $k_\nu(\infty)=p$.

Physically, at fixed variance, dilution introduces heterogeneity into the medium: a fraction $1-p$ of the bonds are absent, while the remaining fraction $p$ have variance $1/p$, corresponding to softer springs of stiffness $p$ in the present analogy. For weak forces,
\begin{equation}
    \Lambda_\nu(t)
    \simeq
    \left\langle\frac{t^2B_p}{2p}\right\rangle_{B_p}
    =\frac{t^2}{2},
\end{equation}
and the response simply averages over present and absent bonds; 
the larger response of the present bonds is exactly compensated for by their smaller number. 
For strong forces, on the other hand, the average of the exponential is dominated by the present bonds, and one has
\begin{equation}
    \Lambda_\nu(t)\simeq\frac{t^2}{2p}+\ln p.
\end{equation}
The response is now governed by the softer springs, while the entropic cost $-\ln p$ of selecting a present bond becomes negligible compared to the quadratic contribution. The medium thus appears progressively softer as the applied force increases.

In terms of the entry distribution, this means that large entries are much more likely after dilution than for a Gaussian of the same variance, since $-\ln\nu(y)\simeq p\,y^2/2$ instead of $y^2/2$ for large $|y|$: at fixed variance, dilution concentrates the fluctuations on fewer, larger entries, which is precisely what the localized mechanism exploits.

Interestingly, the preferential selection of the present bonds is explicitly visible in our replica solution. Indeed, the longitudinal distribution associated with the partition function~\eqref{eq:guionnet-Zs-explicit} (i.e.~the distribution of the variable $v$, which describes the bulk components along the direction coupled to the hub) is a mixture of two centered Gaussians, with variances $1/D_0$ and $1/D_1$, respectively. The relative weight of the second Gaussian is
\begin{equation}
    p_{\rm eff}
    =
    \frac{pD_1^{-1/2}}
    {(1-p)D_0^{-1/2}+pD_1^{-1/2}}.
\end{equation}
The two contributions can be interpreted as arising from bulk sites connected to the hub through an absent or a present bond, respectively. Since $D_1<D_0$ in the localized phase, one has $p_{\rm eff}>p$ (for instance, $p_{\rm eff}\simeq0.585$ at $x=x_c$ for $p=1/2$). Thus the presence of a hub favors configurations in which its bonds to the bulk are present, and the sites connected through these bonds also have a larger mean squared longitudinal component. The localized fluctuation therefore exploits not only the possibility of generating large Gaussian entries, but also the possibility of locally reducing the dilution around the hub.

Finally, the mechanical analogy becomes particularly transparent in the far-right tail of $\rate(x)$, where the top eigenvector becomes almost completely localized ($\ddelta\to1$) and the dominant part of the deformation is carried by the diagonal spring of the hub.
At leading order, only the asymptotic stiffness $k_\nu(\infty)=p$ of this spring matters.
Taking into account the factor of two in the variance of the diagonal entries, the corresponding cost is
\begin{equation}
    \rate(x)\simeq\frac{k_\nu(\infty)}{4}\,x^2
    =\frac{px^2}{4},
    \qquad x\to+\infty,
\end{equation}
in agreement with \cref{eq:large-x-rate}.
This has to be compared with the GOE result $\gaussrate(x)\simeq x^2/4$ (see \cref{eq:large-x-rate-GOE}), for which the stiffness remains equal to unity irrespective of the applied force.
The ratio of these two costs is precisely the ratio of the large- and small-force stiffnesses of the diluted Gaussian springs.
In this sense, the far-right tail provides a direct quantitative signature of the softening induced by dilution.

\section{Conclusions}
\label{sec:conclusions}

In this work we have studied the right large deviations of the largest eigenvalue $\lambda_{\max}$ of $N\times N$ Wigner matrices with i.i.d.~entries, i.e.~the probability $\Prob(\lambda_{\max}\simeq x)\asymp \ee^{-N\rate(x)}$ that $\lambda_{\max}$ takes a value $x$ well above the edge $x=2$ of the 
spectral support.
For Gaussian entries, the rate function $\gaussrate(x)$ is known exactly (see \cref{eq:vergassola}), and it turns out to be universal for a broad class of entry distributions. 
By contrast, recent rigorous results~\cite{cook2024largedeviation,augeri2023largedeviations} showed that for sub-Gaussian entries whose cumulant generating function exceeds, for some arguments, that of a Gaussian with the same variance (i.e.~$A>1$ in \cref{eq:criterium}), this universality only holds up to a threshold $x_c$, beyond which the rate function $\rate(x)$ changes and the top eigenvector becomes localized.
Our aim has been to derive this transition physically within the replica formalism, and to compute the new rate function explicitly.

The emerging physical picture is that of two competing mechanisms for producing a large top eigenvalue. 
In the \emph{delocalized} mechanism, all $\mathcal O(N^2)$ matrix entries are collectively shifted by a small amount; the top eigenvector remains spread over all sites, and the cost depends only on the variance of the entries, which explains the universality of $\gaussrate(x)$. 
In the \emph{localized} mechanism, instead, 
the matrix entries involving a single site (its row/column, together with the diagonal element)
become atypically large: the top eigenvector then carries a finite fraction $\ddelta$ of its norm on that site (which we called the hub), and the corresponding cost probes the \textit{full} distribution of the entries, so that the resulting rate function is no longer universal. 

Within the replica formalism, this distinction emerges from a simple counting in powers of $N$: only when a finite weight is concentrated on one site do the higher cumulants of the entry distribution contribute to the leading-order action (see \cref{sec:universality}). 
Capturing the localized mechanism requires going beyond the usual overlap matrix between replicas, and we have done so by working with the full density of the replicated eigenvector components across sites (see \cref{eq:def_mu}), which we split into a singular part carried by the hub and a regular part describing the rest of the matrix (see \cref{eq:fieldAnsatz}).

We have carried out this program explicitly for diluted Gaussian entries, in which each entry is nonzero with probability $0<p<1$ and is otherwise a Gaussian of variance $1/p$. Within a replica-symmetric scenario, the problem reduces to the two algebraic/transcendental equations~\eqref{eq:ddelta-2} and~\eqref{eq:guionnet-U-explicit}, which we solved numerically. 
We find that $\rate(x)=\gaussrate(x)$ for $x<x_c(p)$, while for $x>x_c(p)$ a localized configuration with lower cost takes over. At the transition the hub weight $\ddelta$ jumps discontinuously from zero to a finite value (see \cref{fig:vs_x}), since the localized solution already exists, as a metastable one, below $x_c$. The transition is therefore of first order: the rate function is continuous, but its slope drops at $x_c$ --- so that $\rate(x)$ is not convex there, and cannot be obtained from the Legendre transform of the cumulant generating function of $\lambda_{\max}$ alone (see \cref{sec:rate}). 

We further showed that, far in the tail, the eigenvector becomes fully localized ($\ddelta\to1$) and $\rate(x)\simeq px^2/4$, to be compared with $x^2/4$ for the GOE (see \cref{eq:large-x-rate}).
Moreover, the threshold $x_c(p)$ moves towards the spectral edge $x=2$ as $p\to0$, while it diverges as $p\to1$, where the GOE is recovered. Finally, we showed that concentrating the localized weight on a single site is indeed optimal for this distribution (see \cref{app:multi-hub}).

These results agree with the rigorous variational formula of Cook, Ducatez and Guionnet~\cite{cook2024largedeviation}: we have shown that the replica saddle-point equations coincide with the stationarity conditions of their formula, with $\ddelta$ identified with the weight of the localized component of the top eigenvector (see \cref{sec:comparison-CDG}). As a by-product, this mapping allows us to solve their variational problem explicitly for the diluted Gaussian case. The replica approach thus provides a comparatively simple physical route to these rigorous results, and makes the competition between delocalized and localized configurations transparent.

Several questions remain open. First, we have not checked the local stability of the saddle points found here, which would require studying the Hessian of the replicated action, a task that appears technically demanding. Relatedly, our analysis assumes replica symmetry throughout, both for the delocalized part of the eigenvector and for the hub. 
The agreement with~\cite{cook2024largedeviation} suggests that this is exact for the diluted Gaussian model. This is not guaranteed a priori: for the spherical $p=2$ spin glass in a random field, the replica-symmetric prediction of Ref.~\cite{Fyodorov2013} for the large deviations of the ground-state energy was shown to fail in part of the parameter range~\cite{DemboZeitouni2015}, and the discrepancy was resolved by a one-step replica-symmetry-breaking solution~\cite{LacroixAChezToine2024} (for an earlier instance where replica-symmetry breaking occurs in large deviation computations, see Refs.~\cite{ParisiRizzo2009,ParisiRizzo2010}). Whether replica-symmetry breaking plays a role for other entry distributions in our problem remains to be understood.
Second, it is natural to consider the extension of our approach to other sub-Gaussian distributions, such as the diluted Rademacher law~\eqref{eq:diluted_Rademacher} (whose nonzero entries are $\pm1/\sqrt p$)
\cite{VenturelliInPrep}. In that case, the conditions  ensuring localization on a single site are not met~\cite{cook2024largedeviation} and a multi-hub generalization of our Ansatz (such as \cref{eq:more-general-Ansatz}) is required. 
Furthermore, considering Wishart-like matrices with sub-Gaussian entries would be a natural extension of the present work~\cite{budnick2025eigenvaluestatisticsdilutedwishar,Delapalme2026-wishart}.
Finally, it would be interesting to explore the crossover from the diluted regime studied here, where $p$ is kept fixed as $N\to\infty$, to the sparse regime, where entries are nonzero with probability $p_N= c/N$ with fixed $c$. This would require a modified replica calculation, and represents an interesting avenue for future work.

\begin{acknowledgments}
    We thank Rapha\"el Ducatez, Alice Guionnet, Alexander K.~Hartmann, and Marco Tarzia for insightful discussions. PV~acknowledges support from UKRI FLF
Scheme (No. MR/X023028/1). PLD~and GS~acknowledge support from ANR Grant No. ANR-23-CE30-0020-01 EDIPS. During the preparation of this manuscript, the authors used Claude (Anthropic, Opus~5.5) and 
ChatGPT (OpenAI, GPT-6)
to help check calculations, to reword some textual passages, and to generate the code used for the numerical tests. The authors reviewed, validated and critically assessed all AI-assisted outputs and take full responsibility for the content of the manuscript. 
\end{acknowledgments}

\appendix
\numberwithin{equation}{section}
\renewcommand{\thefigure}{S\arabic{figure}} 
\setcounter{figure}{0}
\renewcommand{\theHfigure}{S\arabic{figure}}

\section{Details of the derivation of the replica action~\eqref{eq:action}}
\label{app:derivation_action}
To derive the functional representation of the average given in \cref{eq:func_rep}, we start by inserting in the various terms a decomposition of the identity in the form
\begin{equation}
    1 = \int \prod_{\alpha=1}^n \dd{y_\alpha} \delta (y_\alpha -v_{i\alpha}).
\end{equation}
Then for instance
\begin{align}
     \delta\left( \frac{1}{N}\abs{\vb v_\alpha}^2-1 \right)  = 
     \delta\left( \frac{1}{N}\sum_i  v_{i\alpha}^2-1 \right)
     =\delta\left( \frac{1}{N}\sum_i  \int \prod_\alpha \dd{y_\alpha} \delta (y_\alpha -v_{i\alpha}) v_{i\alpha}^2-1 \right) 
     = \delta \left(  \int \dd{\vec{y}} y_\alpha^2 \mu(\vec y)-1 \right),
\end{align}
where in the last equality we recognised the density $\mu(\vec{y})$ introduced in \cref{eq:def_mu}, and where $\vec y \in \mathbb R^n$ has components $y_\alpha\in \mathbb{R}$. Similarly,
\begin{align}
    &\sum_{i<j} \Lambda_\nu\left(\frac{\beta}{\sqrt{N}} \sum_\alpha  v_{i\alpha}  v_{j\alpha} \right) + \sum_i \Lambda_\nu\left(\frac{\beta}{\sqrt{2N}} \sum_\alpha  v_{i\alpha}^2 \right) \n\\
    &= \frac12 \sum\ij \Lambda_\nu\left(\frac{\beta}{\sqrt{N}} \sum_\alpha  v_{i\alpha}  v_{j\alpha} \right) + \sum_i \left[ \Lambda_\nu\left(\frac{\beta}{\sqrt{2N}} \sum_\alpha  v_{i\alpha}^2 \right) - \frac12 \Lambda_\nu\left(\frac{\beta}{\sqrt{N}} \sum_\alpha  v_{i\alpha}^2 \right) \right] \n\\
    &= \frac12 \sum\ij \prod_\alpha \int \dd{y_\alpha} \delta (y_\alpha -v_{i\alpha}) \int \dd{w_\alpha} \delta (w_\alpha -v_{j\alpha}) \Lambda_\nu\left( \frac{\beta}{\sqrt{N}} \sum_\alpha y_\alpha w_\alpha  \right) \n\\
    &\quad + \sum_i \prod_\alpha \int \dd{y_\alpha} \delta (y_\alpha -v_{i\alpha}) \left[ \Lambda_\nu\left( \frac{\beta}{\sqrt{2N}} \sum_\alpha y_\alpha^2  \right) - \frac12 \Lambda_\nu\left( \frac{\beta}{\sqrt{N}} \sum_\alpha y_\alpha^2  \right) \right] \n\\
    &= \frac{N^2}{2}  \int \dd{\vec{y}} \dd{\vec{w}} \mu(\vec{y}) \mu(\vec{w}) 
    \Lambda_\nu\left( \frac{\beta}{\sqrt{N}} \vec{y} \cdot \vec{w}\right)
    + N \int \dd{\vec{y}} \mu(\vec{y}) \left[ \Lambda_\nu\left( \frac{\beta}{\sqrt{2N}} \vec{y} \cdot \vec{y}\right) - \frac12 \Lambda_\nu\left( \frac{\beta}{\sqrt{N}} \vec{y} \cdot \vec{y}\right) \right].
\end{align}
Finally, to change variables we insert into \cref{eq:avg_over_H} the functional integral representation of the identity~\cite{Livan2018}
\begin{equation}
    1\propto 
    \int \mathcal{D}\mu \, \mathcal{D}\hat \mu \, \exp{-i \int \dd{\vec{y}} \hat \mu(\vec{y}) \left[ N\mu(\vec{y}) - \sum_{i=1}^N \prod_{\alpha=1}^n \delta (y_\alpha-v_{i\alpha}) \right] },
    \label{eq:identity}
\end{equation}
which leads to
\begin{align}
    \expval{ [\mathcal Z_N(\beta)]^n }
    \propto  
    &\int \mathcal{D}\mu \, \mathcal{D}\hat \mu \, \ee^{-i N \int \dd{\vec{y}} \hat \mu(\vec{y}) \mu(\vec{y}) 
    +\frac{N^2}{2}  \int \dd{\vec{y}} \dd{\vec{w}} \mu(\vec{y}) \mu(\vec{w}) 
    \Lambda_\nu\left( \frac{\beta}{\sqrt{N}} \vec{y} \cdot \vec{w}\right)
    + N \int \dd{\vec{y}} \mu(\vec{y}) \left[ \Lambda_\nu\left( \frac{\beta}{\sqrt{2N}} \vec{y} \cdot \vec{y}\right) - \frac12 \Lambda_\nu\left( \frac{\beta}{\sqrt{N}} \vec{y} \cdot \vec{y}\right) \right]}  \n \\
    &\times \left[\prod_\alpha \delta \left(  \int \dd{\vec{y}} y_\alpha^2 \mu(\vec y)-1 \right)\right] \times \int_{\mathbb{R}^{Nn}} \left( \prod_{\alpha=1}^n \dd{\vb v_\alpha}\right)  \exp[i\sum_{i=1}^N \int \dd{\vec{w}} \hat \mu(\vec{w})  \prod_{\alpha=1}^n \delta (w_\alpha-v_{i\alpha}) ] . \label{eq:huge}
\end{align}
We conclude by noting that~\cite{Livan2018}
\begin{align}
    &\int_{\mathbb{R}^{Nn}} \left( \prod_{\alpha=1}^n \dd{\vb{v}_\alpha}\right)   \exp[i\sum_{i=1}^N \int \dd{\vec{w}} \hat \mu(\vec{w})  \prod_{\alpha=1}^n \delta (w_\alpha-v_{i\alpha}) ]=\left\lbrace \int_{\mathbb{R}^n} \dd{\vec{y}}   \exp[i \int \dd{\vec{w}} \hat \mu(\vec{w})  \prod_{\alpha=1}^n \delta (w_\alpha-y_{\alpha}) ] \right\rbrace^N \n\\
    &= \left[ \int_{\mathbb{R}^n} \dd{\vec{y}} \ee^{i \hat \mu(\vec{y}) } \right]^N \, .
\end{align}
Plugging this expression back into \cref{eq:huge} allows us to rewrite $\expval{ [\mathcal Z_N(\beta)]^n }$ as reported in \cref{eq:action}.

\section{Proof that several localization hubs are suboptimal for the diluted Gaussian model}
\label{app:multi-hub}

In this Appendix we show that, within the replica formalism and for the diluted Gaussian law~\eqref{eq:diluted_Gaussian}, the Ansatz~\eqref{eq:more-general-Ansatz} with $K\geq2$ hubs never yields a larger action than the single-hub Ansatz~\eqref{eq:fieldAnsatz} with the same total weight $\ddelta=\sum_{k=1}^K\ddelta_k$. 
The argument below only uses the monotonicity of $\psi_\nu(t)=\Lambda_\nu(t)/t^2$, i.e.~hypothesis~(iii) of Theorem~2.15 in~\cite{cook2024largedeviation} (see \cref{sec:CDG-theorem}), together with sub-Gaussianity ($A<\infty$).

To this end, let us first derive the action with $K$ hubs by inserting
the Ansatz~\eqref{eq:more-general-Ansatz}, with $\vec x_k=\sqrt N z_k\mathbf 1_n$ and $\ddelta_k=z_k^2$, into the action~\eqref{eq:action-interacting}. 
Proceeding as in the derivation of \cref{eq:action-interacting2}, we obtain three kinds of terms:
\begin{enumerate}[(i)]
    \item \emph{Bulk terms and constraints.} The entropic term, the bulk--bulk interaction and the normalization constraint are unchanged. 
    In particular, the hub block of the overlap matrix is still $\Delta=\ddelta\,\mathbf 1_n\mathbf 1_n^T$, so the spherical constraint and the bulk overlap matrix $\tilde Q$ in \cref{eq:split-overlaps} only involve the total weight $\ddelta$.
    \item \emph{Hub--hub terms.} These now include the couplings between distinct hubs,
    \begin{equation}
        \frac{1}{2N}\sum_{k\neq l}\Lambda_\nu\!\left(\frac{\beta}{\sqrt N}\vec x_k\cdot\vec x_l\right)
        +\frac1N\sum_k\Lambda_\nu\!\left(\frac{\beta}{\sqrt{2N}}\vec x_k\cdot\vec x_k\right)
        =\frac{1}{2N}\sum_{k\neq l}\Lambda_\nu\!\left(\beta\sqrt N\, n z_kz_l\right)
        +\frac1N\sum_k\Lambda_\nu\!\left(\beta\sqrt{\tfrac N2}\, n\ddelta_k\right).
        \label{eq:hubhub}
    \end{equation}
    All arguments are of order $\sqrt N$, so we can use the large-argument behavior $\Lambda_\nu(t)\simeq t^2/(2p)+\ln p$ in \cref{eq:diluted_Gaussian}. Discarding the $\order{K\ln p/N}$ corrections, \cref{eq:hubhub} reduces to
    \begin{equation}
        \frac{\beta^2n^2}{4p}\left[\sum_{k\neq l}\ddelta_k\ddelta_l+\sum_k\ddelta_k^2\right]
        =\frac{\beta^2 n^2\ddelta^2}{4p},
        \label{eq:multihub-hubhub}
    \end{equation}
    which coincides with the single-hub term in \cref{eq:action-interacting3}. Thus, also the hub--hub contribution depends only on the total weight $\ddelta$.
    Note that this property is not specific to the diluted Gaussian law: for any sub-Gaussian law with non-decreasing $\psi_\nu$, one has $\Lambda_\nu(t)=\frac{A}{2}t^2+o(t^2)$ for $|t|\to\infty$ (see \cref{eq:criterium}), so that the same result holds upon replacing $1/p\to A$ in \cref{eq:multihub-hubhub}.
    \item \emph{Hub--bulk terms.} Each hub couples to the bulk independently, so that the term $\int \dd{\vec{y}} \mu_2(\vec{y})  
    \Lambda_\nu\left( \beta \vec{y} \cdot z_0\mathbf 1_n \right)$ in \cref{eq:action-interacting3} generalizes to
    \begin{equation}
        \sum_{k=1}^K\int\dd{\vec y}\,\mu_2(\vec y)\,\Lambda_\nu\!\left(\beta z_k\,\mathbf 1_n\cdot\vec y\right).
        \label{eq:hubbulk}
    \end{equation}
\end{enumerate}
We conclude that the way in which
$\ddelta$ is split among the hubs 
affects only
the hub--bulk coupling~\eqref{eq:hubbulk}.

The next steps, i.e.~the ones that led from \cref{eq:sp-mu2} to \cref{eq:action-limit}, are almost unchanged.
In particular, after the Householder rotation~\eqref{eq:householder}, every hub couples to $u_1$ alone, since $\mathbf 1_n\cdot\vec y=\sqrt n\,u_1$ (and $\Lambda_\nu$ is even, so the signs of the $z_k$ are irrelevant). In the limit $n\to s/\beta$, $\beta\to\infty$, one finds that the action~\eqref{eq:action-limit} generalizes to
\begin{equation}
    \mathcal S^{(K)}_s(U,\{\ddelta_k\})
    =\ln\mathcal Z^{(K)}_s(U,\{\ddelta_k\})
    -\frac12\ln(2\pi U)
    +\frac{s(1-\ddelta)}{2U}
    -\frac{s^2}{4}(1-\ddelta)^2
    +\frac{s^2}{4p}\ddelta^2 ,
    \label{eq:multihub-action}
\end{equation}
with (compare with \cref{eq:Zs})
\begin{equation}
    \mathcal Z^{(K)}_s(U,\{\ddelta_k\})
    \equiv
    \int\dd{v}\,
    \exp\left\{
    \frac12\left[s(1-\ddelta)-\frac1U\right]v^2
    +\sum_{k=1}^K\Lambda_\nu\!\left(\sqrt{s\ddelta_k}\,v\right)
    \right\}.
    \label{eq:multihub-Z}
\end{equation}

To make contact with the notation of~\cite{cook2024largedeviation} (see also \cref{sec:CDG-theorem}), we now let $\psi_\nu(t)\equiv\Lambda_\nu(t)/t^2$, so that
$\Lambda_\nu(\sqrt{s\ddelta_k}\,v)=s\,v^2\,\ddelta_k\,\psi_\nu\big(\sqrt{s\ddelta_k}\,|v|\big)$. If $\psi_\nu$ is non-decreasing on $\mathbb R_+$, then $\ddelta_k\leq\ddelta$ implies
\begin{equation}
    \sum_{k=1}^K\Lambda_\nu\!\left(\sqrt{s\ddelta_k}\,v\right)
    = s\,v^2\sum_{k=1}^K\ddelta_k\,\psi_\nu\!\left(\sqrt{s\ddelta_k}\,|v|\right)
    \leq s\,v^2\,\ddelta\,\psi_\nu\!\left(\sqrt{s\ddelta}\,|v|\right)
    =\Lambda_\nu\!\left(\sqrt{s\ddelta}\,v\right),
    \label{eq:multihub-superadditivity}
\end{equation}
i.e.~the function $a\mapsto\Lambda_\nu(\sqrt a\,v)$ is \textit{superadditive} (we recall that a function $f$ with $f(0)=0$ is called superadditive if $f(a+b)\geq f(a)+f(b)$).
If $\psi_\nu$ is strictly increasing, then the inequality is strict for every $v\neq0$ as soon as at least two of the $\ddelta_k$ are nonzero:
it is simple to check that the latter is indeed the case for the diluted Gaussian distribution~\eqref{eq:diluted_Gaussian}.
Integrating~\eqref{eq:multihub-superadditivity} then gives $\mathcal Z^{(K)}_s(U,\{\ddelta_k\})\leq\mathcal Z_s(U,\ddelta)$, and since all other terms in \cref{eq:multihub-action} depend only on $\ddelta$, we obtain
\begin{equation}
    \mathcal S^{(K)}(s;U,\{\ddelta_k\})\leq\mathcal S(s;U,\ddelta),
    \qquad \forall\, U>0,\ s>0,\ \ddelta=\textstyle\sum_k\ddelta_k ,
    \label{eq:multihub-inequality}
\end{equation}
with strict inequality if the weight is genuinely shared among two or more hubs (i.e.~if more than one $\ddelta_k>0)$. Since this bound holds pointwise in $(U,\ddelta)$, it survives the subsequent optimization
done in \cref{sec:numerical-spe}, therefore leading to $\phi_K(s)\leq\phi_1(s)$: at fixed $s$, the optimum is reached by concentrating the whole localized weight on a single site. This is consistent with Theorem~2.15 of~\cite{cook2024largedeviation}.

Two limitations should be kept in mind. First, we have only considered hubs that are replica symmetric, i.e.~$\vec x_k\propto\mathbf 1_n$; hubs pointing along different directions in replica space are not covered. 
Second, the argument relies on the monotonicity of $\psi_\nu$, which fails, for instance, for the diluted Rademacher law~\eqref{eq:diluted_Rademacher}. There $\psi_\nu(t)\sim 1/(\sqrt p\,t)\to0$ as $t\to\infty$, so that 
$\Lambda_\nu(t)=o(t^2)$
and the hub--hub term becomes subleading; moreover, the superadditivity~\eqref{eq:multihub-superadditivity} is lost at large arguments, and spreading the weight over several hubs may become favorable, in agreement with the discussion in \cref{sec:hub}.

\section{Derivative of the SCGF and the spherical Lagrange multiplier}
\label{app:proof}

In this Appendix we prove Eq.~\eqref{eq:to-prove}, i.e.~$2\phi_b'(s)=U+1/U$, on both the delocalized and the localized branches.
We first show that, quite generally, $\phi'(s)$ coincides (up to a sign) with the Lagrange multiplier enforcing the spherical constraint.
This property depends neither on the entry distribution $\nu$, nor on the specific Ansatz for $\mu(\vec y)$.

To this end, let us generalize the spherical constraint in~\eqref{eq:spherical-int} to $\abs{\vb v}^2=N\ell$, with $\ell>0$, and call $\Omega_N(\beta;\ell)$ the corresponding partition function, so that $\Omega_N(\beta;1)=\mathcal Z_N(\beta)$.
The change of variables $\vb v=\sqrt\ell\,\vb u$ gives the exact identity
\begin{equation}
    \Omega_N(\beta;\ell)=\ell^{N/2-1}\,\mathcal Z_N(\beta\ell),
\end{equation}
and therefore
\begin{equation}
    \frac1N\,\partial_\ell\ln\expval{[\Omega_N(\beta;\ell)]^n}\Big|_{\ell=1}
    =\frac n2\left(1-\frac2N\right)
    +\frac{\beta}{N}\,\partial_\beta\ln\expval{[\mathcal Z_N(\beta)]^n}.
    \label{eq:app-scaling}
\end{equation}
On the other hand, in the replicated action~\eqref{eq:action-interacting} the parameter $\ell$ only enters through the constraint terms $\beta\sum_\alpha\lambda_\alpha\big[\int\dd{\vec y}\,y_\alpha^2\mu(\vec y)-\ell\big]$.
At the saddle point, the derivative with respect to $\ell$ thus only acts on this explicit dependence, so that $N^{-1}\partial_\ell\ln\expval{[\Omega_N(\beta;\ell)]^n}\simeq\partial_\ell\mathcal S_n=-\beta\sum_\alpha\lambda_\alpha$ at large $N$.
Comparing with Eq.~\eqref{eq:app-scaling}, we obtain
\begin{equation}
    -\beta\sum_{\alpha=1}^n\lambda_\alpha
    =\frac n2+\beta\,\partial_\beta\mathcal S_n\big|_{n},
    \label{eq:app-virial}
\end{equation}
where the derivative is taken at fixed $n$.
We now take the limit $n=s/\beta$, $\beta\to\infty$ prescribed by Eq.~\eqref{eq:replica-trick}.
Since $\mathcal S_n(\beta)=\phi(n\beta)+\mathcal O(n\ln\beta)$, one has $\beta\,\partial_\beta\mathcal S_n|_n=s\,\phi'(s)+\mathcal O(s/\beta)$, while the first term on the right-hand side of Eq.~\eqref{eq:app-virial} vanishes as $s/(2\beta)$.
Within the replica-symmetric Ansatz, $\lambda_\alpha\equiv\lambda$, the left-hand side reduces to $-s\lambda$, and we conclude that
\begin{equation}
    \phi'(s)=-\lambda .
    \label{eq:app-phi-lambda}
\end{equation}
Without assuming replica symmetry, $\lambda$ is simply replaced by $\lim n^{-1}\sum_\alpha\lambda_\alpha$.

This relation has a simple interpretation.
For $\beta\to\infty$, the spherical integral~\eqref{eq:spherical-int} is dominated by the stationary points of $\frac\beta2\vb v^TH\vb v+\beta\lambda(\abs{\vb v}^2-N)$, which satisfy $H\vb v=-2\lambda\,\vb v$.
The vectors $\vb v_\alpha$ thus align with an eigenvector of $H$, namely the top one, and the Lagrange multiplier is fixed by the corresponding eigenvalue, $-2\lambda=\lambda_{\max}$.
Consistently, $2\phi'(s)$ is the mean value of $\lambda_{\max}$ in the ensemble tilted by $\ee^{sN\lambda_{\max}/2}$, so that Eq.~\eqref{eq:app-phi-lambda} simply states that the two coincide.

The value of $\lambda$ follows from the self-consistent equation~\eqref{eq:var-offdiagonal} for the components $\alpha\neq1$ in the rotated basis.
Since the hub only couples to $u_1$, this equation does not involve $\Lambda_\nu$, and in the limit $n=s/\beta$, $\beta\to\infty$ it gives Eq.~\eqref{eq:lambda-rep-limit}, namely $\lambda=-\frac12\left(U+1/U\right)$.
Inserting it into Eq.~\eqref{eq:app-phi-lambda} proves Eq.~\eqref{eq:to-prove} on any stationary branch.

As a check, the same result can be obtained directly from the zero-temperature action~\eqref{eq:action-limit}.
Along a smooth stationary branch one has $\phi'(s)=\partial_s\mathcal S(s;U,\ddelta)$ and $\partial_{\ddelta}\mathcal S=\partial_U\mathcal S=0$.
Since $\Lambda_\nu(\sqrt{s\ddelta}\,v)$ depends on $s$ and $\ddelta$ only through their product, its contribution cancels under the combination $\partial_s-(\ddelta/s)\partial_{\ddelta}$, and using \cref{eq:Zs} one finds
\begin{equation}
    \phi'(s)
    =\left(\partial_s-\frac{\ddelta}{s}\partial_{\ddelta}\right)\mathcal S
    =\frac12\expval{v^2}_{s}+\frac{1}{2U}-\frac{s}{2}(1-\ddelta)
    =\frac12\left(U+\frac1U\right),
\end{equation}
where in the last step we used the saddle-point equation~\eqref{eq:U}.

\section{Order of the localization transition}
\label{app:transition-order}
In this Appendix we determine the order of the transition in the rate
function for a fixed $0<p<1$. As discussed in Sec.~\ref{sec:rate}, at
any given $x>2$ we compare the GOE and localized branches and retain
the one with the lower rate. At their crossing $x=x_c(p)$ the two rates
are equal, so that the rate function is continuous. To determine the
order of the transition, we examine whether the derivatives of the two
rates also agree. We will show that their first derivatives differ.

We recall that $\ddelta=z_0^2$ is the fraction of the squared norm of
the eigenvector carried by the distinguished site, as defined in
Sec.~\ref{sec:hub}. It vanishes on the GOE branch, while
$0<\ddelta<1$ on the localized branch. From Eq.~\eqref{eq:Ib}, the
stationarity conditions give $\rate_b'(x)=s_b(x)/2$ on either branch.
It is therefore sufficient to show that $s_{\rm loc}(x)$ and
$s_{\rm GOE}(x)$ differ when evaluated at the same $x>2$.
At fixed $x$, $U=U(x)$ is given by Eq.~\eqref{eq:Ux}, with $0<U<1$,
and $s_{\rm GOE}(x)=1/U-U=\sqrt{x^2-4}$.

We now prove the inequality $s_{\rm loc}(x)<s_{\rm GOE}(x)$ for any
admissible localized solution. Indeed, the algebraic saddle-point
equation~\eqref{eq:ddelta-2} can be written as
\begin{equation}
 s_{\rm GOE}-s
 =2\ddelta\left(\frac1U-s\right)
 -s\left(\frac1p-1\right)\ddelta^2.
 \label{eq:order-intermediate}
\end{equation}
Using the definition
$D_1=1/U-s[1+(1/p-1)\ddelta]$ from
Eq.~\eqref{eq:guionnet-D1}, the right-hand side becomes
\begin{equation}
 \ddelta\left(\frac1U-s+D_1\right)
 =\ddelta\left(s_{\rm GOE}-s+U+D_1\right).
 \label{eq:order-rearrangement}
\end{equation}
Rearranging these terms, we obtain the exact identity
\begin{equation}
 (1-\ddelta)\left(s_{\rm GOE}-s\right)
 =\ddelta\left(U+D_1\right).
 \label{eq:order-identity}
\end{equation}
For an admissible localized solution, conditions~\eqref{eq:guionnet-domain}
require $0<\ddelta<1$, $U>0$ and $D_1>0$. Since
$1-\ddelta>0$ and $\ddelta(U+D_1)>0$,
Eq.~\eqref{eq:order-identity} implies
\begin{equation}
 s_{\rm loc}(x)<s_{\rm GOE}(x),\qquad 0<p<1.
 \label{eq:order-s-inequality}
\end{equation}
This result follows directly from the algebraic saddle-point equation~\eqref{eq:ddelta-2}. Note that
it does not require solving the second saddle-point equation~\eqref{eq:guionnet-U-explicit}.

Consider now a crossing at $x=x_c(p)>2$, where the lower rate switches
from the GOE to the localized branch, with $\ddelta_c>0$. The two rates
are equal at $x_c$, but the identity just proved gives different
one-sided derivatives:
\begin{equation}
 \rate_{\rm loc}'(x_c^+)-\rate_{\rm GOE}'(x_c^-)
 =\frac{s_{\rm loc}(x_c)-s_{\rm GOE}(x_c)}{2}
 =-\frac{\ddelta_c\left(U_c+D_{1,c}\right)}{2(1-\ddelta_c)}<0.
 \label{eq:order-slope-jump}
\end{equation}
Here the subscript $c$ indicates quantities evaluated at the crossing.
The rate function is continuous but its first derivative is not: the
transition is therefore of first order. The conclusion holds for any
such crossing with nonzero localization weight, for every $0<p<1$.

\section{Large-$s$ asymptotics of the SCGF and the far-right tail}
\label{app:large-s}

In this Appendix we characterize the localized saddle point in the limit
$s\to\infty$, at fixed $0<p<1$. Through the branchwise stationary
transform~\eqref{eq:legendre-branch}, this also gives the far-right tail asymptotics,
 i.e.\ the $x\to\infty$ behavior of the rate function (where it coincides
with the Legendre--Fenchel transform~\eqref{eq:legendre-2}, since $I(x)$ is convex
there). The limits $p\to1^-$ and
$p\to0^+$ are not uniform with respect to the expansion derived below, and are
discussed separately in Appendices~\ref{app:weak-dilution} and
\ref{app:strong-dilution}.

It is straightforward to expand
the saddle-point equations~\eqref{eq:ddelta-2} and~\eqref{eq:guionnet-U-explicit} at
large $s$. On the localized branch, one finds the following series expansions
\begin{align}
    \ddelta(s)
    =&\,
    1
    -
    \sqrt{\frac{p}{1-p}}\frac1s
    +
    \frac{(1-p)^{3/4}}{2p^{1/4}}\frac1{s^{3/2}}
    +
    \frac{p^2+2p-1}{2p}\frac1{s^2}
    +
    \mathcal O(s^{-5/2}),
    \label{eq:large-s-delta}
    \\
    U(s)
    =&\,
    \frac{p}{s}
    -
    \frac{p^2(1-p)}{s^3}
    +
    \frac{[p(1-p)]^{5/4}}{s^{7/2}}
    +
    \mathcal O(s^{-4}) \;.
    \label{eq:large-s-U}
\end{align}
Once these series are inserted, the left-hand side of
Eq.~\eqref{eq:ddelta-2}, whose individual terms are of order $s$, vanishes up to
$\mathcal O(s^{-2})$, while Eq.~\eqref{eq:guionnet-U-explicit}, whose terms are of order
one, is satisfied up to $\mathcal O(s^{-3/2})$. Along this solution
$D_0=s/p+\mathcal O(1)$ and $D_1=\sqrt{(1-p)/p}+\mathcal O(s^{-1/2})$, so that the second
Gaussian dominates in Eq.~\eqref{eq:action-guionnet}, and the half-integer powers of $s$
originate from the relative weight of the first one,
$\frac{1-p}{p}\sqrt{D_1/D_0}=\mathcal O(s^{-1/2})$. Inserting
Eqs.~\eqref{eq:large-s-delta} and~\eqref{eq:large-s-U} into
Eq.~\eqref{eq:action-guionnet}, and noting that, since $\mathcal S$ is stationary in
$(U,\ddelta)$, truncation errors only enter at second order, we obtain
\begin{equation}
    \phi(s)=\frac{s^2}{4p}+\frac12\ln s+\frac14+\frac14\ln\frac{p^3}{1-p}
    +\frac{(1-p)^{5/4}}{p^{3/4}}\,\frac{1}{s^{1/2}}
    -\frac58\,\frac{(1-p)^{5/2}}{p^{3/2}}\,\frac1s
    +\mathcal O(s^{-3/2}).
    \label{eq:large-s-phi}
\end{equation}
As a check, Eq.~\eqref{eq:large-s-U} gives
$x=U+1/U=s/p+1/s-(1-p)^{5/4}p^{-3/4}s^{-3/2}+\mathcal O(s^{-2})$, in agreement
with $x=2\phi'(s)$ from Eq.~\eqref{eq:large-s-phi}, as required by
Eqs.~\eqref{eq:Ux} and~\eqref{eq:to-prove}. The expansion requires
$s\sqrt{1-p}\gg1$ and $s\,p^{3/2}\gg1$, which shows it fails near $p =1$ (see below):
the first condition corresponds to the outer variable $\xi=x\sqrt{1-p}$ of
\cref{app:weak-dilution}, since $x\simeq s/p$.

Using the branchwise stationary transform
\eqref{eq:legendre-branch}, one obtains the far-right localized rate
function $I_{\rm loc}(x)$ at large $x$ given in the main text in Eq.~\eqref{eq:large-x-rate}.

For comparison let us recall the large-$s$ expansion
of the GOE branch~\eqref{eq:GOE-phi-density}
\begin{equation}
    \phi_{\rm GOE}(s)=\frac{s^2}{4}+\ln s+\frac12+\frac{1}{2s^2}+\mathcal O(s^{-4}),
    \label{eq:large-s-phi-GOE}
\end{equation}
which, apart from the logarithm, contains only even powers of $1/s$. Hence
$\phi(s)-\phi_{\rm GOE}(s)=\frac{1-p}{4p}\,s^2-\frac12\ln s+\mathcal O(1)\to+\infty$,
and the localized branch is always selected for $s\to\infty$.
Note finally that setting $p=1$ in Eq.~\eqref{eq:large-s-phi} does not reproduce
Eq.~\eqref{eq:large-s-phi-GOE}: the coefficient of $\ln s$ is $\frac12$ instead of $1$,
and the constant term diverges as $-\frac14\ln(1-p)$. The limits $s\to\infty$ and
$p\to1^-$ therefore do not commute
(see also Appendix~\ref{app:weak-dilution}).

\section{The weak-dilution limit $p\to 1^-$}
\label{app:weak-dilution}

In this Appendix we study the saddle-point equations as $p\to1^-$.
We work at fixed $x$. 
Let us recall that $\ddelta$ is the weight of the
localized component, $s$ is the parameter conjugate to $x$, and
$U=U(x)$ is given by Eq.~\eqref{eq:Ux}. In the following, we will use the notation
\begin{equation}
 t=\sqrt{1-p},\qquad p=1-t^2,\qquad t\to0^+.
 \label{eq:weak-t}
\end{equation}
As we show below, in the limit $p \to 1$, $x_c(p)$ diverges as $\sim 1/t$. There are two interesting scaling regimes: 

(i) ``macroscopic'', where $x \to +\infty$ and $t \to 0$ keeping $\xi=t x$ fixed, i.e.~$x/x_c$ fixed, and  

(ii) ``microscopic'', $x \to x_c$ and $t \to 0$ keeping 
$x-t^{-1}=z$ fixed. 

\begin{figure}[t]
 \centering
 \includegraphics[width=0.97\linewidth]{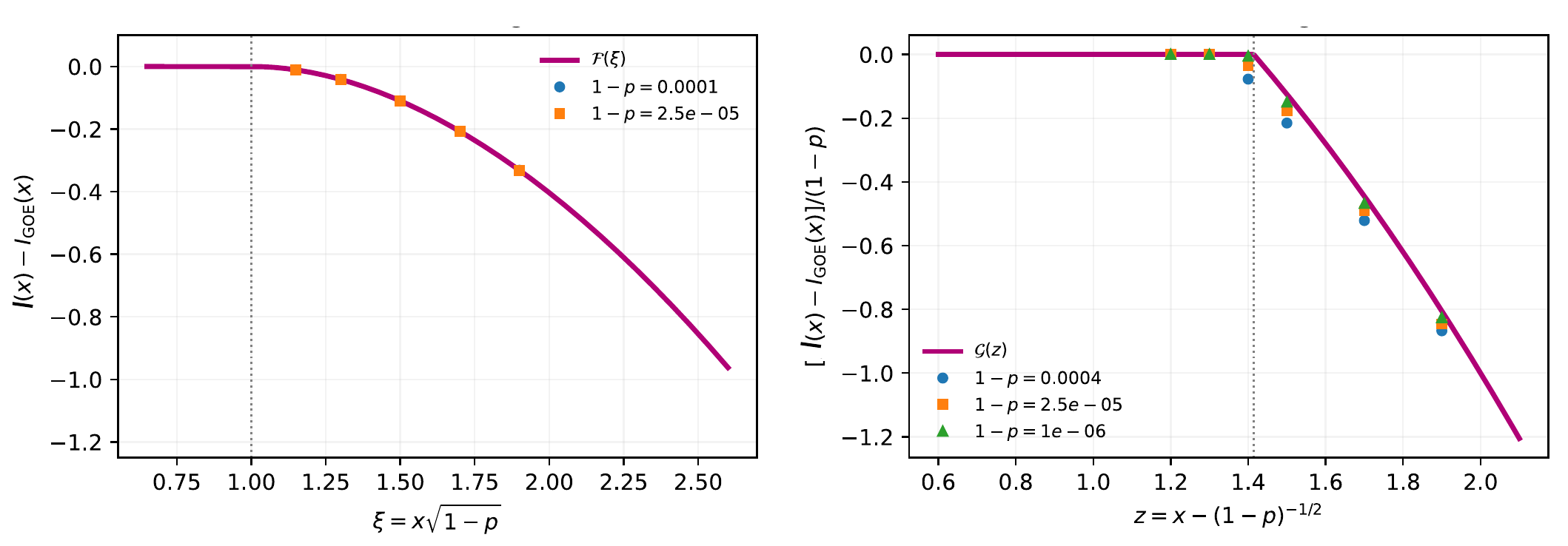}
 \caption{Comparison between the asymptotic predictions (solid curves)
 and the numerical solutions of the saddle-point equations (symbols),
 see \cref{app:weak-dilution} for the details.
 Left (macroscopic scaling): $\rate(x)-\gaussrate(x)$ as a function of
 $\xi=tx$, compared with $\mathcal F(\xi)$ in Eq.~\eqref{eq:weak-F}.
 The vertical dotted line corresponds to $\xi=1$ where the transition is expected.
 Right (microscopic scaling): the same difference divided by $t^2=1-p$,
 as a function of $z=x-t^{-1}$, compared with $\mathcal G(z)$
 in Eq.~\eqref{eq:weak-G}. Here $t=\sqrt{1-p}$. At each $x$ we
 retain the lower of the GOE and localized rates.
 The vertical dotted line corresponds to $z=\sqrt{2}$ where the transition is expected.}
 \label{fig:weak-scaling}
\end{figure}

These two regimes are shown separately in Fig.~\ref{fig:weak-scaling}.

\subsection{Macroscopic scaling: $x\sqrt{1-p}=\mathcal O(1)$}
\label{app:weak-outer}

We fix $x$ with $\xi=tx>1$ and let $t\to0$. Then $U=U(x)$, given by
Eq.~\eqref{eq:Ux}, is a known function of $t$,
\begin{equation}
 U=\frac{t}{\xi}+\frac{t^3}{\xi^3}+\mathcal O(t^5),
 \label{eq:weak-outer-U}
\end{equation}
and the GOE saddle point is $s_{\rm GOE}=1/U-U=\xi/t-2t/\xi+\mathcal O(t^3)$.
One can check that the localized saddle point is
\begin{equation}
 s_{\rm loc}=\frac{\xi}{t}-\Big(\xi+\frac1\xi\Big)t+o(t),
 \qquad
 \ddelta_{\rm loc}=1-\frac1\xi+\mathcal O(t^2).
 \label{eq:weak-outer-sol}
\end{equation}
Indeed, once Eqs.~\eqref{eq:weak-outer-U} and~\eqref{eq:weak-outer-sol} are inserted,
the left-hand side of Eq.~\eqref{eq:ddelta-2}, whose individual terms are of order $t$,
vanishes up to $\mathcal O(t^3)$, while Eq.~\eqref{eq:guionnet-U-explicit}, whose terms
are of order $1/t$, is satisfied up to $\mathcal O(t)$. Along this solution
\begin{equation}
 D_0=\frac{\xi-1}{t}+\mathcal O(t),\qquad D_1=t+\mathcal O(t^3),
 \label{eq:weak-outer-D}
\end{equation}
so that the second Gaussian in Eq.~\eqref{eq:guionnet-U-explicit} dominates, the
relative weight of the first one being
\begin{equation}
 R\equiv\frac{1-p}{p}\sqrt{\frac{D_1}{D_0}}=\frac{t^3}{\sqrt{\xi-1}}\,\big[1+\mathcal O(t^2)\big].
 \label{eq:weak-R-outer}
\end{equation}
Note that $s_{\rm loc}$ is needed including its term of order $t$: since
$D_1=\mathcal O(t)$ and $\ln D_1$ enters the action, an error of order $t$ in $s$ would
change the rate at order one.

We now insert Eqs.~\eqref{eq:weak-outer-U} and~\eqref{eq:weak-outer-sol} into the
localized rate $I_{\rm loc}(x)=s_{\rm loc}\,x/2-\mathcal S(s_{\rm loc};U,\ddelta_{\rm loc})$,
with $\mathcal S$ given by Eq.~\eqref{eq:action-guionnet}, expand in $t$ at fixed $\xi$,
and subtract $\gaussrate(x)$, Eq.~\eqref{eq:vergassola}. The terms of order $t^{-2}$ and
$\ln t$ cancel, and we obtain, as $p\to1^-$ at fixed $\xi=x\sqrt{1-p}$,
that $\rate(x)-\gaussrate(x)=\mathcal F(\xi)+o(1)$, with the function $\mathcal F(\xi)$ defined in \cref{eq:weak-F}.
For $\xi>1$ one has $\mathcal F(\xi)<0$, so that the localized branch has the lower rate,
while for $\xi\leq1$ the solution~\eqref{eq:weak-outer-sol} is not admissible, since
$\ddelta_{\rm loc}\leq0$, and the GOE branch is retained. The corresponding limiting
weight is
\begin{equation}
 \ddelta_*(\xi)=
 \begin{cases}
 0,&\xi\leq1,\\
 1-1/\xi,&\xi>1.
 \end{cases}
 \label{eq:weak-weight-outer}
\end{equation}
Note that $\mathcal F(1)=\mathcal F'(1)=0$, whereas
$\mathcal F''(1^-)=0$ and $\mathcal F''(1^+)=-1$.
This result is not uniform as $\xi\to1$: Eq.~\eqref{eq:weak-R-outer} shows that the
expansion breaks down as $\xi-1\to0$, where $\ddelta_{\rm loc}\to0$. We now examine this
region separately.

\subsection{Microscopic scaling: $x-(1-p)^{-1/2}=\mathcal O(1)$}
\label{app:weak-inner}
For the microscopic scaling we recall that $t=\sqrt{1-p}$ and set
\begin{equation}
 x=\frac1t+z,\qquad \ddelta=t\mathcal E,\qquad z=\mathcal O(1),\quad \mathcal E=\mathcal O(1).
 \label{eq:weak-inner-vars}
\end{equation}
One has
\begin{equation}
U(x)=\frac{1}{2} (x - \sqrt{x^2-4})= t-zt^2+(1+z^2) t^3 - z (3 + z^2) t^4 + \mathcal O(t^5) .
\end{equation}
Solving for $s=s_{\rm loc}$ from~\eqref{eq:ddelta-2} 
gives (with $\ddelta=\ddelta_{\rm loc}$)
\begin{equation}
 s_{\rm loc} =\frac{(1-2\ddelta)/U-U}{1-2\ddelta-(t^2/p)\ddelta^2} 
 = \frac{1}{t} + z - 2 t + 2 t^2 (z - \mathcal E) + \mathcal O(t^3).
 \label{eq:weak-s}
\end{equation}
Recalling that $s_{\mathrm{GOE}}=1/U-U$ and subtracting, we obtain
\begin{equation}
 s_{\rm loc}-s_{\mathrm{GOE}}=-2t^2\mathcal E+ \mathcal O(t^3).
 \label{eq:weak-inner-s}
\end{equation}
Moreover, for $\mathcal E>0$ fixed,
\begin{equation}
 D_0=\mathcal E+ \mathcal O(t),\qquad D_1=t+\mathcal O(t^2),\qquad
 R=\frac{t^{5/2}}{\sqrt \mathcal E}\,[1+\mathcal O(t)].
 \label{eq:weak-inner-D}
\end{equation}
Thus, although the second Gaussian still gives the leading term in
$\mathcal Z_s$, the factor $p=1-t^2$ can no longer be neglected when
computing the difference of the two rates. Using
\begin{equation}
 \ln\left(\frac{1-p}{\sqrt{D_0}}+\frac{p}{\sqrt{D_1}}\right)
 =\ln p-\frac12\ln D_1+\ln(1+R),
 \label{eq:weak-inner-log}
\end{equation}
and expanding the branchwise rate $sx/2-\mathcal S$ (with $\mathcal S$ given in~\eqref{eq:action-guionnet}), we find
\begin{equation}
 \rate_{\mathrm{loc}}(x;\mathcal E)-\gaussrate(x)
 =t^2\left(1+\frac{\mathcal E^2}{2}-z\mathcal E\right)
 +\mathcal O(t^{5/2}),
 \label{eq:weak-effective}
\end{equation}
where Eq.~\eqref{eq:weak-s} has been used to eliminate $s$.
This expansion holds for $\mathcal E>0$ fixed. The stationarity condition for Eq.~\eqref{eq:weak-effective} gives,
to leading order,
\begin{equation}
 \mathcal E=z,\qquad z>0.
 \label{eq:weak-inner-weight}
\end{equation}
Comparing the resulting rate with the GOE value yields
\begin{equation}
 \rate_{\rm loc}\!\left(t^{-1}+z\right)-\gaussrate\!\left(t^{-1}+z\right)
 =t^2\mathcal G(z)+o(t^2),
 \label{eq:weak-G-def}
\end{equation}
with
\begin{equation}
 \mathcal G(z)=
 \begin{cases}
 0,&z\leq\sqrt2,\\[1mm]
 1-z^2/2,&z>\sqrt2.
 \end{cases}
 \label{eq:weak-G}
\end{equation}
Thus, with $t=\sqrt{1-p}$, the equality of the two rates occurs at $z=\sqrt2$ to
leading order. We obtain
\begin{equation}
 x_c(p)=\frac1{\sqrt{1-p}}+\sqrt2+o(1),\qquad
 \ddelta_{\mathrm{jump}}=\sqrt{2(1-p)}+o(\sqrt{1-p}).
 \label{eq:weak-threshold-leading}
\end{equation}
As one can see from \eqref{eq:weak-G}, the first-order character of the transition is recovered at the microscopic level.

The two regimes match in the overlap region $t\ll\xi-1\ll1$, i.e.\ $1\ll z\ll t^{-1}$,
with $\xi=1+tz$. Indeed, for $\xi\to1^+$ one has
$\mathcal F(\xi)=-\frac12(\xi-1)^2+\mathcal O\big((\xi-1)^3\big)=-\frac12t^2z^2+\dots$,
which coincides with the large-$z$ behavior of $t^2\mathcal G(z)=t^2(1-z^2/2)$; similarly,
$\ddelta_*(\xi)=1-1/\xi\simeq tz$ matches $\ddelta=t{\cal E}$ with ${\cal E}=z$. 

Figure~\ref{fig:weak-scaling} compares the two scaling functions 
$\mathcal F(\xi)$ in Eq.~(\ref{eq:weak-F}) and $\mathcal G(z)$ in Eq.~(\ref{eq:weak-G}) with the
numerical solutions of the saddle-point equations~\eqref{eq:ddelta-2} and~\eqref{eq:guionnet-U-explicit}.

\section{The limit $p\to0^+$}
\label{app:strong-dilution}
In this Appendix we study the limit $p\to0^+$ of the diluted Gaussian model. In that limit the transition point $x_c(p)$ approaches the edge $x=2$. There are two distinct scaling regimes which we now consider, namely
\begin{itemize}
\item[(i)]{macroscopic, $x-2 >0$ is fixed as $p \to 0$}, 

\item[(ii)]{microscopic, $x-2 = O(p^{2/3})$}.
\end{itemize}

Here we also work at fixed $x$.

\subsection{The localized solution at fixed $x>2$}
\label{app:strong-fixed-x}

For $x>2$ fixed, we see from \eqref{eq:Ux} that $0<U=U(x)<1$ does not depend on $p$. We look for a localized solution of the two saddle-point equations~\eqref{eq:ddelta-2} and~\eqref{eq:guionnet-U-explicit} in the form
\begin{equation}
 s=p\,s_0+o(p),\qquad \ddelta=\ddelta_0+o(1),\qquad 0<\ddelta_0<1.
 \label{eq:strong-fixed-ansatz}
\end{equation}
It is convenient to introduce $\chi=sU\ddelta/p$ which is of order $O(1)$. From Eqs.~\eqref{eq:guionnet-D0} and~\eqref{eq:guionnet-D1}, we then obtain
\begin{equation}
 D_0=\frac1U+o(1),\qquad D_1=\frac{1-\chi}{U}+o(1).
 \label{eq:strong-fixed-D}
\end{equation}
The condition $D_1>0$ requires $\chi<1$. We consider the localized solution with $0<\chi<1$.

\begin{figure}[t]
 \centering
 \includegraphics[width=0.5\linewidth]{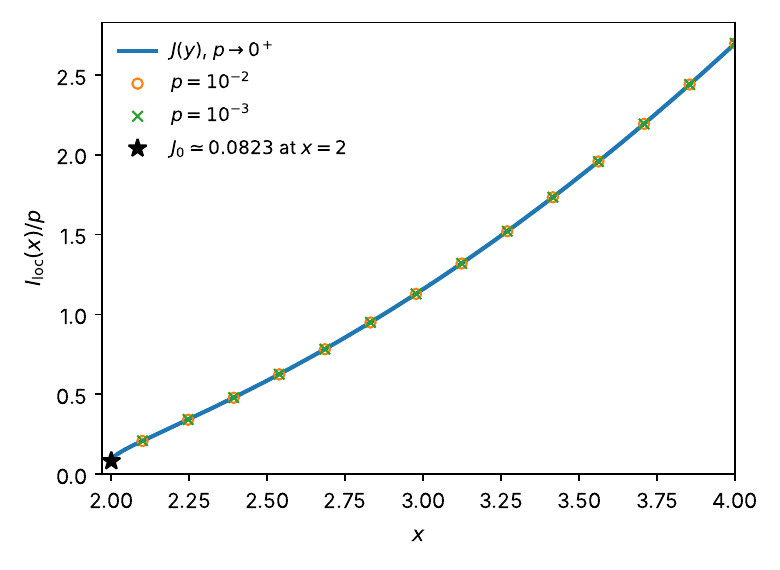}
 \caption{Localized rate function in the strong-dilution limit,
 $I_{\rm loc}(x)/p$ as a function of $x$. Solid line: the parametric
 representation~\eqref{eq:strong-fixed-rate}, valid for $p\to0^+$ at fixed $x>2$.
 Symbols: numerical solution of the complete saddle-point
 equations~\eqref{eq:ddelta-2} and~\eqref{eq:guionnet-U-explicit} for $p=10^{-2}$
 and $10^{-3}$. The star marks the endpoint $J_0\simeq0.0823$ at $x=2$, see
 Eq.~\eqref{eq:strong-J0}.}
 \label{fig:strong-fixed-rate}
\end{figure}

The algebraic saddle-point equation~\eqref{eq:ddelta-2} gives, at leading order,
\begin{equation}
 (2-\chi)\ddelta_0=1-U^2.
 \label{eq:strong-first}
\end{equation}
We now expand the second equation~\eqref{eq:guionnet-U-explicit} using $D_0-D_1=s\ddelta/p$ and for $p\to0^+$ we obtain
\begin{equation}
 (1-\ddelta_0)(1-U^2)(1-\chi)^{3/2}=U^2\ddelta_0,
 \label{eq:strong-second}
\end{equation}
with $\chi=s_0 U \ddelta_0$.
Eliminating $\ddelta_0$ between Eqs.~\eqref{eq:strong-first} and~\eqref{eq:strong-second} yields $(1+U^2-\chi)(1-\chi)^{3/2}=U^2$. Setting $y=\sqrt{1-\chi}$ gives the parametric representation
\begin{equation}
 U(y)=\frac{y^{5/2}}{\sqrt{1-y^3}},\qquad
 x(y)=U(y)+\frac1{U(y)},\qquad \chi(y)=1-y^2,
 \label{eq:strong-chi}
\end{equation}
with $0<y<y_*$, where $y_*$ is defined below. On this interval $U(y)$ increases from $0$ to $1$, so Eq.~\eqref{eq:strong-chi} parametrizes the localized solution for all $x>2$. The remaining saddle-point parameters read
\begin{equation}
 \ddelta_0(y)=\frac{1-U(y)^2}{1+y^2},\qquad
 s_0(y)=\frac{1-y^4}{U(y)[1-U(y)^2]}.
 \label{eq:strong-fixed-solution}
\end{equation}

Using these expressions in the branchwise rate~\eqref{eq:Ib} we write
\begin{equation}
    I(x(y)) = \frac{1}{2} p s_0(y) x(y)
    - {\mathcal S}(p s_0(y); U(y) , \ddelta_0(y)) \;.
\end{equation}
Using \eqref{eq:action-guionnet} one obtains in the $p \to 0$ limit
the following parametric representation of the localized rate function
\begin{align}
 &I_{\rm loc}(x(y))= p\,J(y)+o(p), \nonumber \\
 &J(y)= \frac{1-y^3-5y^4+6y^5-y^7}{4y^5},
 \label{eq:strong-fixed-rate} \\
 &x=x(y)=\frac{y^{5/2}}{\sqrt{1-y^3}}+\frac{\sqrt{1-y^3}}{y^{5/2}}, \nonumber
\end{align}
with $0<y<y_*$. 
The function $J(y)$ is plotted in Fig.~\ref{fig:strong-fixed-rate}.
Here $y_*= 0.8376197748...$ is the unique root in $(0,1)$ of $y_*^5+y_*^3=1$, which is
the condition $U(y_*)=1$, i.e.\ $x(y_*)=2$. Since $U(y)$ increases from $0$ to $1$ on
$(0,y_*)$, the parametrization covers each $x>2$ exactly once, with $x\to\infty$ as
$y\to0^+$ and $x\to2^+$ as $y\to y_*^-$. In this regime the optimal solution is always localized.
The transition is recovered in the microscopic regime, which we now examine. 
\\

It is instructive to compare these results with the sparse regime $p\to0$, in which the
limits $N\to\infty$ and $p\to0$ are taken simultaneously. For $\log N/N\ll p\ll1$,
Augeri and Basak~\cite{AugeriBasak2023} proved a large deviation principle for
$\lambda_{\max}$ with speed $Np$, for the same normalization as in the present work. For
Gaussian entries and in our conventions (diagonal variance $2$), their rate function
reads
\begin{equation}
    \hat I(x)=\inf\{r^2/4+h(m):\ r\ge0,\ m\ge1,\ r+U(x)m=x\}
     , \qquad h(m)=m/2-\frac32 m^{1/3}+1, 
\end{equation}
and corresponds to a single vertex of large degree $m$
carrying a large diagonal entry $r$. 
Our limiting function $J$ in
Eq.~\eqref{eq:strong-fixed-rate} coincides with $\hat I(x)$ for all $x>2$: the
optimizers are $r=\chi/U=\lim_{p\to0}s\ddelta/p$, i.e.\ the tilted value of $H_{11}$,
and $m=y^{-3}$, and the constraint $r+U m=x$ is precisely the relation $U^2(1-y^3)=y^5$ in Eq.~\eqref{eq:strong-chi}.
In particular, the discontinuity
of their rate function at $x=2^+$ is our $J_0$, which at finite $p$ is resolved by the
transition at $x-2=\mathcal O(p^{2/3})$ discussed 
below.
This agreement indicates that
the limits $N\to\infty$ and $p\to0$ commute for this observable. In the regime of
constant mean degree, $p=d/N$, the typical value of $\lambda_{\max}$ diverges as
$\sqrt{2\log N}$ and the large deviations have speed $\log N$~\cite{GangulyNam2022,GangulyHiesmayrNam2022,BhattacharyaBhattacharyaGanguly2021},
so that no quantitative comparison is possible. There too, however, the top eigenvector
localizes on the large-deviation event.

\subsection{The transition close to $x=2$}
\label{app:strong-edge}
As $p\to0^+$ the transition point $x_c(p)$ approaches $2$. The fixed-$x$ expansion, however, is not uniform near $x=2$. To determine the scale of the transition, we use
\begin{equation}
 I_{\rm GOE}(2+h)=\frac23 h^{3/2}+O(h^{5/2}),\qquad h\to0^+.
 \label{eq:strong-goe-edge}
\end{equation}
Balancing this expression with the rate of order $p$ on the localized branch suggests $h=O(p^{2/3})$. We therefore set
\begin{equation}
 x=2+p^{2/3}X,\qquad \ddelta=p^{1/3}\widehat{\varepsilon},\qquad s=p^{2/3}a,
 \label{eq:strong-edge-scaling}
\end{equation}
where $X>0$, $\widehat{\varepsilon}$, and $a$ remain fixed as $p\to0^+$. 

 \begin{figure}[t]
  \centering
  \includegraphics[width=0.72\linewidth]{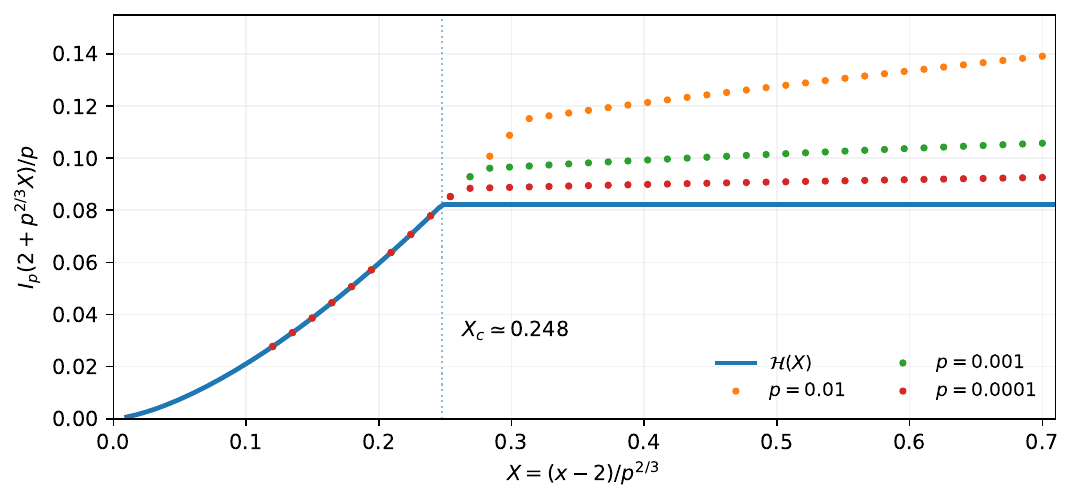}
  \caption{Rate $I(2+p^{2/3}X)/p$ from the complete saddle-point equations (symbols), compared with $\mathcal H(X)$ in Eq.~\eqref{eq:strong-H} (solid line). The smaller of the GOE and localized rates is shown at each $X$. The dotted vertical line marks $X_c$ given in \eqref{eq:strong-Xc}.}
  \label{fig:strong-scaling.2}
 \end{figure}

Substitution of Eq.~\eqref{eq:strong-edge-scaling} into the two saddle-point
equations~\eqref{eq:ddelta-2} and~\eqref{eq:guionnet-U-explicit} gives, respectively,
\begin{equation}
 a\widehat{\varepsilon}^{2}=2(\widehat{\varepsilon}-\sqrt X),\qquad
 2\sqrt X=\frac{\widehat{\varepsilon}}{(1-a\widehat{\varepsilon})^{3/2}}.
 \label{eq:strong-edge-sp}
\end{equation}
Setting $\chi_0=a\widehat{\varepsilon}$ and eliminating $a$ and $\widehat{\varepsilon}$, we find
$(2-\chi_0)(1-\chi_0)^{3/2}=1$.
This is precisely the $U\to1$ limit of the equation given in the text above Eq.~\eqref{eq:strong-chi}. It gives
\begin{equation}
 \chi_0=1-y_*^2=0.2983931128\ldots,
 \label{eq:strong-edge-chi}
\end{equation}
with
\begin{equation}
 \widehat{\varepsilon}=\frac{2\sqrt X}{2-\chi_0},\qquad
 a=\frac{\chi_0(2-\chi_0)}{2\sqrt X}.
 \label{eq:strong-edge-ea}
\end{equation}
Evaluating the rate on this solution yields
\begin{equation}
 I_{\rm loc}(2+p^{2/3}X)=pJ_0+o(p),\qquad
 J_0=J(y_*)=1+\chi_0-\frac{\chi_0^2}{4}-\frac1{\sqrt{1-\chi_0}}
 =0.0822743891\ldots.
 \label{eq:strong-J0}
\end{equation}
Hence the solution obtained near $x=2$ agrees with the one
obtained at fixed $x>2$ in the previous subsection. 
On the other hand for $x=2+p^{2/3}X$, the GOE branch satisfies $I_{\rm GOE}(2+p^{2/3}X)=\frac23pX^{3/2}+o(p)$. Comparing the two  rates gives $I(2+p^{2/3}X)=p\,\mathcal H(X)+o(p)$, with the function $ \mathcal H(X)$ defined in \cref{eq:strong-H} in terms of 
\begin{equation}
 X_c=\left(\frac{3J_0}{2}\right)^{2/3}=0.2478776005\ldots.
 \label{eq:strong-Xc}
\end{equation}
Hence the position of the transition and the jump in the localized weight behave as
\begin{equation}
 x_c(p)=2+X_c p^{2/3}+o(p^{2/3}),\qquad
 \ddelta_c(p)=\frac{2\sqrt{X_c}}{2-\chi_0}p^{1/3}+o(p^{1/3})
 =0.5851799031\ldots\,p^{1/3}+o(p^{1/3}).
 \label{eq:strong-threshold}
\end{equation}
The transition is of first order at each fixed $p>0$, as discussed in Appendix~\ref{app:transition-order}. Indeed, at the crossing, $s_{\rm GOE}=2\sqrt{X_c}\,p^{1/3}+o(p^{1/3})$, while $s_{\rm loc}=O(p^{2/3})$. Since $I_b'(x)=s_b/2$, we obtain
\begin{equation}
 I_{\rm loc}'(x_c^+)-I_{\rm GOE}'(x_c^-)=-\sqrt{X_c}\,p^{1/3}+o(p^{1/3}).
 \label{eq:strong-slope-jump}
\end{equation}
A plot of the scaling function ${\cal H}(X)$, together with a comparison with numerics, is shown in Fig.~\ref{fig:strong-scaling.2}.

\section{Stationary conditions for the variational problem in Ref.~\cite{cook2024largedeviation}}
\label{app:stationarity}

In this Appendix
we show that the explicit solution obtained in this work via the replica method actually solves the variational problem that appears in the rigorous work~\cite{cook2024largedeviation}.
To this end, we continue the calculation started in \cref{sec:explicit-CDG} by finding the stationary points of the function~\eqref{eq:cdg-F-replica-main}.
Let us express for convenience $Z_\gamma(\eta)=(s+U)^{-1/2}\bar Z$ in \cref{eq:cdg-Zgamma},   with
\begin{equation}
    \bar Z(D;s,\ddelta)\equiv\frac{1-p}{\sqrt D}+\frac{p}{\sqrt{D_1}},
\end{equation}
so that the function $F$ in Eq.~\eqref{eq:cdg-F-replica-main} reads
\begin{equation}
    F=\frac{(s+U)\,x}{2}-\frac{U^2}{4}+\frac12\ln U-\frac{[U+s(1-\ddelta)]^2}{4}-\frac{s^2\ddelta^2}{4p}-\frac12D\,[U+s(1-\ddelta)]-\ln\bar Z(D;s,\ddelta).
    \label{eq:cdg-F-replica}
\end{equation}
Let $\langle\cdot\rangle$ denote the average over the density $\frac{1}{\sqrt{2 \pi}\bar Z} ( (1-p)e^{-Dv^2/2}+p\,e^{-D_1v^2/2})$, so that $\langle v^2\rangle=\big[(1-p)D^{-3/2}+pD_1^{-3/2}\big]/\bar Z$, and let $Y\equiv D_1^{-3/2}/\bar Z$. Direct differentiation of~\eqref{eq:cdg-F-replica} gives
\begin{align}
    \partial_DF&=\tfrac12\Big\{\langle v^2\rangle-\big[U+s(1-\ddelta)\big]\Big\},\\
    \partial_\ddelta F&=\tfrac s2\Big\{W-\frac{s\ddelta}{p}-Y\Big\},\\
    \partial_sF&=\tfrac12\Big\{x-(1-\ddelta)\,W-\frac{s\ddelta^2}{p}-\ddelta\,Y\Big\},
\end{align}
where $W\equiv U+s(1-\ddelta)+D$. Setting $\partial_\ddelta F=0$ gives $Y=W-s\ddelta/p$, and inserting this into $\partial_sF=0$ all the terms cancel except $x-W=0$. Hence the three conditions are equivalent to
\begin{align}
    D&=x-U-s(1-\ddelta)=\frac1U-s(1-\ddelta), \label{eq:cdg-C1}\\
    \langle v^2\rangle&=U+s(1-\ddelta), \label{eq:cdg-C2}\\
    Y&=x-\frac{s\ddelta}{p}. \label{eq:cdg-C3}
\end{align}
Finally, an elementary computation gives the identity $D\langle v^2\rangle-1=s\ddelta\,Y$, so that~\eqref{eq:cdg-C3}, together with~\eqref{eq:cdg-C1} and~\eqref{eq:cdg-C2}, can be rewritten as
\begin{equation}
    s\ddelta\Big(x-\frac{s\ddelta}{p}\Big)=\Big[\frac1U-s(1-\ddelta)\Big]\big[U+s(1-\ddelta)\big]-1 .
    \label{eq:cdg-C3b}
\end{equation}

Thus the variational problem of CDG (see \cref{sec:CDG-theorem}) has been reduced to an algebraic system via the mapping~\eqref{eq:cdg-dictionary}: in particular, Eq.~\eqref{eq:cdg-C1} fixes $D$, and Eqs.~\eqref{eq:cdg-C2} and~\eqref{eq:cdg-C3b} are two equations for $(s,\ddelta)$. Their solutions are the candidates for the optimum, to be compared with the GOE value $F|_{\ddelta=0}=\gaussrate(x)$; the corresponding rate is the value of $F$ at the solution.

Since we have used the replica notation from the start, the comparison is immediate: (i)~Eq.~\eqref{eq:cdg-C2} is the replica equation~\eqref{eq:U}, or equivalently its explicit form~\eqref{eq:guionnet-U-explicit} for diluted Gaussian entries; (ii)~Eq.~\eqref{eq:cdg-C3b} is equivalent to the replica equation~\eqref{eq:ddelta-2} since
    \begin{equation}
        s\ddelta\Big(x-\frac{s\ddelta}{p}\Big)-\Big[\frac1U-s(1-\ddelta)\Big]\big[U+s(1-\ddelta)\big]+1
        =s\left[s\Big(1-\frac1p\Big)\ddelta^2+2\Big(\frac1U-s\Big)\ddelta+U+s-\frac1U\right]
    \end{equation}
    (where we used $x=U+1/U$), which vanishes (for $s>0$) if and only if the bracket on the r.h.s.~vanishes.

Hence, the stationarity conditions of CDG's functional, at fixed $x$, are exactly the two saddle-point equations that we solve numerically at fixed $x$, with $U=U(x)$ (see \cref{eq:Ux}).
It is immediate to show that the values coincide as well. For the diluted Gaussian the zero-temperature action~\eqref{eq:action-guionnet} reads
\begin{equation}
    \mathcal S(s;U,\ddelta)=\ln\bar Z(D_0;s,\ddelta)-\frac12\ln U+\frac{s(1-\ddelta)}{2U}-\frac{s^2(1-\ddelta)^2}{4}+\frac{s^2\ddelta^2}{4p}.
\end{equation}
Comparing with Eq.~\eqref{eq:cdg-F-replica} evaluated at $D=D_0$, 
a little bit of algebra using the above saddle-point equations leads to the identification in \cref{eq:S-identification}.

\bibliography{references}
\end{document}